\pdfoutput=1

\documentclass[11pt,letterpaper]{article}
\usepackage[letterpaper,left=1.035in,right=1.035in,top=1.045in,
 bottom=1.06in,includefoot,footskip=24pt]{geometry}
\usepackage[T1]{fontenc}
\usepackage{lmodern}
\ifdefined\pdfglyphtounicode
\pdfglyphtounicode{bracketleftbig}{005B}
\pdfglyphtounicode{bracketrightbig}{005D}
\pdfglyphtounicode{bracketleftbigg}{005B}
\pdfglyphtounicode{bracketrightbigg}{005D}
\pdfglyphtounicode{bracketleftBig}{005B}
\pdfglyphtounicode{bracketrightBig}{005D}
\pdfglyphtounicode{bracketleftBigg}{005B}
\pdfglyphtounicode{bracketrightBigg}{005D}
\pdfglyphtounicode{parenleftbig}{0028}
\pdfglyphtounicode{parenrightbig}{0029}
\pdfglyphtounicode{parenleftBig}{0028}
\pdfglyphtounicode{parenrightBig}{0029}
\pdfglyphtounicode{parenleftbigg}{0028}
\pdfglyphtounicode{parenrightbigg}{0029}
\pdfglyphtounicode{parenleftBigg}{0028}
\pdfglyphtounicode{parenrightBigg}{0029}
\pdfglyphtounicode{braceleftbig}{007B}
\pdfglyphtounicode{bracerightbig}{007D}
\pdfglyphtounicode{braceleftbigg}{007B}
\pdfglyphtounicode{bracerightbigg}{007D}
\pdfglyphtounicode{braceleftBigg}{007B}
\pdfglyphtounicode{bracerightBigg}{007D}
\pdfglyphtounicode{ceilingleftbigg}{2308}
\pdfglyphtounicode{ceilingrightbigg}{2309}
\pdfglyphtounicode{floorleftBigg}{230A}
\pdfglyphtounicode{floorrightBigg}{230B}
\pdfglyphtounicode{parenlefttp}{239B}
\pdfglyphtounicode{parenrighttp}{239E}
\pdfglyphtounicode{parenleftbt}{239D}
\pdfglyphtounicode{parenrightbt}{23A0}
\pdfglyphtounicode{summationtext}{2211}
\pdfglyphtounicode{summationdisplay}{2211}
\pdfglyphtounicode{producttext}{220F}
\pdfglyphtounicode{productdisplay}{220F}
\pdfglyphtounicode{uniontext}{22C3}
\pdfglyphtounicode{uniondisplay}{22C3}
\pdfglyphtounicode{tildewide}{02DC}
\fi
\usepackage{microtype}
\usepackage{amsmath,amssymb,amsthm}
\usepackage{booktabs,tabularx,array,enumitem}
\usepackage{xcolor,tikz}

\usetikzlibrary{arrows.meta}
\usepackage{xurl}
\usepackage{fancyhdr}
\usepackage[unicode,bookmarksnumbered=true,breaklinks=true]{hyperref}
\usepackage{bookmark}
\usepackage[all]{hypcap}
\definecolor{ink}{HTML}{172E46}
\definecolor{lake}{HTML}{006458}
\definecolor{rust}{HTML}{93421D}
\definecolor{blue}{HTML}{315E90}
\definecolor{slate}{HTML}{4B6072}
\hypersetup{colorlinks,linkcolor=blue,citecolor=lake,urlcolor=blue,
 pdftitle={Weighted Steiner Tree and Set Cover in Polynomial Space: Below Base Four Classically and Below Base Two Quantumly},pdfauthor={Lingfa Meng, Quinten Tupker},
 pdfsubject={Polynomial-space exact algorithms and quantum circuits without qRAM}}
\newtheorem{theorem}{Theorem}[section]
\newtheorem{lemma}[theorem]{Lemma}
\newtheorem{proposition}[theorem]{Proposition}
\newtheorem{corollary}[theorem]{Corollary}
\theoremstyle{definition}

\newtheorem{definition}[theorem]{Definition}
\newtheorem{remark}[theorem]{Remark}
\newtheorem*{definitionA}{Definition A}
\theoremstyle{plain}
\newtheorem*{theoremA}{Theorem A}
\newtheorem*{lemmaA}{Lemma A}
\theoremstyle{definition}
\makeatletter
\newcommand{\letterlabel}[1]{\phantomsection\def\@currentlabel{A}\label{#1}}
\makeatother
\newcommand{\adm}[1]{\textup{(\ref{adm:#1})}}
\newcounter{admA}
\newcounter{admS}
\newcommand{\admitem}[2]{\refstepcounter{adm#1}\label{adm:#2}\textup{(\csname theadm#1\endcsname)}\enspace}
\newcommand{\OPT}{\operatorname{OPT}}
\newcommand{\poly}{\operatorname{poly}}
\newcommand{\Oh}{O^{*}}
\newcommand{\ket}[1]{\lvert #1\rangle}
\newcommand{\ourtitle}{Weighted Steiner Tree and Set Cover\\[1pt]in Polynomial Space:\\[1pt]Below Base Four Classically\\[1pt]and Below Base Two Quantumly}
\setlist{itemsep=.28em,parsep=.08em,topsep=.44em,leftmargin=*}
\renewcommand{\arraystretch}{1.11}
\allowdisplaybreaks[2]
\renewenvironment{abstract}{\par\medskip\noindent\textbf{Abstract.}\enspace\ignorespaces}{\par}

\begin{document}
\pdfbookmark[1]{Abstract}{abstract}
\begin{center}
  {\fontsize{16.6}{20}\selectfont\bfseries\color{ink}\ourtitle\par}
  \vspace{9pt}
  \textbf{Lingfa Meng}\quad University of Copenhagen\quad
  \href{mailto:lingfa.meng@sund.ku.dk}{\texttt{lingfa.meng@sund.ku.dk}}\par
  \vspace{3pt}
  \textbf{Quinten Tupker}\quad
  \href{mailto:quintentupker@gmail.com}{\texttt{quintentupker@gmail.com}}
\end{center}
\begin{abstract}
We give polynomial-space algorithms for weighted Steiner Tree on general
undirected graphs and weighted Set Cover on explicit set systems, with
arbitrary nonnegative integer weights encoded in binary. Let $k$ be the
number of terminals or of universe elements. One method gives a quantum
algorithm with $\Oh(2^{9600k/9601})$ work that uses no quantum
random-access memory (qRAM) and a randomized classical algorithm with
$\Oh(4^{9600k/9601})$ time. With exponential space, a second quantum
algorithm uses $\Oh(1.742^k)$ work and $\Oh(2^{0.554k})$ space in the
circuit model with gates between arbitrary wires, again without qRAM.
Each algorithm returns an optimum with bounded error, and $\Oh$ hides
factors polynomial in the input length. Quantum work includes circuit
generation, and space counts classical bits and qubits together. The
polynomial-space improvement is asymptotic. The exponent decreases by
one part in $9601$, and with the parameters of this bound the
algorithms depart from the standard recursion only for Steiner
instances with at least $2^{384}$ terminals.

The standard recursion guesses how the terminals split between two
halves of an optimal tree and recurses on both. We fix a canonical
optimal partition of the terminals into groups whose restriction to any
subset of the groups is again canonical, so that random smaller
subproblems predict part of the split. Either the predictions, tested
against a half that is already guessed, are correct often enough to pay
for themselves, or untested ones cover so many terminals of one half
that guessing the other half becomes cheap. With exponential space we
shrink a table over subsets of terminals in stages, as more of a
guessed order is revealed, and pay for each reversible re-sorting.
\end{abstract}

\section{Introduction}\label{sec:intro}

Cut an optimal Steiner tree into small pieces and group the pieces into
two halves of equal capacity. Which of the $k$ terminals lie in each
half? The standard polynomial-space algorithm
tries all splits and recurses on both halves, which spends about
$k+k/2+k/4+\cdots=2k$ bits of exponent along one path and gives base
four. Quantum search halves this sum and gives base two. We show that
neither base is a barrier in polynomial space, for arbitrary weights
and without quantum random-access memory (qRAM).

Definitions~\ref{def:problem} and~\ref{def:model} fix the problems and
the cost model. A deterministic classical \emph{host} emits every gate
and names its wires, and a read at a superposed address costs a scan of
all cells. We write $\Oh(F)=F\cdot(N+e+1)^{O(1)}$ for input length $N$
and confidence parameter $e\ge1$.

\begin{theorem}[Main theorem]\label{thm:main}
Let $k$ be the number of distinct terminals of a weighted Steiner Tree
instance on a general undirected graph, or the number of elements of a
weighted Set Cover instance on an explicit set system
(Definition~\ref{def:problem}), with nonnegative integer prices of any
bit length. In the model of Definition~\ref{def:model} both problems
admit algorithms with the following worst-case bounds.
\begin{center}\upshape
\begin{tabular}{@{}llcc@{}}
 \toprule
 & Method and model & Work & Space\\
 \midrule
 (a) & Prediction and covering, quantum, no qRAM &
       $\Oh(2^{9600k/9601})$ & polynomial\\
 (b) & Prediction and covering, randomized classical &
       $\Oh(4^{9600k/9601})$ & polynomial\\
 (c) & Progressive refinement, quantum, no qRAM &
       $\Oh(1.742^k)$ & $\Oh(2^{0.554k})$\\
 \bottomrule
\end{tabular}
\end{center}
Each algorithm decides infeasibility exactly. On a feasible instance
every run returns a feasible solution in original identifiers, optimal
with probability at least $1-2^{-e}$ for any integer $e\ge1$. Work
counts gates and classical bit operations on the longest execution
path, including circuit generation in rows (a) and (c) and fresh
random bits in row (b). Space counts classical bits plus qubits. The
$\Oh$ factors are polynomial in the input length $N$ and in $e+1$.
\end{theorem}

Rows (a) and (b) are the main result: one method saves one bit of
quantum exponent, and two of classical exponent, for every $9601$
terminals. Row (c) is a second, independent result on exponential
space without qRAM (Section~\ref{sec:tableidea}).

\paragraph{Context and what is new.}
Base four is what balanced recursion gives in polynomial space, and
the best earlier bounds approach it only from above. For weighted TSP
the same threshold is a stated open question, which the companion
paper~\cite{companionTSP} answers. Both papers start from a canonical
optimum whose restriction to any block is again canonical. New here
are the reduction of Steiner Tree and Set Cover to a partition problem
with this property (Section~\ref{sec:graph}), the dichotomy between
prediction and covering that turns it into a saving
(Section~\ref{sec:orders}), and a statement for every admissible
choice of parameters (Theorem~\ref{thm:param}). The proofs are
self-contained and unconditional.

\paragraph{The benchmarks.}
For Steiner Tree with prices in binary, the best published
polynomial-space bound in $k$ is, to our knowledge, the deterministic
time $4^{(1+\varepsilon)k}n^{O(f(\varepsilon))}$ of Fomin, Kaski,
Lokshtanov, Panolan and Saurabh \cite[Theorem~1.3]{litFKLPS19} on $n$
vertices, for each fixed $\varepsilon>0$. They also give the bases
$7.97$ and $6.751$ with polynomial factors of fixed degree. The bound
$\Oh(2^kW)$ for prices at most $W$ \cite{litNederlof,litLN} is
pseudo-polynomial. For weighted Set Cover the base-four bound follows
through the reduction to $k+1$ terminals (Corollary~\ref{cor:cover}).
Since $\Oh$ is polynomial in $N$, which is at least the number of
sets, the Set Cover bounds are informative only for families of
$2^{o(k)}$ sets; set sizes and frequencies are unrestricted. We know
of no earlier no-qRAM algorithm below base two in polynomial combined
space for either unrestricted problem.
For row (c) the benchmark is the no-qRAM base $\sqrt{3.18184}$, which
we derive from ideas of \cite{litDallant,litADKY} in
Appendix~\ref{app:deductions}.

\subsection{The idea}\label{sec:ideas}

We explain the method behind rows (a) and (b) in a simplified model,
which ignores grids, rounding and lower-order terms and assumes the
samplers of Section~\ref{sec:windows}.

\paragraph{Two bits per label is break-even.}
A classical enumeration (Section~\ref{sec:graph}) reduces both
problems to a partition problem. There are $K$ \emph{labels}, the
terminals and a few dummies, and a large constant number $t$ of
\emph{positions}. Each position receives a \emph{mask} of $K/t$
labels, at a price that depends only on the position and the mask, and
we seek a partition into masks of least total price. A \emph{block} is
a set of positions, its \emph{mass} is the fraction of all positions
in it, and \emph{rate} $b$ means quantum work $2^{bK}$; classical
rates are twice the quantum ones. Given the union of its labels, a
block of mass $v$ is solved at rate $v$: a random split of its $vK$
labels between two halves of its positions is the optimal one with
probability at least $2^{-vK}$, quantum search finds it at rate $v/2$,
and the halves add $v/4+v/8+\cdots$. In this accounting an event of
probability $2^{-\ell K}$ costs rate $\ell/2$, and knowing the masks
of a block of mass $z$ in advance removes rate $z$ from a solve. So
information about the optimum is worth two bits of probability per
label, and the recursion pays exactly this price: its first guess
spends $K$ bits on the union of $K/2$ labels. To go below rate one we
must learn some masks for less.

\paragraph{An advantage gives a saving.}
Take a left block of mass $\tfrac12-w$ and a right block of mass
$R=\tfrac12+w$. An outer search finds the union $\Omega$ of the left
block at rate at most $\tfrac12$ and solves that block, at total rate
$\tfrac12+(\tfrac12-w)=1-w$. Suppose that inside an outer trial we can
produce the true masks of right positions of mass $z$ with probability
$2^{-\ell K}$, at a cost within that of solving the remaining mass
$R-z$. The right side then costs
\[
 \tfrac12+\ell/2+(R-z)=1+w+\ell/2-z,
 \qquad\text{which is at most } 1-w \text{ exactly when }\ \ell\le2z-4w .
\]
An advantage of $\gamma$ bits per label over break-even on mass $z$,
that is $\ell=(2-\gamma)z$, thus yields rate $1-w$ with $w=\gamma z/4$.

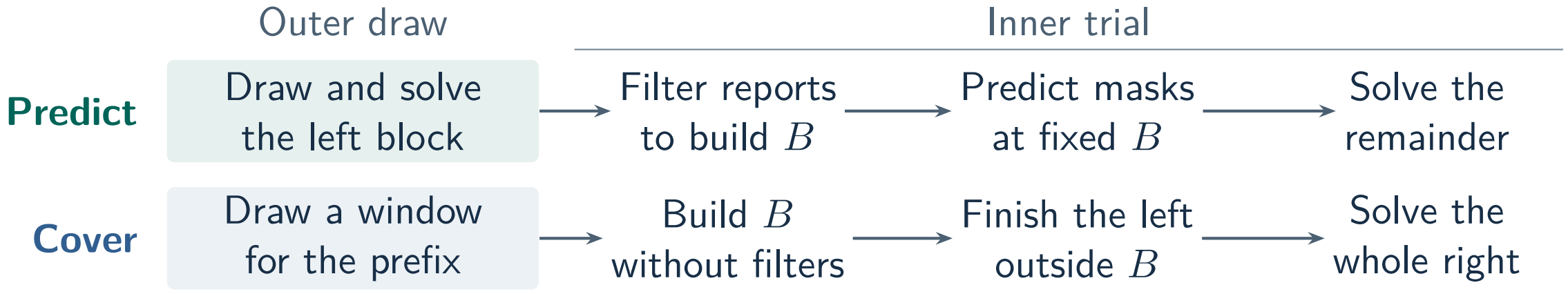
\begin{figure}[htbp]
\centering
\begin{tikzpicture}[x=.01\linewidth,y=1cm,font=\sffamily,
 box/.style={align=center,inner sep=2pt,text=ink},
 link/.style={-{Stealth[length=1.6mm]},draw=slate,thick}]
 \node[text=slate] at (26,2.38) {Outer draw};
 \node[text=slate] at (68,2.38) {Inner trial};
 \draw[slate!75] (39,2.11) -- (97,2.11);
 \node[anchor=east,text=lake,font=\sffamily\bfseries] at (14.2,1.52) {Predict};
 \node[anchor=east,text=blue,font=\sffamily\bfseries] at (14.2,.30) {Cover};
 \node[box,fill=lake!10,rounded corners=2pt,minimum width=.218\linewidth,
 minimum height=.98cm] (p0) at (26,1.52) {Draw and solve\\the left block};
 \node[box,fill=blue!9,rounded corners=2pt,minimum width=.218\linewidth,
 minimum height=.98cm] (c0) at (26,.30) {Draw a window\\for the prefix};
 \node[box] (p1) at (48,1.52) {Filter reports\\to build $B$};
 \node[box] (c1) at (48,.30) {Build $B$\\without filters};
 \node[box] (p2) at (68.5,1.52) {Predict masks\\at fixed $B$};
 \node[box] (c2) at (68.5,.30) {Finish the left\\outside $B$};
 \node[box] (p3) at (89,1.52) {Solve the\\remainder};
 \node[box] (c3) at (89,.30) {Solve the\\whole right};
 \foreach \a/\b in {p0/p1,p1/p2,p2/p3,c0/c1,c1/c2,c2/c3}
    \draw[link] (\a.east) -- (\b.west);
\end{tikzpicture}
\caption{Each inner search reuses the shaded draw. In the lower row a
window supplies candidate prefix masks. The remaining left labels exclude
both those masks and $B$. Both orders verify the completed assignment.
Neither commits the auxiliary reports to it.}
\label{ord:orders}
\end{figure}

\paragraph{Prediction or covering.}
Predictions come from the \emph{canonical} optimum $E$, the optimal
partition that is least in a fixed order of the masks. Restricted to
any block, it is the canonical optimum of that block on the union of
its labels, since a better restriction would improve the whole. By
this \emph{restriction property} a random smaller subproblem, a
\emph{window}, can reproduce the true mask $E_i$ at a position $i$
even when the rest of the window is wrong. Call the right positions
\emph{rows}, and assume that every row $i$ has a sampler whose
\emph{report} equals $E_i$ with probability $2^{-y_iK}$, where $y_i$
amounts to $2+\sigma$ bits per label of the mask: slightly worse than
break-even, whereas we want $2-\gamma$. Let $2^{-q_iK}$ be the
probability that a report at row $i$ avoids $\Omega$. Then
$q_i\le y_i$, since $E_i$ avoids $\Omega$, and $q_i$ has two meanings.
If $\Omega$ is known, the event can be tested, and among the reports
that pass $E_i$ has probability $2^{-(y_i-q_i)K}$: here $q_i$ is a
gain. If $\Omega$ is unknown, an untested report avoids $\Omega$ with
probability $2^{-q_iK}$, and then all its labels can be excluded when
$\Omega$ is guessed, although the report may be wrong: here $q_i$ is
the price of covering these labels. Put $\delta=\sigma+\gamma$
(Figure~\ref{ord:orders}).

\emph{Prediction.} If $\sum_iq_i\ge\delta R$, the rows of mass $z$
with the largest gains have $\sum q_i\ge\delta z$. The outer search
draws $\Omega$, and the inner trial filters the reports of these rows
and predicts their masks with loss
$\ell\le(2+\sigma)z-\delta z=(2-\gamma)z$.

\emph{Covering.} Otherwise some row offers a passing report at a low
price per new label. We put its labels into a set $B$ and compare
again, with filters that also prescribe the number of labels outside
$B$. Either the first case occurs at some stage, or $B$ grows to
$\beta K$ labels, all on the right, at a total price of at most
$\delta R\ln\frac1{1-2\beta}\cdot K$ bits, which the proof bounds by
$\vartheta K$. The search is then reversed: the trial
draws the same reports untested and guesses $\Omega$ outside $B$. For
$(\beta,\vartheta)=(\tfrac25,\tfrac7{30})$, as in
Theorem~\ref{thm:main}, this guess costs
$\log\binom{3K/5}{K/2}\approx0.39K$ bits in place of $K$, and with
blocks of mass about $\tfrac12$ left to solve the rate is about
$(0.23+0.39)/2+\tfrac12\approx0.81$.

\paragraph{What the model omits.}
\emph{The prefix.} A row has a useful window size only relative to a
\emph{prefix} of true masks already known. For a prefix of mass $x$
the loss per label is $2+c$, where $c$ is the slope at $x$ of a
concave correction $f$ that rises with slope $\sigma$ up to a mass
$\bar x$ and then falls with slope $-\gamma$
(Lemma~\ref{lem:windows}). A long prefix needs no dichotomy. A short
one does, and in covering it must itself be found by a window, at
$2+\sigma$ bits per label; for $x$ up to $\bar x=\tfrac15$ this raises
the rate $0.81$ to just below $0.998$. \emph{Sampling.} Windows that
agree with the prefix are exponentially rare, and a staged sampler
must find them within the rate $R-z$. \emph{Unknown choices.} The
rows, their order and the counts of new labels depend on the unknown
optimum. By Lemma~\ref{lem:transfer} one \emph{schedule}, fixed before
any sample is drawn, captures an inverse polynomial share of the
success probability, and the algorithm tries every schedule.
\emph{Bookkeeping.} Masses lie on a grid, labels are padded, and the
coherent solver is only approximately correct.

\paragraph{The theorem in parameters.}
The proof uses its constants only through inequalities.
Definition~\ref{def:admissible} calls a tuple
$(w,z,r,\beta,\kappa,\sigma,\bar x,\vartheta)$ of positive rationals
in stated ranges \emph{admissible} if it satisfies four conditions, and
Theorem~\ref{thm:param} gives, for every admissible tuple and every
fixed $\varepsilon>0$, work $\Oh(2^{(1-w+\varepsilon)k})$ quantumly
and $\Oh(4^{(1-w+\varepsilon)k})$ classically in polynomial space.
Each condition pays for one step. The \emph{stopping condition} makes
the construction of the prefix end while useful windows remain. The
\emph{sampling condition} keeps the sampler within rate $R-z$. The
\emph{filter-loss condition} bounds by $\vartheta$ the price of the
untested reports. The \emph{covering-budget condition} keeps the
covering order below rate $1-w$; the prediction order has rate $1-w$
identically. Theorem~\ref{thm:main} is the instance $w=\tfrac1{9600}$
(Appendix~\ref{app:constants}).

Three relations show why the saving is small. It is a product
$w=\gamma z/4$ of an advantage and a predicted mass. The sampling
condition gives $z<w+r$, where $\tfrac12-r$ is the largest window, and
the stopping condition gives $2r-2r^2<\sigma\bar x$. Finally $\sigma$
and $\bar x$ are limited by the covering budget, which must absorb the
search for the prefix. We did not optimize the constants: a second
admissible tuple gives the exponent $6400k/6401$, neither tuple
maximizes $w$ (Proposition~\ref{prop:open}), and we did not determine
the supremum of admissible $w$. The savings are asymptotic. With the parameters of
Theorem~\ref{thm:main}, on fewer than $2^{384}$ Steiner terminals
($u+1$ for a Set Cover instance on $u$ elements) both algorithms are
the classical recursion of Lemma~\ref{lem:connector}; above this
cutoff they use
$t=9600\cdot2^{114}$ positions, and the polynomial hidden by $\Oh$ has
degree of order $t^2$ in the padded length
(Remarks~\ref{win:constants}, \ref{ord:rem-constants}
and~\ref{bud:rem-depth}).

\paragraph{Structure of the proof.}
Sections~\ref{sec:machine} and~\ref{sec:graph} contain the common
tools: nested amplification (Lemma~\ref{lem:amp}), the reduction to
the partition problem (Lemma~\ref{lem:pieces}), the passage from
threshold tests to an optimal solution (Lemma~\ref{lem:recover}) and
Set Cover (Corollary~\ref{cor:cover}). Section~\ref{sec:prediction}
proves Theorem~\ref{thm:param} in four steps: the \emph{canonical solve} of a block given its union,
at rate equal to its mass (Lemmas~\ref{canon:restriction}
and~\ref{lem:canonical}); \emph{windows}, that is the prefix and the
samplers (Lemma~\ref{lem:windows}); the \emph{transfer} from choices
driven by the optimum to a fixed schedule (Lemmas~\ref{ord:stop}
and~\ref{lem:transfer}); and the \emph{budget}, which bounds the work
of all schedules together (Proposition~\ref{bud:pass}, and
Corollary~\ref{cor:classical} classically).
Section~\ref{sec:mainproof} assembles the theorems.
Section~\ref{sec:sweep} with Appendix~\ref{app:sweep} proves row~(c)
from Sections~\ref{sec:machine} and~\ref{sec:graph} alone. A Lean
formalization certifies Theorem~\ref{thm:main}, with the scope stated
in Section~\ref{sec:formal}.

\subsection{A second result: a table without qRAM}\label{sec:tableidea}

Row (c) is independent of the method above. A dynamic program stores
the cheapest price for each set of labels assigned to an initial
segment of the pieces, one \emph{row} per set, but under quantum
search the index of a desired row is a superposition, and scanning the
table at each query can consume the saving. Instead, the algorithm
lines up the labels in piece order, in \emph{slots}, and guesses
colors of labels subject to prescribed color counts at each cut.
Grouping slots by color gives every row a public address. The
\emph{sweep} extends the table one piece at a time. Finer colors
shrink the table but raise the cost of the search, so we refine in
stages, and a fixed sorting network reversibly transfers the surviving
prices to each new order. Splitting a refinement into $D$ equal steps
keeps the cost of these transfers to a $1/D$ fraction of the rise in
the search rate (Section~\ref{sec:sweep}). Bounding the table and the
search jointly at each of five stages yields the base $1.742$.

\subsection{Comparison with earlier work}\label{sec:related}

\begin{table}[htbp]
\centering\small
\setlength{\tabcolsep}{3.7pt}
\begin{tabularx}{\linewidth}{@{}lcc>{\raggedright\arraybackslash}X@{}}
\toprule
Method & Steiner Tree & Set Cover & Access and scope\\
\midrule
Classical DP & $(2+\varepsilon)^k$ & $2^u$ & Subset tables\\
Classical \cite{litFKLPS19} & $4^{(1+\varepsilon)k}n^{O(f(\varepsilon))}$ & --- &
 Deterministic, polynomial space\\
Classical (here) & $4^{9600k/9601}$ & $4^{9600u/9601}$ & Randomized, polynomial space\\
\midrule
Quantum \cite{litAmbainis}
 & --- & $1.728^u$ & qRAM, unit prices\\
Quantum \cite{litMiyamoto20}
 & $1.812^k$ & --- & Coherent reads, positive prices\\
Quantum \cite{litMiyamoto26}
 & $1.70961^k{}^\dagger$ & $1.70961^u$ & Coherent reads and writes\\
\midrule
Fixed family$^\dagger$ & $(\sqrt{3.18184})^k$ & $(\sqrt{3.18184})^u$ &
 No qRAM, exponential space\\
Progressive refinement (here) & $1.742^k$ & $1.742^u$ & No qRAM, exponential space\\
Prediction and covering (here) & $2^{9600k/9601}$ & $2^{9600u/9601}$ &
 No qRAM, polynomial space\\
\bottomrule
\end{tabularx}
\caption{Running times in the indicated models for $k$ terminals and
$u$ elements, up to polynomial factors, for fixed $\varepsilon>0$.
A dash means no bound quoted here. Appendix~\ref{sec:comparisons} derives the two daggered
comparisons, the first for the Steiner value. The last three rows are
quantum algorithms that pay for coherent access even to classical data.
Both quantum algorithms here count classical bits and qubits together.}
\label{tab:prior}
\end{table}

\paragraph{Classical algorithms.}
The dynamic programs in the first row of Table~\ref{tab:prior}
\cite{litDW,litFKW,litCMZ}, like fast subset convolution
\cite{litBHKK}, use exponential tables. For prices of
arbitrary bit length the polynomial-space algorithms of
\cite{litFGKLS} were improved by the bounds of
\cite[Theorem~1.3]{litFKLPS19} quoted above.
Corollary~\ref{cor:classical} goes below four with bounded error and a
polynomial factor of fixed degree. Appendix~\ref{app:related} gives
the details and compares with bounds in the number of vertices
\cite{litHM}, with Set Cover for small sets and with the Set Cover
Conjecture.

\paragraph{Quantum algorithms with large tables.}
The algorithm of \cite[Theorem~10]{litAmbainis} uses qRAM for cardinality
Set Cover. The time in \cite[Theorem~1 and Algorithm~1]{litMiyamoto20}
presupposes efficient coherent reads of a classical Steiner table.
Miyamoto \cite[Corollary~1 and Appendix~A]{litMiyamoto26} allows unit-time
coherent reads of classical words and reads and writes of quantum words.
For trade-offs between quantum time and qRAM size in such dynamic
programs see also \cite{litCVZZ} (arXiv:2604.02233).

The fixed-family comparison adapts Dallant's search over families of
prefixes \cite{litDallant}. As Miyamoto observes
\cite[p.~3]{litMiyamoto26}, its base is the square root of the classical
space-time product. For the objective that retains complete chains,
the infimum of this square root before pricing the pieces lies
between $\sqrt{3.1818}$ and $\sqrt{3.18184}<1.784$ by
\cite[Theorems~1.1--1.2]{litADKY}. We implement the comparison with
public addresses. Changing families during the search takes us outside
that objective: the $\Oh(1.742^k)$ algorithm improves on this base but
remains slower than the qRAM bound $\Oh(1.70961^k)$.

\paragraph{Quantum algorithms in polynomial space.}
An earlier paper of the first author with Novo, Werner and Bhatt
\cite{litMeng25} studies quantum algorithms for the Steiner value,
including polynomial space. The LAIF note \cite[Section~3]{litLAIFnote}
and Senge \cite[Section~10.10.13]{litLAIF} discuss nested search for
this problem, and the note proposes $\Oh(2^{(1+\varepsilon)k})$ nested
search for positive integer prices under a separator recurrence. The
present paper uses none of these results: we search one split at a
time and evaluate its children successively. For polynomial-space
quantum savings on restricted Set Cover and for the relation to the
companion papers \cite{companionTSP,companionInfo} see
Appendix~\ref{app:related}.

\section{Input, costs and coherent search}\label{sec:machine}

This section fixes the two problems and the cost model and provides
the main quantum tool, an amplitude amplification that keeps its
iteration count in a register, can be nested, and preserves the law of
the output given success (Lemmas~\ref{lem:amp} and~\ref{lem:nest}).

\begin{definition}[The two problems]\label{def:problem}
A \emph{Steiner Tree} instance is a finite undirected graph, possibly
with loops and parallel edges, in which every edge has its own
identifier and a nonnegative integer price in binary, together with $k$
distinct vertices, the \emph{terminals}. A \emph{solution} is a set of
distinct edge identifiers whose edges form a tree containing all
terminals. For $k=0$ the empty set is a solution, and for $k=1$ the
lone terminal without edges is one. A \emph{Set Cover} instance is a
universe of $u$ elements and a list of sets $A_j$, unrestricted in
number and size, each with an identifier $j$ and a nonnegative integer
price $c_j$ in binary. A solution is a set of identifiers whose sets
cover the universe. In both problems the price of a solution is the sum
of the prices of its members, an instance is \emph{feasible} if it has
a solution, and the task is to decide feasibility and to output a
solution of minimum price $\OPT$. The input has $N$ bits. When both
problems are treated together, $k$ also denotes $u$.
\end{definition}

The input is a self-delimiting binary string, and $N$ is counted before
duplicate records are merged. The parser rejects malformed input,
including two records of one identifier that disagree even in the order
of the endpoints. It \emph{interns} the listed names, and only those:
each is replaced by its index in the list of names seen so far. For
$k\le1$ the algorithm returns the solution of
Definition~\ref{def:problem}, even on an empty graph. For $k\ge2$ it
first tests that all terminals share a component. A returned solution
lists original edge identifiers. Section~\ref{sec:cover} treats Set
Cover.

All three bounds extend to arbitrary nonnegative rational edge or set
prices by clearing denominators (Appendix~\ref{app:host}).

\begin{definition}[Model of computation]\label{def:model}
\leavevmode
\begin{enumerate}[label=\textup{(\roman*)},nosep]
\item \emph{Host.} A deterministic classical machine, the \emph{host},
 runs the algorithm with random access to its memory through explicit
 links (Appendix~\ref{app:host}). A quantity is \emph{public} if the host
 holds it as classical data, a function of the input and of earlier
 measurement outcomes only.
\item \emph{Gates.} The host issues instructions serially to a quantum
 processor. An instruction initializes a wire to zero, measures a wire
 in the computational basis, returning one bit, or applies $X$, $H$,
 $Z$, controlled $X$ or Toffoli to arbitrary distinct wires. It consists
 of a constant-size tag and at most three public binary wire numbers.
 A gate list may depend on the input and on earlier outcomes.
\item \emph{No qRAM.} All addresses are public, even when controls are
 in superposition. There is no unit-cost lookup instruction for a
 quantum address, even in a classical table \cite{qQRAM,qSurvey}.
\item \emph{Work.} Each instruction costs one unit, and the host pays
 in bit operations for the generation, addresses, transmission and
 results of all instructions, including inverses and those on disabled
 ticks. Work is counted on the longest execution path, including
 failed trials. The classical algorithm of
 Corollary~\ref{cor:classical} uses the host alone and pays one bit
 operation per fresh random bit.
\item \emph{Space.} We count the peak number of live quantum wires. A
 combined space bound includes the classical store.
\item \emph{Error.} The confidence parameter is a separate integer
 $e\ge1$. Infeasibility must be decided without error. On feasible
 inputs every run must return a solution, optimal with probability at
 least $1-2^{-e}$.
\item \emph{Polynomial factors.} We write
 $\Oh(F)=F\cdot(N+e+1)^{O(1)}$, with constants that depend only on the
 fixed constants of the paper and not on the instance or on $e$.
\end{enumerate}
\end{definition}

Logarithms are binary unless indicated. At padded length $K$
(Section~\ref{sec:canonical}), \emph{rate} $b$ means $\Oh(2^{bK})$
quantum work. Write $\chi=1$ quantumly and $\chi=2$ classically.
Classical work at rate $b$ is $\Oh(2^{\chi bK})$, and a probability
loss of $q$ bits costs $O(2^{\chi q/2})$ repetitions: at most
$2^{(q+5)/2}$ calls in Lemma~\ref{lem:amp} and at most $2^q$ retries in
Corollary~\ref{cor:classical}.

\paragraph{Public addresses.}
To XOR the selected word of a table into a target, the circuit scans
the records in index order. At each record it tests equality of the $a$
address bits, conditionally XORs the $w$ data bits and undoes the test.
This costs $O(L(a+w+1))$ gates for $L$ records, plus the cost of
supplying the data. A \emph{literal} is a classical constant, such as a
price, that the host writes directly into the gate list. It occupies no
quantum register and is paid for at every use. After each measured
trial the host reads all remaining wires and flips the observed ones
back to zero. Discarding the extra outcomes preserves the marginal law
of the reported bits. Appendix~\ref{app:host} specifies the host's
memory and the reversible form of Boolean computations, including how
the host emits the adjoint of a gate list. Both cost polynomial
factors only.

\paragraph{Ranks.}
A \emph{rank} is the binary index of one of $n\ge1$ choices, prepared
by Hadamards in a power-of-two range $P$ with $n\le P\le2n$. It is
valid with probability at least $1/2$ and then uniform below $n$. The rank and its validity flag are retained, and the flags of all
choices used in a candidate are tested (details in
Appendix~\ref{app:host}). A \emph{history} is a computational-basis value
of the registers retained so far: ranks, flags and recorded outcomes.

\paragraph{Controls and clocks.}
Wires $R$ outside the private wires of a unitary circuit $A$ are
\emph{read-only controls} if $A=\sum_x\ket{x}\!\langle x\rvert\otimes A_x$
with a unitary $A_x$ on the private wires for every basis value $x$ of
$R$. A statement \emph{at fixed control value} $x$ concerns $A_x$ on
zero private wires. The public parameter $q$ of the next lemma is its
\emph{clock}, the number of bits of probability that it buys. Its
\emph{clock register} holds a bit $c$ and a count $j$, and a
\emph{tick} is one of its public iterations $i=1,\ldots,J-1$.

\begin{lemma}[Amplification with a retained clock]\label{lem:amp}
Let $A$ be a unitary preparation on $u$ initially zero private wires,
one of them a success bit, with possibly quantum read-only controls.
For a public integer $q\ge0$, put $J=2^{1+\lceil q/2\rceil}$. There is
a unitary preparation $A'$ with the same controls and success bit,
whose private register consists of the $u$ wires of $A$ and a clock
register of $2+\lceil q/2\rceil$ wires, with the following guarantees
at each fixed control value, where $p$ is the success probability of
$A$.
\begin{enumerate}[label=\textup{(\alph*)},nosep]
\item If $p\ge2^{-q}$, the new success probability is at least $1/8$.
\item Zero success stays zero. Nothing is asserted for $0<p<2^{-q}$.
\item For $p>0$ the conditional law of the original private outputs
 given success is preserved: given success, the $u$ original wires are
 in the same state as after $A$ given success, in a product state with
 the clock register.
\item The circuit uses $2J-1$ calls to $A$ or $A^\dagger$, with
 $(2J-1)^2\le2^{q+5}$, plus $O(J(u+q+1))$ gates and $O(u+q+1)$ extra
 wires, namely the clock register and helpers that return to zero.
\end{enumerate}
\end{lemma}

The proof (Appendix~\ref{app:graphproofs}) is amplitude amplification
\cite{qGrover,qBHMT} with a random iteration count
\cite[Lemma~2]{qBBHT} held in the retained clock register. After $j$
iterations the success component is a multiple of the same vector for
every clock value, which gives~(c). The zero test of each reflection
covers all private wires of $A$, including descendant clocks, and
excludes the controls and the current clock.

Read-only controls give a separate unitary block for each control
string, even with an entangled reference. Conditioning can reweight
different strings. For a child controlled by a retained uniform
rank, the success probability before amplifying the joint preparation
is the average of the child probabilities by orthogonality.

\begin{lemma}[Cost of nested amplifiers]\label{lem:nest}
Fix a nesting depth $m$. For $j=1,\ldots,m$ let level $j$ be an
amplifier of Lemma~\ref{lem:amp} with clock $q_j$ around a preparation
that performs $a_j$ local operations on $u_j$ wires introduced at this
level and, for $j<m$, calls level $j+1$. Level $1$ is entered once. Let
$M_j=2J_j-1$ and $P_j=\prod_{i\le j}M_i$. Then each local operation and
wire of level $j$ is charged $P_j$, the product of the call counts
through its level:
\[
 \text{work}=O\Bigl(\sum_{j=1}^m P_j\,(a_j+u_j+q_j+1)\Bigr),
\]
and $O\bigl(\sum_j(u_j+q_j+1)\bigr)$ wires are live at any time,
independently of the multipliers.
\end{lemma}

The proof is in Appendix~\ref{app:graphproofs}.
The same charging applies when a preparation calls several amplifiers
in sequence. Sections~\ref{sec:budget} and~\ref{sec:sweep} use it.

\section{From trees to partitions of labels}\label{sec:graph}

Following the idea of guessing attachment vertices in
\cite{litFKW}, a classical enumeration fixes where the small pieces of
a tree meet and how many terminals each piece serves. A proposed set
of terminals for one piece can then be priced independently of all
other assignments, and the search only has to assign terminals to
pieces. Appendix~\ref{app:graphproofs} contains the proofs of this
section.

Give each distinct terminal a \emph{label} whose \emph{site} is that
vertex. Write $[K]=\{1,\ldots,K\}$ for the labels, initially $K=k$.
The cutting argument also allows distinct labels at a common site.
The dummy labels in Section~\ref{sec:prediction} enter after cutting.
Discard loops and write $U$ for the sum of initial prices, counting
each remaining identifier once. Keep the $n$ vertices in the list
of endpoints and sites, even through subsequent edge deletions.
After the preliminary cases of Section~\ref{sec:machine} we have
$k\ge2$ and can save a feasible tree from the initial connectivity
test for use if the search fails.

\subsection{Public attachment vertices}

A \emph{description} is an ordered tree (a rooted tree with linearly
ordered children) of $a$ pieces numbered in preorder. Piece $i$ has a root vertex $u_i$, a nonnegative integer
load $p_i$ and a list of \emph{sockets}, the roots of its children.
Put $b_0=0$ and $b_i=\sum_{j\le i}p_j$, requiring $b_a=K$.
An \emph{assignment} partitions $[K]$ into sets $D_i$ of sizes $p_i$.
A \emph{connector} of piece $i$ is a connected subgraph containing its
root, its sockets and the sites of
$D_i$. It may pass through any other sites. We sum the prices of the
connectors, charging a shared edge once per use.

\begin{lemma}[Cutting and gluing]\label{lem:pieces}
Let $K\ge1$ and let $q\ge1$ be an integer. Call a description
\emph{bounded} if
\[
 a\le a_* = 1+\lfloor K/q\rfloor,\qquad
 p_i\le p_*=\min\{K,\max(1,2q-2)\}\quad\text{for all } i.
\]
For every instance the minimum price over all bounded
descriptions, assignments and connectors equals the minimum price
$\OPT$ of a tree containing the sites of all labels. On an infeasible
instance every description and assignment has a piece without
connector, and with the clipped sums of Section~\ref{sec:pricing} the
minimum equals the failure value $C$.
For constant $a_*$
the bounded descriptions can be listed in polynomial time. In particular,
for fixed rational $0<\xi\le1/4$ and $K\ge1/\xi$, taking
$q=\lfloor\xi K/2\rfloor+1$ gives $p_i\le\xi K$ and $a\le5/\xi$.
\end{lemma}

For the cut one roots an optimum tree and works upwards, detaching the
fragment below a node as a piece as soon as it holds at least \(q\)
labels; this bounds the loads and the number of pieces and charges no
edge twice. Conversely, connectors glued at their sockets form a
connected subgraph through all sites, and discarding duplicate edges
and cycles cannot increase the price. Appendix~\ref{app:graphproofs}
gives the proof, and Figure~\ref{fig:pieces} shows why an individual
assignment can overpay.

\begin{figure}[htbp]
\centering
\begin{minipage}[c]{.44\linewidth}
\centering
\begin{tikzpicture}[x=1cm,y=1cm,font=\normalsize,
  vertex/.style={circle,draw=ink,thick,fill=white,inner sep=2pt},
  terminal/.style={circle,fill=ink,inner sep=2pt}]
  \node[vertex] (x) at (-1.36,0) {$x$};
  \node[vertex] (y) at (0,0) {$y$};
  \node[vertex] (z) at (1.36,0) {$z$};
  \draw[ink,very thick] (x)--node[above] {$4$} (y)
                       (y)--node[above] {$2$} (z);
  \foreach \heighty/\lname/\rname in {.84/a/d,0/b/e,-.84/c/f}{
    \node[terminal,label=left:$\lname$] (left\lname) at (-2.4,\heighty) {};
    \node[terminal,label=right:$\rname$] (right\rname) at (2.4,\heighty) {};
    \draw[lake,thick] (x)--(left\lname);
    \draw[blue,thick] (z)--(right\rname);
  }
\end{tikzpicture}
\end{minipage}\hfill
\begin{minipage}[c]{.54\linewidth}
\centering
\setlength{\tabcolsep}{4pt}
\begin{tabular}{@{}ccccc@{}}
\toprule
Root & Sockets & Load & Labels & Cost\\
\midrule
$y$ & $x,z$ & $0$ & $\varnothing$ & $6$\\
$x$ & none & $3$ & $a,b,c$ & $3$\\
$z$ & none & $3$ & $d,e,f$ & $3$\\
\bottomrule
\end{tabular}
\end{minipage}
\caption{Six terminal leaves with pendant edges of price one.
At $q=3$, cutting at $x,z$ leaves a parent of load zero and price
six. The first three columns specify the description. Exchanging
$c,d$ makes both children pay for the central path as well, raising
the unclipped sum from $12$ to $24$. The union still costs $12$.}
\label{fig:pieces}
\end{figure}

There are $a-1$ sockets in total, counted with repetition. Once
$\xi$ is fixed, all their locations can be supplied as public
constants for each trial, at the cost of a polynomial whose degree
depends on $\xi$.

\subsection{Pricing a piece}\label{sec:pricing}

On the current graph with $m'$ edges and price sum $S$, every finite
minimum connector costs at most $S$. Write $C=S+1$ for failure and
$L_i(D)$ for the minimum price of piece $i$ on labels $D$, returning
$C$ if impossible. In the following local table and in
Section~\ref{sec:sweep} use $x\oplus_C y=\min(C,x+y)$, adding with
a carry before clipping. Section~\ref{sec:prediction} instead adds
feasible piece prices without clipping.

\begin{lemma}[Local table]\label{lem:local}
With a fixed bound on the socket count, $L_i(D)$ for $|D|=p_i$
can be computed reversibly with $\Oh(3^{p_i})$ work and qubits,
even for sites supplied in superposition.
\end{lemma}

The proof is a layered, reversible form of the subset recurrence of
Dreyfus and Wagner \cite{litDW}.
The table of Lemma~\ref{lem:local} occupies $3^{p_i}$ qubits up to a
polynomial factor. Only the algorithm of Section~\ref{sec:sweep} uses
it at this size. The polynomial-space algorithm uses
Lemma~\ref{lem:connector}, which calls the table only at
polynomial size. The socket bounds give fixed but large factors:
$3^{5/\xi}$ here and $16^{\lceil5/\tau\rceil}$ in
Section~\ref{sec:canonical}.

\begin{lemma}[Classical connector]\label{lem:connector}
For $r$ required sites, including any root and sockets, one can
determine feasibility and minimum price in $16^r\poly(N)$ classical
work and polynomial space.
\end{lemma}

The proof splits the required sites at a vertex into two parts of
between $r/3$ and $2r/3$ sites, recurses on both and uses the table of
Lemma~\ref{lem:local} at polynomial size at the leaves.
Either recurrence solves the entire graph directly on any fixed
bounded range of $k$, including the cases below our size cutoffs.

\subsection{From threshold tests to original edges}\label{sec:recover}

All three algorithms decide thresholds, and this subsection turns
such decisions into an optimal tree. For an integer $T\in[0,U]$, ask
whether the current graph has a tree spanning the terminals at price
at most $T$. A \emph{pass} is one run of a threshold test through all
its public choices, for one graph and one threshold.
By Lemma~\ref{lem:pieces}
it suffices to find
a legal assignment with feasible connectors and sum at most $T$.
For a clipped total $F$ use
\[
                         F\le\min(T,S).
\]
Indeed a cut optimum costs at most $S$ whenever feasible.
The comparison excludes the current failure value even after
deletions. With unclipped totals check
feasibility separately.

\begin{lemma}[Recovery from threshold tests]\label{lem:recover}
Let the instance be feasible with $k\ge2$. Suppose that on every graph
obtained from the input by deleting edges and for every integer
$T\in[0,U]$ the passes of a threshold test satisfy:
\textup{(i)} if no tree spanning the terminals has price at most $T$,
no pass accepts; \textup{(ii)} otherwise some public guess tried by a
pass succeeds with probability at least $1/16$ on fresh randomness or
registers. Then bisection on $T$ followed by one deletion test per
edge (the procedure in the proof) returns a feasible tree in original
identifiers on every run, optimal with probability at least
$1-2^{-e}$. With $m_0$ initial edges and
$Q=\lfloor\log(U+1)\rfloor+1+m_0$ it makes at most
$16Q(e+\lceil\log Q\rceil)$ passes and otherwise uses polynomial
classical work and space.
\end{lemma}

Proposition~\ref{bud:pass}, Corollary~\ref{cor:classical} and the proof
of Theorem~\ref{thm:sweep} establish (i) and (ii) for the three
algorithms.

\subsection{Unrestricted weighted Set Cover}\label{sec:cover}

We use Set Cover as in Definition~\ref{def:problem}, with set sizes
and family size unrestricted. The parser merges repeated identifiers
after checking that their records agree, and it keeps equal sets with
distinct identifiers.

\begin{corollary}[Weighted Set Cover]\label{cor:cover}
All three algorithms retain their work and space bounds with $u$
in place of $k$. They decide infeasibility exactly. On feasible
inputs every run returns a cover in original identifiers, optimal
with probability at least $1-2^{-e}$.
\end{corollary}

The proof joins a root to a vertex for each set $A_j$ by an edge of
price $c_j$ and each element to the sets containing it by edges of
price $L=1+\sum_jc_j$. With the root and the elements as terminals,
$\OPT_{\rm tree}=uL+\OPT_{\rm cover}$.

\section{Polynomial space by prediction and covering}\label{sec:prediction}

This section proves rows (a) and (b) of Theorem~\ref{thm:main} in the
parameterised form of Theorem~\ref{thm:param} below. Its first four
subsections are the four steps of Section~\ref{sec:ideas}: the
canonical solve, windows, the transfer to a fixed schedule, and the
budget. The constants enter only through the inequalities of the
following definition, and each step cites the one it needs.
Throughout, \(k\) and \(K\) count real and padded labels.

\begin{definitionA}[Admissible parameters]\letterlabel{def:admissible}
Let \((w,z,r,\beta,\kappa,\sigma,\bar x,\vartheta)\) be a tuple of
positive rationals in the ranges
\par\smallskip{\centering
\admitem{A}{range}\(2w\le z,\quad r<\tfrac12,\quad
 \beta<\tfrac12,\quad \sigma\le1\)
 \qquad and\qquad
\admitem{A}{progress}\((1-\kappa)R\ge\tfrac12,\)\par}
\smallskip\noindent
where \(R=\tfrac12+w\). Put \(\gamma=4w/z\) and
\(f(x)=\min\{\sigma x,\ \sigma\bar x-\gamma(x-\bar x)\}\). The tuple is
\emph{admissible} if it satisfies the following four conditions.
\begin{description}[leftmargin=1.5em,itemsep=.2em,font=\normalfont]
\item[\admitem{A}{stop}\emph{Stopping condition}:]
 \(f(\tfrac12-r)>2r-2r^2\). It forces the chain of prefixes in
 Lemma~\ref{lem:windows}(a) to stop before mass \(\tfrac12-r\), so
 that every remaining position has a window size at which its true
 mask costs at most \(2+f'_+\) bits per label~\eqref{win:witness}.
\item[\admitem{A}{sampler}\emph{Sampling condition}:]
 \(\sigma^2/16<w+r-z\). It keeps the staged sampler of
 Lemma~\ref{lem:windows}(b),(c), with all its repetitions, within the
 rate \(R-z\) of the solve that follows the predictions.
\item[\admitem{A}{filters}\emph{Filter-loss condition}:]
 \(\tfrac34(\sigma+\gamma)R\,\log\frac1{1-2\beta}<\vartheta\). It
 bounds by \(\vartheta\) bits per label the probability lost when the
 covering order draws its auxiliary reports without
 filters~\eqref{ord:loss}.
\item[\admitem{A}{cover}\emph{Covering-budget condition}:]
 \((1+\sigma/2)\bar x+\vartheta/2+\tfrac5{24}(\tfrac12-w-\bar x)
 +2R-\beta<1-w\). It keeps the covering order below rate \(1-w\) for
 every prefix of mass less than \(\bar x\), in the
 budget~\eqref{bud:cap}.
\end{description}
The \emph{slack} \(\zeta>0\) of an admissible tuple is the least
difference of the two sides in \adm{stop}, \adm{sampler}
and~\adm{cover}.
\end{definitionA}

Here \(w\) is the saving in the rate, \(z\) the predicted mass,
\(\tfrac12-r\) the largest window, \(\sigma\) and \(-\gamma\) the
slopes of the correction \(f\) before and after \(\bar x\), \(\beta\)
the covering threshold, \(\vartheta\) the loss allowed for omitted
filters, and \(\kappa h\) the least share of new labels in an
auxiliary report. Since \(2w\le z<w+r\) by \adm{range}
and~\adm{sampler}, we have \(w<r\) and \(z<R\), and
\(1-R-x>r-w>0\) whenever \(x<\tfrac12-r\). An admissible tuple fixes
the exponent. The remaining choices only have to be large or small
enough, and they can always be made.

\begin{lemmaA}[Sizes]\letterlabel{lem:sizes}
Let a tuple be admissible with slack \(\zeta\), and let
\(0<\Lambda\le w/3\) be rational. Then there are positive integers
\(t,s,n_0\) satisfying the following \emph{size conditions}, in which
\(h=1/t\), \(D=\lceil\log t\rceil\) and
\(b_0(n)=3(s+3)t+10st(n+4)+2\).
\par\smallskip\noindent\hspace*{1.5em}%
\begin{tabular}{@{}l@{\qquad}l@{}}
\admitem{S}{grid}\(t/2,\ wt,\ zt,\ rt\in\mathbb Z\) and
 \(s\ge\beta/\kappa+1\); &
\admitem{S}{overhead}\(2^{-D}\le\Lambda\le w/3\),
 \((7D/2+10)h<\Lambda\);\\[1pt]
\multicolumn{2}{@{}l@{}}{\admitem{S}{slack}\(4h+5t\,2^{-n_0}\le\zeta\),
 \(\beta+h<\tfrac12\) and
 \(\tfrac34(\sigma+\gamma)R\,\log\frac1{1-2\beta-2h}\le\vartheta\);}\\[1pt]
\multicolumn{2}{@{}l@{}}{\admitem{S}{cutoff}%
 \(b_0(n_0)+12\le\Lambda2^{n_0}\).}
\end{tabular}\par\smallskip\noindent
A quadruple \((\Lambda,t,s,n_0)\) satisfying
\adm{grid}--\adm{cutoff} is called \emph{sizes} for the tuple.
\end{lemmaA}

\begin{proof}
Choose an integer \(s\ge\beta/\kappa+1\), and let \(t\) run through
the multiples of twice a common denominator of \(w,z,r\), which
gives~\adm{grid}. As \(t\to\infty\) both \(2^{-D}\le1/t\) and
\((7D/2+10)/t\) tend to zero, so~\adm{overhead} holds for all large
such \(t\). So do \(4h\le\zeta/2\) and \(\beta+h<\tfrac12\), and so
does the last inequality of~\adm{slack}: its left side is continuous
in \(h\) and at \(h=0\) is less than \(\vartheta\) by~\adm{filters}.
Fix such a \(t\). Now \(s\) and \(t\) are fixed, \(b_0(n)\) is linear
in \(n\), and \(5t\,2^{-n}\to0\). Hence \(5t\,2^{-n_0}\le\zeta/2\)
and~\adm{cutoff} hold for all large \(n_0\), and no condition on \(t\)
or \(s\) involves \(n_0\).
\end{proof}

Here \(t\) is the number of positions, \(\Lambda\) bounds the
overheads in the rate, \(st\) bounds the number of auxiliary reports,
and the algorithm departs from the classical recursion for
\(k\ge2^{n_0}\). We use two consequences repeatedly.
By~\adm{overhead}, \(t\ge4\). For \(k\ge2^{n_0}\), \adm{cutoff} gives
\(2t\le b_0(n_0)+12\le\Lambda k\), hence \(7\le\Lambda k\) and
\(K\ge k\ge8\).

\begin{theoremA}[Parameterised main theorem]\letterlabel{thm:param}
For every admissible tuple with sizes \((\Lambda,t,s,n_0)\), rows
\textup{(a)} and \textup{(b)} of Theorem~\ref{thm:main} hold with work
\(\Oh(2^{(1-w+5\Lambda)k})\) and \(\Oh(4^{(1-w+5\Lambda)k})\), where
the factors hidden by \(\Oh\) depend on the sizes. Hence each
admissible tuple gives \(\Oh(2^{(1-w+\varepsilon)k})\) and
\(\Oh(4^{(1-w+\varepsilon)k})\) for every fixed \(\varepsilon>0\).
\end{theoremA}

The second sentence follows from the first by Lemma~\ref{lem:sizes}
with \(\Lambda\le\min\{\varepsilon/5,w/3\}\). Of the \(5\Lambda\), the
budget~\eqref{bud:cap} accounts for \(3\Lambda\), the padding
\(K\le(1+\Lambda)k\) for one \(\Lambda\) and the additive constant
\(7\le\Lambda k\) for the last. Appendix~\ref{app:constants} evaluates
the conditions at the tuple and sizes of Theorem~\ref{thm:main}, gives
a second admissible tuple with \(w=1/6400\), and shows that both lie
in an open set of tuples satisfying all the inequalities
(Proposition~\ref{prop:open}). From now on we fix an admissible tuple
with sizes.

\subsection{Solving a block given its union}\label{sec:canonical}

The first step is a solver for the partition problem on a block of
positions, given the union of the labels placed there. Its answer is
the canonical optimum, so that answers on overlapping blocks agree
(Lemma~\ref{canon:restriction}). It runs coherently at a rate equal to
the mass of the block, with a controlled error when a caller runs it
forwards and backwards on superpositions (Lemma~\ref{lem:canonical}).

A canonical solve uses \(t\) positions and at most \(D\) levels of
subdivision, and we put \(\tau=\Lambda/(2t)\). We work on the large
branch \(k\ge2^{n_0}\). There \(2t\le\Lambda k\), so \(\tau k\ge1\), as
Lemma~\ref{lem:pieces} requires, and \(t/K\le t\,2^{-n_0}<\zeta\)
by~\adm{slack}.

\paragraph{Equal quotas.}
Fix a threshold \(T\in[0,U]\) on the current graph. We apply
Lemma~\ref{lem:pieces} with \(q=\lfloor\tau k/2\rfloor+1\)
to the \(k\) real labels, one per distinct terminal.
For each description of total load \(k\), its at most
\(5/\tau\) pieces are distributed among \(t\) groups, which we call
\emph{positions} and number \(1,\ldots,t\). In description order each
piece is assigned to a position
of least current load, with ties broken by index. The resulting
description with its grouping is a \emph{template}. The load before
the last insertion at a position was at most \(k/t\), and each
piece adds at most \(\tau k\). Thus we can give every position
exactly \(hK\) labels by setting
\begin{equation}\label{eq:canonical-padding}
 K=t\lceil k/t+\tau k\rceil,\qquad
 k\le K\le(1+\Lambda/2)k+t\le(1+\Lambda)k ,
\end{equation}
using \(2t\le\Lambda k\). The \(K-k\) new labels are distinct dummies
without sites. The
unused quotas sum to their number, so every real allocation extends
to a padded one.

\begin{definition}[Position, mask and price]\label{canon:position}
Fix a template. A \emph{position} is one of its \(t\) groups of
pieces. A \emph{block} is a set \(I\) of positions, of \emph{mass}
\(v=|I|/t\). A \emph{mask} at a position is a set of \(hK\) padded
labels placed there. Its \emph{price} \(a_i(M)\), for a mask \(M\) at
position \(i\), is the minimum sum of piece prices over feasible
allocations of its real labels to the pieces at \(i\) respecting all
their loads. Every root and socket is included, even for a piece of
load zero. A position with no pieces accepts just dummy labels at cost
zero. For a wrong real count or an infeasible allocation problem the
price is the \emph{penalty} \(\Pi=1+\lceil5/\tau\rceil U\), and the
mask is \emph{invalid}.
\end{definition}

The penalty is kept through all deletions. It exceeds every valid
aggregate since each feasible piece costs at most the initial price sum
\(U\). Prices are added without clipping.

\begin{definition}[Canonical integer and canonical assignment]
\label{canon:integer}
Let \(I\) be a block of mass \(v\) and \(L\) a set of \(vK\) labels.
The \emph{canonical integer} of \((I,L)\), the \emph{key}
of~\cite{companionTSP}, is the minimum, over all partitions
\((M_i)_{i\in I}\) of \(L\) into masks at the positions of \(I\),
allowing penalties, of
\[
 2^{tK}\sum_{i\in I}a_i(M_i)
       +\sum_{i\in I}2^{(t-i)K}[M_i],
\]
where \([M]=\sum_{j\in M}2^{j-1}\) encodes the \(K\)-bit
characteristic vector of \(M\). The low fields of absent positions
are zero. Positions keep their indices \(1,\ldots,t\) in the original
order even in recursive calls. The minimizer is the \emph{canonical
tuple} of \((I,L)\), and for all positions and all labels the
\emph{canonical assignment} of the template.
\end{definition}

The low fields determine the tuple, so the canonical tuple is unique,
including when every partition incurs a penalty. Choices within a piece
or within a position need not be unique.

\begin{lemma}[Restriction property]\label{canon:restriction}
Let \((M_i)_{i\in I}\) be the canonical tuple of \((I,L)\) and let
\(I'\subseteq I\). Then \((M_i)_{i\in I'}\) is the canonical tuple of
\(\bigl(I',\bigcup_{i\in I'}M_i\bigr)\).
\end{lemma}

\begin{proof}
The expression minimized in Definition~\ref{canon:integer} is its
sum over \(I'\) and over \(I\setminus I'\): prices add without
clipping, and the low fields of disjoint blocks occupy disjoint bit
ranges below \(2^{tK}\). A tuple on \(I'\) and the labels
\(\bigcup_{i\in I'}M_i\) with a smaller value than the restriction
would, on replacing it, leave the other summands unchanged and give a
partition of \(L\) on \(I\) with a strictly smaller integer.
\end{proof}

The companion paper~\cite{companionTSP} uses the same property for
tours. Clipping could destroy strict improvement. For instance, adding
five to prices one and two makes them tie at cap six.
Appendix~\ref{app:related} compares with restriction arguments for Set
Cover and Set Partitioning \cite{litCMZ,litKKN,litGaspers}.

On a true threshold, Lemma~\ref{lem:pieces} supplies a template
admitting price at most \(T\). We fix one such template for the success
proof and write \(E=(E_1,\ldots,E_t)\) for its canonical assignment on
all labels. It incurs no penalty. By Lemma~\ref{canon:restriction}, for
any block \(I\), knowing just \(\bigcup_{i\in I} E_i\) lets us recover
every \(E_i\) in the block by solving that smaller problem. Conversely,
a valid partition of price at most \(T\) on any template certifies the
threshold by gluing its pieces.

\paragraph{Generating prices.}
A public mask at a position is priced by enumerating the allocations
of its real labels to the pieces there and running
Lemma~\ref{lem:connector} on each piece, in polynomial space and with
work at most \(\Oh((5/\tau)^{hK}16^{hK})\) per mask
(Appendix~\ref{app:canonical}).

Scan all positions and all \(\binom K{hK}\) masks per position in
public order. At each address test equality with the query position
and mask, XOR the literal price and validity bit into the targets
on equality, then undo the comparison. Each well-shaped address
matches exactly once, including a physically invalid mask.
An address of the wrong shape has no match. The generator can
enumerate subsets by increasing rank, decoding each by binomial
counts in polynomial time. It regenerates prices in reverse order
for the inverse scan. It never reads a quantum index or stores
the price table. Since
\(\binom K{hK}h^{hK}\le(1+h)^K\le\exp(hK)\le4^{hK}\),
even charging disabled operations in full gives scan rate at most
\begin{equation}\label{eq:canonical-scan}
 h\bigl(\log(4t)+\log(5/\tau)+4\bigr)\le(3D+10)h .
\end{equation}
Here \(\log(5/\tau)=\log 10+\log(1/\Lambda)+\log t<2D+4\)
by~\adm{overhead}.

\paragraph{A reversible interface.}
Let \(c\) specify the block and its union by characteristic vectors.
For public mass \(v\), let \(\nu(c)\) check that their weights
are \(vt\) and \(vK\). Use \(c^*=c\) on success and a fixed legal
pair of those sizes otherwise. Write \(A(c^*)\) for the canonical
integer. In particular a legal pair requiring a penalty keeps its
own integer and has \(\nu(c)=1\).

\begin{lemma}[Coherent canonical solve]\label{lem:canonical}
For any integer \(\omega\ge0\), there is a unitary that sends
\((c,y,b,z)\) to
\[
 (c,y\oplus A(c^*),b\oplus\nu(c),z)
\]
with Euclidean error at most
\(2^{-\omega}\) on clean private work \(z=0\). The same bound holds for the inverse.
Both bounds allow arbitrary superpositions, caller targets \(y,b\)
and reference systems. Each direction uses at most \(2^{K(v+\Lambda)}\poly(N+e+\omega+1)\) work and
\(\poly(N+e+\omega+1)\) combined space.
\end{lemma}

The construction does not depend on the confidence parameter \(e\),
which appears only to match the \(\Oh\) convention: the bounds hold with
\(\poly(N+\omega+1)\). Appendix~\ref{app:pass} chooses \(\omega\).

\begin{proof}
The key step is one trial on a block with more than one position.

\emph{One trial on a larger block.} For a block with more than one
position the circuit splits the positions as evenly as possible in increasing index order. It
gives the \(vK\) labels independent fair bits choosing their sides. It
scans all \(K\) labels and computes each included label's rank by
counting earlier ones. A scan of all \(vK\) bits selects the bit of that
rank. The circuit checks the counts and computes the two child integers
successively on the resulting unions. Their separate targets are kept
through the comparison until the preparation is reversed. On bad counts
the circuit retains failure and uses legal dummy unions. These list
operations take polynomial reversible work by scanning the
characteristic vectors.

First suppose that child XORs are exact. A split is accepted if the
counts pass and the sum of the two integers is at most a trial bound.
Every legal split gives a partition, and the split induced by the
canonical partition gives its exact integer by
Lemma~\ref{canon:restriction}. Thus if the bound is below \(A(c^*)\) the
acceptance probability is zero. Otherwise it is at least \(2^{-vK}\),
even for a penalized minimum. We apply Lemma~\ref{lem:amp} with
\(q=vK\).

\emph{Remaining steps.} Appendix~\ref{app:canonical} treats the empty
block and singletons by the exact scan, finds \(A(c^*)\) by bisection
over the trial bound with amplified trials, and completes the
induction: with child calls at precision
\(\omega+1+\lceil\log J_1\rceil\), where \(J_1\) is the public number
of immediate child calls, the conjugated copy of the answer has error
at most \(2^{-\omega}\) on clean private work, and the wires add over
the at most \(D\) depths to a polynomial number.

\emph{Work.}
At mass \(v\) the multiplier for the larger child cost is at most
\(2^{vK/2}\) times a polynomial. These polynomial factors multiply
only over fixed depth. At depth \(i\) there are at most
\(\lceil vt/2^i\rceil\) positions in a call, so including
\eqref{eq:canonical-scan} the rate is at most
\[
 \frac h2\sum_{i=0}^{D-1}\left\lceil\frac{vt}{2^i}\right\rceil
       +(3D+10)h
 \le v+(7D/2+10)h < v+\Lambda
\]
by~\adm{overhead}.\qedhere
\end{proof}

Sections~\ref{sec:windows} and~\ref{sec:orders} use ideal canonical
XORs; Appendix~\ref{app:pass} charges their replacement.

\subsection{Choosing a prefix and sampling its extensions}\label{sec:windows}

The second step turns the canonical solve into a source of candidate
masks. To suggest a mask on the right we solve a random smaller
problem, a window, and keep its answer only if it agrees with the
masks already known. A position might rarely give the desired mask at
one window size and do much better at another.
Lemma~\ref{lem:windows} chooses which positions to learn first, the
prefix, so that every remaining position has a useful size; this uses
the stopping condition. It then tests agreement with the prefix in
stages, keeping the most frequently repeated tests small, so that
sampling stays within rate \(R-z\); this uses the sampling condition.

By the size condition~\adm{grid} of Lemma~\ref{lem:sizes}, the masses
\(R,z,r\) and \(1/2\) lie on the grid of step \(h\).

\paragraph{What a window reveals.} We fix the successful template and
its canonical assignment \(E\) (Definition~\ref{canon:integer}).

\begin{definition}[Prefix, window and report]\label{win:def-window}
A \emph{prefix} \(P\) is a list of distinct positions, in any order,
each with its true mask \(E_i\). Listing does not change the tie rule.
Its \emph{mass} \(x\) is that of its set of positions, and \(P+i\)
appends the true mask at a further position \(i\). For a grid point
\(d\le 1/2\), a \emph{window} of size \(d\) is a set of \(dt\)
positions and a set of \(dK\) labels with their canonical tuple, even
if it incurs penalties. It \emph{agrees} with \(P\) if it contains the
listed positions with their prescribed masks. Its \emph{report} at a
position \(i\) is the mask it assigns to \(i\), or the symbol \(\bot\),
distinct from any mask, if \(i\) is not among its positions.
\end{definition}

For \(x\le d\), let \(N_d(P)\) count the windows of size \(d\)
agreeing with \(P\). This is positive by restricting \(E\) to any \(dt\) positions
containing the list (Lemma~\ref{canon:restriction}). Define
\begin{equation}\label{win:loss}
 H_K(d)=\frac{\log\binom K{dK}}K,\quad
 p_d(P)=H_K(d)+\frac{t-\log N_d(P)}K,\quad
 e_d(P)=p_d(P)-2x .
\end{equation}
Given valid ranks, the negative log probability of agreement is
\(Kp_d(P)-[t-\log\binom{t}{dt}]\).
The bracket is the extra charge for choosing positions. Thus \(p_d(P)\ge0\),
and drawing the two sets by independent padded ranks gives the
specified prefix with probability at least \(2^{-Kp_d(P)-2}\)
at rate \(d+\Lambda\). Invalid ranks give no window. Conditional
on agreement and validity, the window is uniform among the
\(N_d(P)\) possibilities. For \(d\ge x+h\) the chance of also
seeing \(E_i\) is exactly
\[
 \frac{N_d(P+i)}{N_d(P)}
   =2^{-K(p_d(P+i)-p_d(P))}.
\]
Thus \(p_d\) cannot decrease, and \(t/K\) cancels from the conditional
loss. We subtract \(2x\) in~\eqref{win:loss} since amplification
of a loss \(2x\) costs exactly the rate \(x\) saved by removing
mass \(x\) from a solve.

\paragraph{A common lower bound.}
We keep \(e_d\) above a common function of \(x\) at every allowed size.
If adjoining a mask violates the bound at some size, that size is used
to predict the mask. The slope controls the loss on a single mask.
The rise over a longer interval controls the sampling cost.
With \(f\) as in Definition~\ref{def:admissible}, set
\[
 c=f'_+(x),\qquad \delta=c+\gamma .
\]
Thus \((c,\delta)=(\sigma,\sigma+\gamma)\) for \(x<\bar x\) and
\((-\gamma,0)\) thereafter. The threshold for agreement in~\eqref{win:loss} is therefore
\(2x+f(x)\) bits per label. On the falling segment the loss for
predicting each mask will be strictly below \(2h\). On the rising
segment we aim for the same saving on average by an extra test.
The shift \(\gamma\) in \(\delta\) sets the target saving of
\(\gamma z=4w\) over mass \(z\).

\begin{definition}[Extras, record and survivor vector]
\label{win:def-extras}
Let \(P\) be a prefix of mass \(x=jh\) and \(d\ge x+h\) a grid point.
A pair of \emph{extras} of size \(d\) is a set of \((d-x)t\) positions
and a set of \((d-x)K\) labels, disjoint from the positions and masks
of the entire prefix. Its \emph{record} is the canonical tuple, at
mass \(d\), of the extras together with all positions and labels of
\(P\). A \emph{survivor vector} is a nonincreasing vector of integers
\(s_0\ge\cdots\ge s_j\) in \([0,K+t]\).
\end{definition}

\begin{lemma}[One prefix for all positions]\label{lem:windows}
Fix a successful template with canonical assignment \(E\).
\begin{enumerate}[label=\textup{(\alph*)},leftmargin=*]
\item \emph{Chain.} There is a chain \(P_0,\ldots,P_j=P\) of prefixes of masses
\(x_\nu=\nu h\), ending at \(x=x_j<1/2-r\), with
\(e_d(P_\nu)\ge f(x_\nu)\) whenever \(x_\nu\le d\le1/2-r\)
on the grid. For each unlisted \(i\) there is a size
\(x+h\le d_i\le1/2-r\) with the following properties.
Let \(\mathcal P_i\) be the law of the report at \(i\) in a uniform
window of that size agreeing with \(P\). Then
\begin{equation}\label{win:witness}
 \begin{aligned}
 e_{d_i}(P)&\le f(x)+3h,\\
 0\le y_i&:=p_{d_i}(P+i)-p_{d_i}(P)\le (2+c)h,
 \qquad \mathcal P_i(E_i)=2^{-Ky_i}.
 \end{aligned}
\end{equation}
\item \emph{Staged sampler.} For each such \(i\) there exists a survivor vector of public integers,
fixed across uses, giving a sampler with flag probability at least
\(1/8\) and conditional law \(\mathcal P_i\). It reads \(P\) without
changing it and uses ideal canonical XORs charged as in
Lemma~\ref{lem:canonical}.
\item \emph{Filtered amplification.}
Take any uniformly generated polynomial-work Boolean test on the
report and earlier read-only registers that accepts \(E_i\) at the
fixed earlier data. Amplifying its intersection with the sampler's flag
with exponent \(3hK+3\) gives probability at least \(1/8\) and the law
conditioned on the test.
\end{enumerate}
Both procedures use
rate at most \(R-z+\Lambda\) and polynomial combined space.
\end{lemma}

Lemma~\ref{lem:windows} is an existence statement: the chain, its
order, the sizes \(d_i\) and the survivor vectors depend on the unknown
\(E\), and the algorithm enumerates them (Section~\ref{sec:budget}). A
wrong survivor vector changes only the amplification clocks, not which
extras pass the tests. By Lemma~\ref{lem:amp} it can change the flag
probability but not the law of the report given the flag. Every
measured output is checked classically (Proposition~\ref{bud:pass}).

\begin{remark}[Constants]\label{win:constants}
The hidden factors are very large. Two are constants independent of
\(k\): a factor at most \(2^{9t/2}\) per sampler for the nine extra
bits per step, and \(2^{5/2}\) for the filter of part~(c). The third
grows with the input: there are at most \((K+t+1)^{t(t+1)}\) joint
choices of survivor vectors, a polynomial in \(K\) of fixed degree,
which the budget of Section~\ref{sec:budget} charges.
\end{remark}

\begin{proof}
\emph{Part~\textup{(a)}.} The key step is that the chain cannot
reach the largest window size, where a single window remains and its
loss is too small for the bound \(e_d\ge f\). We first record a finite estimate valid for
\(0\le v\le d\le1/2\) on the grid. For \(a\ge b>0\), integrating \(2/(1-s^2)\) from zero
to \((a-b)/(a+b)\) gives \(\ln(a/b)\ge2(a-b)/(a+b)\). Hence
\begin{equation}\label{win:finite}
 \begin{aligned}
 H_K(d)-H_K(d-v)
 &=\frac1K\sum_{m=K(d-v)+1}^{Kd}\log\frac{K+1-m}{m}\\
 &\ge\frac{2K}{(K+1)\ln2}\,v(1-2d+v)\ge 2v^2 .
 \end{aligned}
\end{equation}
Indeed the numerators \(K+1-2m\) sum to \(K^2v(1-2d+v)\).
The last inequality uses \(K\ge8\), which holds by~\adm{cutoff}, and
\(\ln2\le3/4\), obtained by integrating the chord above \(1/s\) on
\([1,2]\).

The chain starts empty and, as long as possible, appends a true entry
preserving \(e_d(P)\ge f(x)\) for all \(x\le d\le1/2-r\), with the new
mass and domain after each step. Appending rare entries has
precedents in sparsification for Hamiltonian cycles
\cite[Lemma~3.6]{litALSX} and set packings
\cite[Lemmas~2.1--2.2]{litKPSZ}. See also the general formulation
of \cite[Lemma~54]{litGaspers}. The initial inequalities hold since
\(f(0)=0\). At \(x=1/2-r\) there is just one extending window
of mass \(x\). Using~\eqref{win:finite} at \(d=1/2,\ v=r\) and
\(H_K(1/2)\le1\), we would have
\[
 e_x(P)=H_K(x)+t/K-2x
 \le 2r-2r^2+t/K < 2r-2r^2+\zeta\le f(x)
\]
by~\adm{stop} and the definition of \(\zeta\). This endpoint lies on the grid, so we stop strictly
earlier.
At the stop every remaining \(i\) has a size \(d_i\) in the
child domain where \(e_{d_i}(P+i)< f(x+h)\le f(x)+ch\).
The second inequality uses concavity, taking the right slope
even at \(x=\bar x\). The choice of \(d_i\) may vary with \(i\).
But \(e_{d_i}(P+i)=e_{d_i}(P)+y_i-2h\).
Using \(e_{d_i}(P)\ge f(x)\), \(y_i\ge0\) and \(c\le\sigma\le1\)
from~\adm{range} gives~\eqref{win:witness}.

\emph{Parts~\textup{(b)} and~\textup{(c)}} are proved in
Appendix~\ref{app:sampler}.
\end{proof}

\paragraph{The public rate of a sampler.}
Write the chain as \(P_0,\ldots,P_j=P\). The sampler of part~(b) for
\(i\) keeps one pair of extras of size \(d_i\) outside the
\emph{entire} prefix. For \(1\le\nu\le j\), step \(\nu\) adds the
positions and labels of \(P_\nu\), solves at mass
\(d_\nu^{(i)}=d_i-x+x_\nu\), tests agreement with \(P_\nu\) and
amplifies the entire preceding preparation followed by this test with
clock \(s_{i,\nu-1}-s_{i,\nu}+4\). The good guesses are
\(s_{i,\nu}=\lceil\log|T_\nu|\rceil\), where \(T_\nu\) is the
set of valid pairs passing step \(\nu\). For any
guesses we define the public rate
\begin{equation}\label{win:rate}
 G_i=\max\left\{d_i+\Lambda,\quad
 \max_{1\le\nu\le j}\left(d_\nu^{(i)}+\Lambda+
                 \frac{s_{i,\nu-1}-s_{i,j}}{2K}\right)\right\},
\end{equation}
omitting an empty inner maximum. Up to a factor \(2^{9t/2}\) it bounds
the work of the sampler with all repetitions, whether or not the
guesses are good.

\subsection{Which labels should we draw first?}\label{sec:orders}

The third step decides between the two orders of
Figure~\ref{ord:orders}. An experiment that uses the unknown optimum
chooses, report by report, between predicting and enlarging a covered
set, and stops after boundedly many reports (Lemma~\ref{ord:stop}).
The filter-loss condition bounds the loss of running it without
filters~\eqref{ord:loss}, and Lemma~\ref{lem:transfer} replaces the
adaptive choices by one schedule fixed before any sample is drawn, at
a polynomial loss.

On a true threshold fix a successful template and its canonical
assignment \(E\). Take \(P\) and the witnesses of
Lemma~\ref{lem:windows}. Enlarge the prefix to a block of mass \(1-R\)
by choosing any set \(D'\) of \(pt\) further positions, where
\(p=1-R-x\) is positive because \(x<1/2-r\)
(Section~\ref{sec:prediction}). Write \(\Omega\) for the
union of the masks of \(E\) on this block and \(I\) for the \(Rt\)
positions left over, the \emph{rows}. Thus the \(E_i\) for \(i\in I\)
partition the complement of \(\Omega\).

Figure~\ref{ord:orders} shows where the inner amplification is placed
in each search. If the outer draw and inner trial have probability
losses of \(\rho,\ell\) bits per label, the work rate is governed by
\[
  \rho/2+\max\{d_*+\Lambda,\ \ell/2+F\},
\]
where \(d_*\) is the mass solved outside and \(F\) bounds one
inner trial. Lemma~\ref{lem:transfer} gives the losses
and~\eqref{bud:cap} bounds this cost with integer clocks.

\paragraph{Which data are available?} The host lists positions, sizes
and counts, and computes clock settings. The circuit obtains masks by
solving the drawn problems. Of the outer data each sampler reads only
the prefix. The prediction filter also sees the left union, the current
auxiliary union and a prescribed count. An \emph{auxiliary report} (a
pilot in~\cite{companionTSP}) only steers a filter or a later choice of
labels and is never committed to the assignment. Only the proof uses
\(E\) and makes adaptive choices.

\paragraph{An experiment for choosing the order.} We first use the
unknown \(E\) to describe a probability distribution. The algorithm will
only need to try short descriptions of its outcomes. The experiment
maintains a union \(B\) of auxiliary masks, initially empty.

\begin{definition}[Filter events and gains]\label{ord:def-filter}
Let \(B\) be a set of labels disjoint from \(\Omega\) and put
\(b=|B|/K\). For \(i\in I\) set
\begin{equation}\label{ord:event}
\begin{aligned}
 u_i(B)&=|E_i\setminus B|/K,\\
 \mathcal F_i(B)&=\{M\text{ a mask}\mid M\cap\Omega=\varnothing,\quad
                              |M\setminus B|=Ku_i(B)\},\\
 \alpha_i(B)&=\mathcal P_i(\mathcal F_i(B)),\qquad
 q_i(B)=-K^{-1}\log\alpha_i(B).
\end{aligned}
\end{equation}
The absent entry \(\bot\) is excluded from \(\mathcal F_i(B)\).
The set test ignores prices.
In particular a mask from a window incurring a penalty may pass.
We suppress \(B\) when the current union is understood.
\end{definition}

Since \(E_i\) passes the test
and has probability \(2^{-Ky_i}\),
\[
  0\le q_i(B)\le y_i\le (2+c)h\le 3h,\qquad
  \sum_{i\in I}u_i(B)=R-b .
\]
A sample from \(\mathcal P_i\) passes the test with probability
\(2^{-Kq_i}\), and given a pass the target has probability
\(2^{-K(y_i-q_i)}\).

\begin{definition}[The order experiment]\label{ord:def-experiment}
Starting from \(B=\varnothing\), the experiment repeatedly applies the
first applicable rule at the current \(B\), breaking ties by a fixed
deterministic rule.
\begin{enumerate}
\item If \(\delta>0\) and \(b\ge\beta\), it stops for covering.
\item If \(\sum_{i\in I}q_i\ge\delta R\), it stops for prediction, and
\(S\) denotes the set of the \(zt\) positions in \(I\) with largest
losses \(q_i\).
\item Otherwise put \(A=1/2\). It chooses an index \(i\in I\) with
\[
          u_i\ge\kappa h,\qquad
          q_i\le\frac{\delta R u_i}{A-b},
\]
draws a fresh \(M\) from \(\mathcal P_i\) conditional on
\(\mathcal F_i(B)\), replaces \(B\) by \(B\cup M\) and repeats.
\end{enumerate}
The masks drawn in the third rule are its auxiliary reports, and \(L\)
is their number.
\end{definition}

\begin{lemma}[The experiment stops]\label{ord:stop}
In the third rule an index with the two stated properties exists. On
stopping for prediction \(\sum_{i\in S}q_i\ge\delta z\), and
\(\delta=0\) forces prediction immediately. Each auxiliary draw
increases \(b\) by at least \(\kappa h\) and at most \(h\). Hence
\(L\le\beta t/\kappa+1\), which is at most \(st\), and a history that stops for covering ends with
\(\beta\le b\le\beta+h\).
\end{lemma}

\begin{proof}
The average of the \(zt\) largest losses is at least the overall
average, so \(\sum_{i\in S}q_i\ge\delta z\). If \(\delta=0\), the
second rule applies at once since every \(q_i\ge0\). In the third rule
therefore \(\delta>0\) and \(b<\beta<A\) by~\adm{range}. Indices with
\(u_i<\kappa h\) account for mass at most \(\kappa R\), so the remaining
sum of the \(u_i\) is at least \((1-\kappa)R-b\ge A-b\)
by~\adm{progress}. If every retained ratio \(q_i/u_i\)
exceeded \(\delta R/(A-b)\), the sum of those \(q_i\)'s alone would
exceed \(\delta R\), contrary to the failure of the second rule.
The experiment may revisit an index, including later in \(S\).
A drawn mask lies in \(\mathcal F_i(B)\), so it adds exactly
\(Ku_i(B)\ge\kappa hK\) and at most \(|M|=hK\) new labels. Draws occur
only while \(b<\beta\), which gives the last two claims
with~\adm{grid}.
\end{proof}

\begin{definition}[Histories and their mass]\label{ord:def-history}
A \emph{terminal history} is the sequence \(\pi=(M_1,\ldots,M_L)\) of
auxiliary reports of one run of the experiment. Write \(B_j\)
for its union through draw \(j\), \(B_0=\varnothing\),
\(b_j=|B_j|/K\), and \(i_j\) for the index chosen after \(j-1\)
draws. Its \emph{mass} is its probability in the experiment,
\begin{equation}\label{ord:path}
     \mu(\pi)=\prod_{j=1}^L
       \frac{\mathcal P_{i_j}(M_j)}
            {\alpha_{i_j}(B_{j-1})}.
\end{equation}
\end{definition}

There is no factor for selecting an index or stopping, since those
decisions are determined by the history so far. The empty product is one
when the very first decision is to predict. The masses of all terminal
histories sum to one by Lemma~\ref{ord:stop}.

\paragraph{Cost of omitting the filters.}
A covering history has \(\delta=\sigma+\gamma\) and
\(\beta\le b_L\le\beta+h<1/2\) by Lemma~\ref{ord:stop}
and~\adm{slack}. To bound its loss when the circuit draws without
testing \(\mathcal F_i\), we use
\(V(B)=\tfrac34\delta R\log(K/(K-2|B|))\). In a step from \(B\) to
\(B'\) write \(X=K-2|B|,\ Y=K-2|B'|,\ u=(|B'|-|B|)/K\).
We have \(X>Y>0\). As in~\eqref{win:finite},
\(\ln(X/Y)\ge2(X-Y)/(X+Y)\).
Since \(\ln 2\le3/4\) and \(X+Y\le 4K(1/2-b)\),
\[
 V(B')-V(B)\ \ge\ 2\delta R\,\frac{X-Y}{X+Y}
    \ \ge\ \frac{\delta R\,u}{1/2-b}\ \ge\ q_i(B).
\]
Here \(u=u_i(B)\) by the conditioning in the experiment, and the last
step is the third rule. Telescoping and~\adm{slack} give
\begin{equation}\label{ord:loss}
          \sum_{j=1}^L q_{i_j}(B_{j-1})\le V(B_L)
          \le\tfrac34\delta R\log\frac1{1-2\beta-2h}\le\vartheta .
\end{equation}

\paragraph{Fixing a schedule before sampling.}
\begin{definition}[Description and class]\label{ord:def-description}
The \emph{description} \(\operatorname{desc}(\pi)\) of a terminal
history \(\pi\), also called its \emph{schedule}, consists of the
stopping kind, the ordered auxiliary indices \(i_1,\ldots,i_L\) and,
for prediction, the set \(S\) in increasing order. Each occurrence of
an index is paired with its new-label count
\[
 m^{\rm aux}_j=|E_{i_j}\setminus B_{j-1}|\quad(1\le j\le L),
 \qquad
 m^{\rm pred}_i=|E_i\setminus B_L|\quad(i\in S).
\]
The auxiliary and prediction lists are padded separately to \(st\)
and \(3t\) slots with a sentinel. No mask or probability is recorded.
The \emph{class} \(\mathcal D\) of a description is the set of terminal
histories having it.
\end{definition}

The same index can have different counts on different draws.
Every filter uses the common allowance \(3hK\) for \(Kq_i\). A slot
holds the sentinel or one of \(t\le K\) indices with an integer count
in \([0,hK]\), hence at most \((4K+1)^2+1\) values. With the two
stopping kinds there are at most
\[
 2\big((4K+1)^2+1\big)^{(s+3)t}\le\mathcal C=(8K)^{10st}
\]
descriptions, as \((4K+1)^2+1\le(8K)^2\) and \(2(s+3)t+1\le10st\). Since the masses of all terminal histories sum to one,
some description has a class \(\mathcal D\)
with \(\sum_{\pi\in\mathcal D}\mu(\pi)\ge1/\mathcal C\).
The proof fixes such a description together with the positions,
witness sizes and correct survivor
guesses. We retain the original weights in~\eqref{ord:path}.
Conditioning the experiment on its eventual description could
change even the first draw. Instead, the circuit follows a fixed
list regardless of the reports. For any one history in \(\mathcal D\),
the indices it uses are then exactly the ones chosen by the adaptive
experiment along that history. The same holds for the counts.
Thus when the block union is given, the circuit can test
\eqref{ord:event} along these histories without knowing \(E\).
No such agreement is required outside the class.
Appendix~\ref{app:examples} gives an example.

\paragraph{The circuits.}
Each occurrence uses a fresh sampler of Lemma~\ref{lem:windows}
with the same witness data for that position. It samples conditional
on the prefix alone. Extra positions in its window may belong to
\(D'\). For instance, even when the circuit has already assigned
a mask to one of these positions, there is no test that the sampler
agrees with that mask. Only the requested entry is used, and earlier
auxiliary masks need not be avoided.

\emph{Prediction.} The outer draw takes a padded rank for \((1-R)K\)
labels from all \(K\). The circuit solves the block consisting of
\(P\)'s positions and \(D'\) canonically on that union. The draw of
\(\Omega\) has probability at least \(2^{-K-1}\), since there are at
most \(2^K\) subsets of that size and padding loses at most one bit.
Canonical restriction gives the whole designated block on that event.

The inner trial intersects the sampler flag with the test
in~\eqref{ord:event}, using the drawn union for \(\Omega\) and the
public count of this occurrence. It applies Lemma~\ref{lem:amp} to this
intersection with exponent \(3hK+3\) at every occurrence. After each
auxiliary draw it computes the next union in fresh storage. It then
prepares all \(zt\) predictions at the unchanged \(B_L\) and checks that
these \(zt\) masks are mutually disjoint and avoid the left block. They
may overlap \(B_L\). Finally it canonically solves the remaining mass
\(R-z\) on the remaining labels.

\emph{Covering.} Set \(d_*=d_{i_0}\) for the least index \(i_0\in I\).
The index \(i_0\) determines only the size. We need no estimate
of its probability. The outer draw takes both padded ranks of a
window of mass \(d_*\). The circuit
checks both ranks and the presence of the prescribed prefix positions.
It reads their masks, retaining even windows that incur penalties,
and uses these masks as prefix data without testing agreement with the
unknown \(P\). The probability of agreement with valid ranks is at least
\(2^{-Kp_{d_*}(P)-2}\) by~\eqref{win:loss}. For the witness sizes of Lemma~\ref{lem:windows},
\eqref{win:witness} gives
\[
      p_{d_*}(P)=2x+e_{d_{i_0}}(P)\le2x+f(x)+3h.
\]

Here the inner trial does not know \(\Omega\). It runs the \(L\)
samplers without the intersection test or its amplification and requires
a mask at each draw. With \(m=\sum_{j=1}^L m^{\rm aux}_j\), it checks
\(|B_L|=m\) and disjointness from the prefix labels. It draws a padded
rank for \(pK\) labels from the \((1-x)K-m\) labels outside the prefix
and \(B_L\), solves \(D'\) canonically on the chosen set, and solves
mass \(R\) on all remaining labels, including the auxiliary union.

\emph{Verification.} Success requires the valid outer draw, every
designated sampler or intersection flag, all stated tests and any
additional rank validity. On failure the circuit retains the failed flag
and uses legal dummy data at the public sizes for subsequent operations.
A final fresh price scan checks the full assignment for shape,
disjointness, coverage, validity and total price within the threshold.
In both orders the circuit retains ranks, flags, masks, union versions
and private work for reversal. No circuit tests membership in \(\mathcal
D\) or agreement with \(E\).

\begin{lemma}[One schedule before sampling]\label{lem:transfer}
Let the threshold be true. Fix a successful template with its
canonical assignment \(E\), a prefix with its witnesses as above and
a choice of \(D'\). Let \(\mathcal C=(8K)^{10st}\), and call a
canonical call \emph{ideal} if it performs the map of
Lemma~\ref{lem:canonical} exactly.
Then there exist one row of the table below and a public schedule
for it, with \(L\le\beta t/\kappa+1\) auxiliary draws, both fixed before
drawing any samples, such that the following holds for the circuit of
that row built from this schedule. Under ideal canonical calls the
outer draw of rate \(d_*+\Lambda\) gives correct controls with
probability at least \(2^{-K\rho-2}\). In prediction this means the
true left union. In covering it means the true prefix, with no
agreement required on the extra positions. On \emph{every} such
control the same inner trial, before its own amplification, succeeds
with probability at least
\[
                 \frac{8^{-(L+t)}}{2\mathcal C}\,2^{-K\ell}.
\]
The parameters for the two orders of Figure~\ref{ord:orders} are
\[
\begin{array}{c|ccc}
 &d_*&\rho&\ell\\ \hline
 \text{prediction}&1-R&1&\ell_{\rm pred}=2z-4w\\
 \text{covering}&d_*\le1/2-r&2x+f(x)+3h&
               \ell_{\rm cov}=\vartheta+5p/12+2(R-\beta).
\end{array}
\]
The row and the schedule depend on the unknown \(E\); the algorithm
tries every schedule (Section~\ref{sec:budget}).
\end{lemma}

\begin{proof}
The key step is that along each history of the fixed class the
circuit, which follows a list fixed in advance, reproduces the draws
of the adaptive experiment with at least their original weights, up to
the factors for flags and, in covering, for omitted filters. Take the description fixed above, whose class \(\mathcal D\) has mass
at least \(1/\mathcal C\). Its stopping kind selects the row, and
\(L\le\beta t/\kappa+1\) by Lemma~\ref{ord:stop}.
The outer bounds follow from the draws above and
Lemma~\ref{lem:canonical}. Fix any valid outer control giving the
specified block in prediction or the specified prefix in covering.
Unused entries of the outer window play no role.
Here we use ideal canonical calls. Appendix~\ref{app:pass}
bounds the effect of replacing them all at once.
For any partial history the next preparation acts on fresh wires, with previous
masks and flags read only. Its local zero reflection excludes
the previous registers. More explicitly, on a branch with fixed
visible outcomes let \(\psi\) be the unnormalized state including
all the old private registers. The next local word \(U_0\) gives
\(\psi\otimes U_0\ket{0}\) on this branch. Projecting the new
registers onto a report and its flag multiplies \(\|\psi\|^2\)
by their joint probability. These projections are only for computing
probabilities. The circuit makes no intermediate measurements.
Distinct sequences remain orthogonal even if their unions coincide.
This calculation precedes amplification of the whole inner trial.

Fix \(\pi\in\mathcal D\). Write \(W(H)\) for the squared norm
on a prefix \(H\) of its reports with all corresponding flags set.
Consider the next report \(M\), at position \(i\) with current union
\(B\). Put \(\alpha=\alpha_i(B)\) and
\(\lambda=\mathcal P_i(M)/\alpha\), its conditional probability
in the experiment. In prediction the recorded count implements
exactly the test in~\eqref{ord:event} on this history. The intersection
has probability at least \(\alpha/8\ge 2^{-3hK-3}\). Local amplification
gives flag probability at least \(1/8\) and preserves the conditional
law, so the flag and the report \(M\) have joint probability at
least \(\lambda/8\). In covering the sampler alone gives joint probability at least
\(\mathcal P_i(M)/8=\lambda\alpha/8\). Thus
\[
  W(HM)\ \ge\ W(H)\,\frac{\lambda}{8}
    \begin{cases}
     1 &\text{in prediction},\\
     \alpha &\text{in covering}.
    \end{cases}
\]
The flag probability after local amplification is only bounded below
by \(1/8\) and depends on the earlier reports through \(\alpha_i(B)\),
so the circuit's law on flagged sequences need not be proportional to
\(\mu\). Multiplying the bounds along this particular sequence from
\(W(\varnothing)=1\) gives the inequality
\begin{equation}\label{ord:weights}
 W(\pi)\ \ge\ 8^{-L}\mu(\pi)
 \begin{cases}
 1 &\text{in prediction},\\
 \prod_{j=1}^{L}\alpha_{i_j}(B_{j-1}) &\text{in covering}.
 \end{cases}
\end{equation}
for the probability \(W(\pi)\) that the circuit produces the reports
\(\pi\) with all flags set. In prediction, given the history and its
flags, the fresh draws at the fixed \(B_L\) give all target entries
and flags with probability at least
\[
  8^{-zt}\prod_{i\in S}\frac{\mathcal P_i(E_i)}{\alpha_i(B_L)}
   =8^{-zt}2^{-K\sum_{i\in S}(y_i-q_i(B_L))}
   \ge 8^{-zt}2^{-K(2z-4w)} .
\]
Indeed \(\sum_{i\in S}y_i\le(2+c)z\), the stopping rule saves
\(\delta z\), and \((\delta-c)z=\gamma z=4w\).

In covering, \eqref{ord:weights} and \eqref{ord:loss} give
\[
 W(\pi)\ge8^{-L}\mu(\pi)\,2^{-K\sum_j q_{i_j}(B_{j-1})}
   \ge 8^{-L}\mu(\pi)\,2^{-\vartheta K}.
\] The prescribed gains sum to \(|B_L|\), and
\(B_L\) avoids \(\Omega\). Thus the true union for \(D'\) remains
available. Put \(a=pK\) and \(b'=(R-b_L)K\). Its padded rank has
probability at least \(1/(2\binom{a+b'}{a})\). By the binomial theorem
\(\binom{a+b'}{a}3^a\le4^{a+b'}\), and \(3^{12}>2^{19}\), so
\[
          \log\binom{a+b'}{a}\le5a/12+2b'
                    \le K\bigl(5p/12+2(R-\beta)\bigr).
\]

In both cases canonical restriction gives the required completions
and the final check passes. The sequences in \(\mathcal D\) are
orthogonal, so their contributions add.
Their original weights total at least \(1/\mathcal C\).
Replacing \(8^{-zt}\) by \(8^{-t}\) in prediction and allowing
one extra rank bit, needed only in covering since prediction has no
inner rank draw, gives the claimed common bound.
No individual history needs to be likely.
\end{proof}

\begin{remark}[Constants]\label{ord:rem-constants}
The factor \(8^{-(L+t)}\ge8^{-(s+1)t}\) is a constant independent of
\(k\). The count \(\mathcal C\) is not: it is a polynomial in \(K\)
of fixed degree \(10st\). Both are paid once, through the term \(b_0\) of the inner clock
(Section~\ref{sec:budget}).
\end{remark}

The preparations within a trial are consecutive. In particular a
local amplification never repeats an earlier auxiliary draw. Its
extra rate is \((3hK+3)/(2K)\) up to a constant factor in work.
With the good guesses of Lemma~\ref{lem:windows}, the inner rates
are therefore \(R-z+\Lambda\) and \(R+\Lambda\) respectively,
including the final solves since \(p<R\).

\subsection{Which schedules to run}\label{sec:budget}

The fourth step removes the dependence on the optimum. The argument
selecting a description used the unknown assignment \(E\).
The classical generator can instead enumerate descriptions and bound
their costs before taking any samples. For each true threshold one fixed
choice in this enumeration will suffice. Figure~\ref{bud:fig-pass}
outlines a pass. The proposition below bounds the work of every
retained choice by~\eqref{bud:cap}, which is where the
covering-budget condition enters, and shows that one of them
succeeds.

\begin{figure}[tbp]
\small
\noindent\textbf{Main.} After the preliminary cases
(Section~\ref{sec:machine}) the procedure of Lemma~\ref{lem:recover}
makes at most \(Q\) decisions, each with up to
\(16(e+\lceil\log Q\rceil)\) fresh calls of \textbf{Pass}, stopping at
the first verified hit.

\smallskip\noindent\textbf{Pass}\((G,T)\).
\begin{enumerate}[nosep,leftmargin=2em]
\item If \(k<2^{n_0}\): run the classical recursion of
 Lemma~\ref{lem:connector} and return.
\item Enumerate the public choices: a template; an ordered list of
 \(j<(1/2-r)t\) prefix positions, a set \(D'\) of \(pt\) positions and
 an order (prediction, or covering if \(x<\bar x\)); for each \(i\in I\) a
 size \(d_i\) and a survivor vector \(s_{i,0}\ge\cdots\ge s_{i,j}\); a
 schedule (Definition~\ref{ord:def-description}). Keep a choice only if
 \(G_i+a\le F\) for every \(i\in I\).
\item For each kept choice run the \textbf{outer amplification}, clock
 \(q_{\rm out}=\lceil K\rho\rceil+5\), of the outer draw with one
 canonical solve (rate \(d_*+\Lambda\)) followed by the \textbf{inner
 amplification}, clock \(q_{\rm in}=\lceil K\ell\rceil+b_0\), of:
 \begin{enumerate}[nosep,label=\textup{(\roman*)}]
 \item \(L\le\beta t/\kappa+1\) auxiliary samplers, each a chain of \(j\) nested
  amplifications, the \(\nu\)th with clock \(s_{i,\nu-1}-s_{i,\nu}+4\)
  around a canonical solve at mass \(d^{(i)}_\nu\); in prediction each
  is amplified together with its filter, clock \(3hK+3\);
 \item in prediction, \(zt\) filtered predictions at the fixed \(B_L\),
  then a solve of mass \(R-z\); in covering, a draw of \(pK\) labels
  outside the prefix and \(B_L\), then solves of masses \(p\) and \(R\);
 \item a fresh price scan, which sets the success flag.
 \end{enumerate}
\item Measure the flag and the assignment. Check classically the mask
 sizes, disjointness, coverage, quotas, prices and sum at most \(T\).
 Return the first verified hit.
\end{enumerate}
\caption{The polynomial-space quantum algorithm, in the notation of
Sections~\ref{sec:windows}--\ref{sec:budget}. A clock \(q\) is the
exponent passed to Lemma~\ref{lem:amp}; Corollary~\ref{cor:classical}
replaces it by at most \(2^q\) retries.}
\label{bud:fig-pass}
\end{figure}

\begin{proposition}[Polynomial-space threshold test]\label{bud:pass}
Fix an admissible tuple with sizes. For each graph and threshold \(T\)
tested in Section~\ref{sec:recover}, one pass accepts with probability at least \(1/16\) if some tree
spans all terminals at price at most \(T\), and otherwise rejects
with certainty. Every pass uses polynomial combined space and
\(\Oh(2^{(1-w+5\Lambda)k})\) work, which is \(\Oh(2^{9600k/9601})\) at
the constants of Table~\ref{bud:tab-constants}.
\end{proposition}

\begin{proof}
The case \(k<2^{n_0}\) follows from Lemma~\ref{lem:connector},
since its exponential factor is bounded there.
For \(k\ge2^{n_0}\) a pass tries all combinations of the following
public choices in a fixed order, stopping at the first verified answer.

\paragraph{Enumeration.} The public choices are those of step~2 of
Figure~\ref{bud:fig-pass}, with \(d_*=1-R\) in prediction and
\(d_*=d_{\min I}\) in covering; Appendix~\ref{app:pass} states their
ranges. Besides the polynomially many templates there are at most
\((K+t+1)^{t(t+1)}\) joint choices of survivor vectors and
\(\mathcal C=(8K)^{10st}\) descriptions, and the choices of positions
and sizes are bounded in terms of \(t\), so for fixed \(t\) the
enumeration is polynomial.

\paragraph{Public work bound.}
The host computes \(G_i\) in~\eqref{win:rate} from the guessed integers.
It retains a choice only if \(G_i+a\le F\) for each \(i\in I\), where
\[
 (a,F)=
 \begin{cases}
 ((3hK+3)/(2K),\,R-z+\Lambda)&\text{in prediction},\\
 (0,\,R+\Lambda)&\text{in covering}.
 \end{cases}
\]
The losses \(\ell,\rho\) in the table of Lemma~\ref{lem:transfer}
are explicit functions of the order and \(x\), even for an incorrect
guess, and are nonnegative by~\adm{range}. With
\(n_K=\lfloor\log K\rfloor\ge n_0\), put \(b_0=b_0(n_K)\). The two
clocks are
\[
 q_{\rm in}=\lceil K\ell\rceil+b_0,\qquad
 q_{\rm out}=\lceil K\rho\rceil+5 .
\]
Here \(b_0\ge3(L+t)+1+\lceil\log\mathcal C\rceil\), since
\(L+t\le(s+1)t\) and \(\log(8K)<n_K+4\). Moreover
\(b_0(n)+12\le\Lambda2^n\) for all \(n\ge n_0\): this is~\adm{cutoff}
at \(n_0\), and each further step adds \(10st\le b_0(n_0)\le\Lambda2^{n_0}\)
on the left and at least \(\Lambda2^{n_0}\) on the right. Hence \(b_0+12\le\Lambda K\) and \(7\le\Lambda k\).

We show below that every such choice satisfies
\begin{equation}\label{bud:cap}
 \frac{q_{\rm out}}{2K}+
 \max\left\{d_*+\Lambda,\frac{q_{\rm in}}{2K}+F\right\}
 \le 1-w+3\Lambda .
\end{equation}
All these settings and the local test use rational arithmetic.
The generator never checks whether a guess gives a true survivor
count or identifies a likely mask.

Appendix~\ref{app:pass} checks two routine points: for \emph{every}
retained choice the inner preparation has rate at most \(F\), whether
or not the guesses are good, and after a failed test the circuit
continues with legal data of the public shapes, so that with ideal
calls only a complete assignment passing the checks of
Section~\ref{sec:orders} can set the success flag.

\paragraph{A successful choice.} Suppose the threshold is true. Fix a
successful template, its canonical assignment, the prefix and witness
sizes of Lemma~\ref{lem:windows}, and the true survivor ceilings. The
local tests pass by that lemma. Fix \(D'\) and take the description of
Lemma~\ref{lem:transfer} before the outer draw. These choices may depend
on the instance and threshold. No choice depends on which correct outer
rank or which subsequent observations occur in this circuit. For now we
assume ideal canonical XORs. On every specified correct outer control
the same inner trial succeeds with probability at least \(2^{-q_{\rm
in}}\). The circuit amplifies it by Lemma~\ref{lem:amp}, leaving the
outer ranks and outputs untouched. Their orthogonal sectors contribute
in total at least \(2^{-K\rho-2}/8\ge2^{-q_{\rm out}}\) to the
probability of a verified hit. Amplifying the entire preparation, now
including the outer draw, gives success at least \(1/8\).

\paragraph{Checking the rate for all choices.}
Before rounding, the two terms in~\eqref{bud:cap} are
\(\rho/2+d_*+\Lambda\) and \((\rho+\ell)/2+F\).
In prediction both equal \(1-w+\Lambda\) identically, using
\(\ell=2z-4w\) and \(R=1/2+w\). In covering \(x<\bar x\) and
\(f(x)=\sigma x\), so after subtracting \(3h/2+\Lambda\) the terms are
at most
\[
 \bigl(1+\tfrac\sigma2\bigr)x+\frac12-r,\qquad
 \bigl(1+\tfrac\sigma2\bigr)x+\frac\vartheta2+\frac{5(1-R-x)}{24}
 +2R-\beta .
\]
The first is smaller, by
\(\vartheta/2+5p/24+(R-\beta)+w+r\) with \(p=1-R-x>0\). The second
increases with \(x\) and at \(x=\bar x\) is at most \(1-w-\zeta\)
by~\adm{cover}. As \(3h/2<\zeta\) by~\adm{slack}, both terms
of~\eqref{bud:cap} are at most \(1-w+\Lambda\) before rounding. The
clocks increase the rate by at most \((b_0+7)/(2K)\le\Lambda/2\),
proving~\eqref{bud:cap}; in particular both clocks are at most \(2K\).

\paragraph{Total work.}
Write \(\mathcal A(q)=2^{2+\lceil q/2\rceil}-1\). Up to a polynomial
factor and a constant depending only on \(t\), namely \(2^{9t/2}\)
per sampler and \(2^{5/2}\) per filter, the work of any retained
circuit is bounded by
\[
 \mathcal A(q_{\rm out})\left(2^{\lceil K(d_*+\Lambda)\rceil}
      +\mathcal A(q_{\rm in})2^{\lceil KF\rceil}\right).
\]
The draw lies outside the inner loop. The reflections test
polynomially many wires per tick, including all private histories
at the reflected level. Each amplification contributes
at most \(5/2\) extra bits in the logarithm, the ceilings at most one
and the addition one. Thus the logarithm of this expression is at most
\(K(1-w+3\Lambda)+7\le(1-w+5\Lambda)k\). Indeed \(K\le(1+\Lambda)k\),
\((1+\Lambda)(1-w+3\Lambda)\le1-w+4\Lambda\) as \(3\Lambda\le w\)
by~\adm{overhead}, and \(7\le\Lambda k\). For the tuple and sizes of
Theorem~\ref{thm:main} this is at most \(9600k/9601\)
(Appendix~\ref{app:constants}).

Appendix~\ref{app:pass} completes the proof. It fixes the precision
\(\omega\) of the canonical calls so that the implemented circuit is
within \(1/128\) in norm of the ideal one, shows that the generator
stores polynomially many bits, and checks every measured answer
classically. This excludes false positives and gives a verified hit
with probability at least \(1/8-2/128>1/16\) at the good choice.
\end{proof}

\begin{remark}[Depth, constants and space]\label{bud:rem-depth}
The coherent nesting depth is independent of \(k\): the outer, inner
and (in prediction) filter amplifications, a sampler chain of
\(j<(1/2-r)t\) levels and \(D\) canonical levels, which alone multiply
polynomial factors. Two estimates, used in no proof: the templates
number a polynomial of degree about \(5/\tau=10t/\Lambda\), and a
canonical level takes roughly \(t^2K^3\) qubits when prices are short.
\end{remark}

An edge deletion can change which template succeeds, so every pass of
Section~\ref{sec:recover} repeats the full enumeration on the current
graph.

\subsection{Replacing amplification by bounded retries}

\begin{corollary}[Classical polynomial space]\label{cor:classical}
For either problem of the main theorem, a randomized classical algorithm
uses polynomial space and $\Oh(4^{9600k/9601})$ worst-case bit operations,
including fresh random bits, and $\Oh(4^{(1-w+5\Lambda)k})$ for any
admissible tuple with sizes. It decides infeasibility exactly. Otherwise
it always returns a feasible solution in original identifiers, optimal
with probability at least $1-2^{-e}$.
\end{corollary}

Appendix~\ref{app:classical} gives the proof. An exhaustive recursion
replaces the canonical solve, at rate $2(v+\Lambda)$ for mass $v$. Up
to $2^q$ independent retries replace an amplification with clock $q$
and keep the three properties of
Lemma~\ref{lem:amp} used above: success probability at least $1/2$ if
one attempt succeeds with probability at least $2^{-q}$, zero success
stays zero, and the conditional law given success is preserved. Every
rate therefore doubles, and~\eqref{bud:cap} gives the bound.

\section{Revealing an order while building its table}\label{sec:sweep}

Consider the labels of an optimal assignment lined up in piece order. The
algorithm has to recognize the set of labels to the left of each piece
boundary. Near the middle there can be almost $2^k$ candidates. A guess about
the order can greatly reduce this number, but guessing everything at the start
makes us pay the full search multiplier even for the first table. The
\emph{sweep} of Section~\ref{sec:tableidea} therefore reveals the guess in
stages while it builds the tables of prefix sets.

This section is independent of Section~\ref{sec:prediction}. Here
$K=k$, and the plan below has its own parameters.

\begin{definition}[Plan]\label{def:sweep-plan}
A \emph{plan} is the following data, independent of the input: a partition of
$[0,1]$ into finitely many consecutive \emph{bins} of positive rational
lengths, where $X$ denotes the bin of a uniform position $U_0$ in $[0,1]$; a
grouping of consecutive bins into $S$ stages with endpoints
$0=t_0<t_1<\cdots<t_S=1$; a rational joint law of $X$ and a \emph{final tag}
$Y_S$ on a finite alphabet, with the given bin probabilities, such that
conditional on $X$ the tag is independent of the exact position within the
bin; and for each stage $s$ a function $Y_s$ of the final tag, the tag seen at
stage $s$, which determines all earlier tags.
\end{definition}

\noindent For example, each step could split one color into two shades.

Write $H$ for Shannon entropy in bits, $H_2$ for binary entropy,
$0\log 0=0$ and $I(X;Y)=H(Y)-H(Y\mid X)$. Put $B_v=\mathbf1[U_0\le v]$
and define
\begin{equation}\label{eq:sweep-rate}
 c_s=\tfrac12 I(X;Y_s),\qquad d_s(v)=H(B_v\mid Y_s),\qquad
 w_s=\max_{t_{s-1}\le v\le t_s} d_s(v).
\end{equation}
We will pay $c_s$ for search and $d_s(v)$ for the rows at cut $v$.
At a fixed cut these quantities respectively increase and decrease
weakly under refinement. For a fixed partition into tag classes these are the two rates
from Andoni, Dallant, Kozma and Yu \cite[Section~1.2]{litADKY},
halving the information charge for quantum search. The independence
within each bin gives $I(U_0;Y_s)=I(X;Y_s)$. Miyamoto
\cite[Sections~2--4]{litMiyamoto26} uses color quotas to restrict
a table for one part of an order. Here we refine the tag between
computations on the same table. To spread the cost of a change, each
position receives a further mark, a uniform block number in $[D]$
independent of position and tag. The sweep can then refine one block
at a time.

\begin{theorem}[Staged sweep]\label{thm:sweep}
Fix a plan in the sense of Definition~\ref{def:sweep-plan} with
$H(X)\le4$, a positive integer $D$ and a rational
$0<\xi\le1/4$, all independent of the input. Put $h=H_2(\xi)$ and
$e_\xi=h+\xi\log 3$. There is a uniform algorithm for Steiner Tree
with $\Oh(2^{Gk})$ gates and classical bit operations and
$\Oh(2^{Wk})$ classical bits and logical qubits in total, where
\[
 G=\max_s(c_s+w_s)+h+e_\xi+2/D,\qquad
 W=\max_s w_s+h+e_\xi .
\]
\end{theorem}

\paragraph{Model and scope.} The bounds hold in the circuit model of
Section~\ref{sec:machine}: each gate costs one unit and may act on arbitrary
wires at public addresses, and the host pays for generating every gate. There
is no coherent table lookup. Every predecessor row is read at a public address
(Appendix~\ref{sec:slots}), and where the wanted record depends on superposed
data, as in a change of slot order, all records pass through a fixed sorting
network. The hypothesis $H(X)\le4$ is used only to bound the delay term
$(c_s-c_{s-1})/D$ by $2/D$. Lean (Section~\ref{sec:formal}) verifies the
theorem only for the plan of Corollary~\ref{cor:five}.

In the explicit plan of Appendix~\ref{sec:fifteen}, with five stages
on fifteen bins, the first stage has the largest table bound and the
last stage has the largest information bound. Adding these two bounds
would give an exponent above one. Pairing the charges at each stage
gives the following result.

\begin{corollary}[Five stages]\label{cor:five}
The staged algorithm for Steiner Tree uses $\Oh(1.742^k)$ quantum
gates and classical bit operations and $\Oh(2^{0.554k})$ classical
bits and logical qubits in total.
\end{corollary}

\paragraph{Proof.}
Appendix~\ref{app:sweep} proves both statements, after an overview of
the argument. For
Corollary~\ref{cor:five}, an integer computation bounds $c_s$ and
$w_s$ at each of the five stages and gives $2^{20}G\le839355$ and
$2^{20}W\le579124$.

\section{Proof of the main theorem}\label{sec:mainproof}

The rows share a driver, and each row supplies a threshold test.

\begin{proof}[Proof of Theorems~\ref{thm:param} and~\ref{thm:main}]
\emph{Driver.} For Steiner Tree the host parses the input and settles
$k\le1$ (Section~\ref{sec:machine}). For $k\ge2$ a deterministic
connectivity test decides infeasibility exactly and otherwise saves a
feasible tree (Section~\ref{sec:graph}). The procedure of
Lemma~\ref{lem:recover} then makes at most
$Q=\lfloor\log(U+1)\rfloor+1+m_0$ decisions, each with up to
$16(e+\lceil\log Q\rceil)$ fresh passes of a threshold test. If no pass
accepts a false threshold and a pass accepts each true one with
probability at least $1/16$, the lemma returns an optimum tree with
probability at least $1-2^{-e}$. The host verifies the candidate
classically and otherwise returns the saved tree, so every run on a
feasible instance returns a feasible solution. Since $\log(U+1)\le N$
and $m_0\le N$, and since $e$ enters only through the number of passes
and the bit bound of the host, the driver multiplies the work of one
pass by a polynomial in $N+e$ and adds polynomial classical space. The
passes run in sequence and reuse their space.

\emph{Row (a).} For an admissible tuple with sizes,
Proposition~\ref{bud:pass} supplies the test: the deterministic
recursion of Lemma~\ref{lem:connector} for $k<2^{n_0}$, with constant
factor $16^k\le16^{2^{n_0}}$, and the search of
Section~\ref{sec:prediction} for $k\ge2^{n_0}$. It rejects every false
threshold, accepts every true one with probability at least $1/16$ and
uses polynomial combined space and $\Oh(2^{(1-w+5\Lambda)k})$ work,
including circuit generation. All gates act at public addresses, so
there is no qRAM.

\emph{Row (b).} This is Corollary~\ref{cor:classical}, with the same
driver. With Set Cover below this proves the first sentence of
Theorem~\ref{thm:param}, and the second follows by
Lemma~\ref{lem:sizes} with $\Lambda\le\min\{\varepsilon/5,w/3\}$.
Appendix~\ref{app:constants} gives the instance for
Theorem~\ref{thm:main}.

\emph{Row (c).} Corollary~\ref{cor:five} applies
Theorem~\ref{thm:sweep} to an explicit five-stage plan. By the proof of
that theorem one pass accepts a true threshold with probability at
least $1/8$ and never a false one, and predecessor entries are read at
public addresses (Appendix~\ref{sec:slots}).

\emph{Set Cover.} Corollary~\ref{cor:cover} reduces an instance with
$u$ elements to Steiner Tree with $u+1$ terminals in polynomial
classical work and space. It decides infeasibility exactly, keeps all
sets as a fallback cover and projects every optimum tree to an optimum
cover. Passing from $k$ to $u+1$ costs a constant factor in each bound.
\end{proof}
\section{Formal verification}\label{sec:formal}

Lean 4.35.0 with Mathlib pinned at commit
\nolinkurl{56a005855ea17e0b0958f73ec801ae140b0a1679} checks two
libraries of $3{,}694$ and $1{,}545$ modules. An independent replay
rebuilt every module and re-checked the results with
\texttt{leanchecker} and with Lean4Lean ($451{,}512$ and $412{,}583$
declarations). Four declarations, discussed in Appendix~\ref{app:lean}, which prints
two of them, depend only on the axioms \texttt{propext}, \texttt{Classical.choice}
and \texttt{Quot.sound}. They state that every run returns a correct
feasibility decision and a solution in the original identifiers, optimal
with probability at least $1-2^{-e}$ (quantumly by the Born rule on
state vectors), and they bound a bill for work and space:
$2^{9600k/9601}$ in polynomial space, $4^{9600k/9601}$ classically
(through its $9601$st power), and $1.742^k$ with space $2^{0.554k}$ for
the five-stage plan of Corollary~\ref{cor:five}. The bill is defined in
the development: its quantum part is at least the length of the
instruction stream, and its host part consists of charges attached to
operations,
not step counts of a universal machine. Lean covers nonnegative integer
prices in binary only and, of the exponential-space results, only that
plan; Theorem~\ref{thm:param} is proved by hand and Lean certifies its
instance Theorem~\ref{thm:main}. Appendix~\ref{app:lean} lists what a
reader must trust and what is proved by hand only. The Lean sources and
check scripts are ancillary files.

\section{Conclusion and open problems}\label{sec:conclusion}

A canonical optimum with the restriction property, combined with the
choice between exact prediction and covering, places weighted Steiner
Tree and Set Cover below base two quantumly and below base four
classically in polynomial space. The saving is one part in $9601$ of
the exponent and starts at $k\ge2^{384}$; we did not optimize the
constants (Appendix~\ref{app:constants}). We leave open a saving of practical size, a deterministic
polynomial-space algorithm below base four, further problems with such
a canonical optimum beyond the TSP of \cite{companionTSP}, and lower
bounds: that of \cite{companionInfo} does not apply here.

\section*{AI Disclosure}
\pdfbookmark[1]{AI Disclosure}{disclosure}
The idea of the method is the authors'. Under their direction,
OpenAI language models generated the
proofs, searched for counterexamples, optimized parameters, wrote and
ran the numerical checks and formalized results in Lean; they also
helped to study earlier work and to draft the text and figures.
Anthropic's Claude was used for an independent review of every proof
section and for literature checks.
Section~\ref{sec:formal} states what is machine-checked.
The authors checked the proofs, wrote the paper together with these
systems and accept full responsibility for its correctness and for the
accuracy of its citations.

\par
\begingroup
\small
\let\oldbibliography\thebibliography
\renewcommand{\thebibliography}[1]{%
  \oldbibliography{#1}%
  \pdfbookmark[1]{References}{references}%
  \setlength{\rightskip}{0pt plus 5em}%
  \setlength{\itemsep}{3pt plus .6pt minus .5pt}%
  \setlength{\parsep}{0pt}}
\bibliographystyle{alpha}
\bibliography{sources}
\endgroup
\appendix
\section{Model details and deferred proofs}\label{app:proofs}

\subsection{Model details}\label{app:host}

\paragraph{Rational prices.}
Given integer pairs $(a_i,b_i)$ in binary with $b_i>0$, the
algorithm scales all $a_i/b_i$ by $\prod_i b_i$. This preserves $k$,
ties and optima. Each scaled integer has $O(N)$ bits, so the conversion
takes polynomial time and space. The scaled instance can have length of
order $N^2$, which is harmless because our bounds hold up to a
polynomial in $N$.

\paragraph{Host memory.}
Before any measurement result arrives the host fixes a polynomial bit bound
$B_{\rm bit}$ covering record fields, counters, wire numbers and slot
labels. Even cumulative allocation counts fit, since the schedules
of the algorithms use at most $2^{\poly(N+e+1)}$ elementary steps. For a separate
call to the canonical solve of Lemma~\ref{lem:canonical} the bound
includes the requested precision. Records are stored at the leaves of a
binary address tree of depth $B_{\rm bit}$. Walking down and back costs
$O(B_{\rm bit}^2)$ bit operations, allowing $O(B_{\rm bit})$ per link,
including building missing nodes on a write. Schoolbook arithmetic on
$B_{\rm bit}$-bit integers also fits this bound. Input parsing and
initialization are charged separately. A \emph{slot} is a numbered
storage cell. One free list of slots serves stack frames and
independent records, and each popped frame is returned immediately. The
host issues a new slot number only when every earlier slot is occupied,
and it reinitializes a slot before reuse. With peak occupancy $s$,
including suspended records and temporaries, this uses at most $s$
slots. Even retaining all paths needs at most $1+sB_{\rm bit}$ nodes
with $O(B_{\rm bit})$-bit links. This pointer model allows following a
link without scanning the intervening records.

\paragraph{Reversible lists.}
Each Boolean gate is computed into fresh space using negation, XOR and
conjunction. The output is copied by XOR, or $Z$ is applied to a
predicate, and the computation is reversed \cite{qBennett}. For size
$L$ including copies this costs $O(L)$ gates and temporary wires. A
price sum is formed with a carry before it is clipped. The elementary
unitary instructions are involutions. Reversing their order gives the
actual adjoint on every vector, including a state marked by a phase.
The table algorithm of Section~\ref{sec:sweep} can compute register
sizes from the leaves up, assign addresses from the root down and store
each local instruction list, paying for construction and traversal. A
classical index of starting addresses lets the host locate a public row
directly. In polynomial space the host instead reverses the public
loops recursively, regenerating any literals and paying for that work
again. Counters and offsets take polynomial bit work per instruction.

\paragraph{Ranks.}
Consider a rank among $n$ choices as in Section~\ref{sec:machine}. If
$n$ depends on a quantum control, the circuit masks off surplus high
bits of a fixed maximum-width rank and retains the original. An empty
range always fails. Subsets of prescribed size are decoded by counting
completions. All binomial coefficients, including those for register
widths, are computed by successive rows of Pascal's triangle. A quantum
list of available labels is scanned in fixed order. These operations
take polynomial work. On
failure the circuit uses legal dummy data of the prescribed shape and
ignores the rank as a source of answers. In a disjunction, a failed trial need not
veto a successful one.

\subsection{Proofs for Sections~\ref{sec:machine} and~\ref{sec:graph}}\label{app:graphproofs}

\begin{proof}[Proof of Lemma~\ref{lem:amp}]
We use amplitude amplification \cite{qGrover,qBHMT} with a random
iteration count \cite[Lemma~2]{qBBHT}. The circuit prepares a fair bit
$c$ and a uniform $j<J$ by Hadamards, retains both and applies $A$. At
public tick $i=1,\ldots,J-1$ it uses $b=[c=1,\ j\ge i]$. For success
bit $a$ and private register $M$, it executes in order
\[
 (-1)^{ba}\quad\longrightarrow\quad A^\dagger
 \quad\longrightarrow\quad (-1)^{b[M\ne0]}
 \quad\longrightarrow\quad A .
\]
The two calls ignore this clock. On disabled ticks they cancel,
but we issue and charge both. Three kinds of wires matter.
\emph{Controls} include ancestor data and the current clock.
They stay outside the zero test.
\emph{Private wires} in $M$ include the ranks, flags, saved tables,
histories and descendant clocks of $A$ (Sections~\ref{sec:windows}
and~\ref{sec:sweep}). The zero test covers all of $M$.
\emph{Sign helpers} start clean and stay outside $M$. The circuit
computes and erases $b$ separately for each sign, leaving no helper
live across a call. A helper of $A$ may be omitted from $M$ only if $A$
preserves its zero subspace for arbitrary private input. The
restriction to that subspace is then unitary by finite dimensionality.
This condition is required only of the ideal circuit to which the lemma
is applied. Approximate implementations are charged by the hybrid
estimate~\eqref{eq:hybrid}. Comparisons and conjunctions cost
$O(u+q+1)$ per tick with reusable scratch. There are $J$ forward and
$J-1$ reverse calls, with $4J^2\le2^{q+5}$.

Fix the controls and write the prepared state as
$\psi=\sin\theta\,v_1+\cos\theta\,v_0$ in its normalized success and
failure directions for $p=\sin^2\theta$ and $0<\theta<\pi/2$.
An enabled tick negates the success component then applies
$2\psi\psi^\dagger-I$. This takes the vector with angle $\phi$ in
the same parametrization to the one with angle $\phi+2\theta$.
After $j$ iterations the success component is $\sin((2j+1)\theta)v_1$,
a multiple of the same vector $v_1$ for every clock value $(c,j)$.
Clock strings are orthogonal, so given success the original wires are
in state $v_1$, in tensor product with a state of the clock register.
This proves (c). Summing cosines gives, for $2^{-q}\le p\le1/2$,
\[
 \frac1J\sum_{j=0}^{J-1}\sin^2((2j+1)\theta)
 =\frac12-\frac{\sin(4J\theta)}{4J\sin(2\theta)}\ge\frac14
\]
since $J\sin(2\theta)\ge J\sqrt{2p}\ge1$. This branch has weight $1/2$.
Above $1/2$ the direct branch suffices. At $p=0,1$ both reflections
preserve the occupied line.
\end{proof}

\begin{proof}[Proof of Lemma~\ref{lem:nest}]
Level $j$ is entered $P_{j-1}$ times, counting both directions, with
$P_0=1$, and each entry makes $M_j$ calls to its preparation. This
gives $P_ja_j$ local operations. Each entry has fewer than
$J_j\le M_j$ ticks, and a tick costs $O(q_j+1)$ gates for the clock
comparison and one test of every private wire of the preparation,
that is, of the wires and clock registers of the levels $\ell\ge j$.
A wire of level $\ell$ is thus tested at most $P_j$ times by each
ancestor level $j\le\ell$. Since every $M_i\ge3$, the shorter products
sum to $\sum_{j\le\ell}P_j\le\tfrac32P_\ell$, which covers all these
tests. The multipliers affect work only: wires are reused across ticks
and the clean phase helpers are shared.
\end{proof}

\begin{proof}[Proof of Lemma~\ref{lem:pieces}]
Root a feasible tree. For each label, including labels at internal
vertices, attach a \emph{formal leaf} at its site, a new pendant node
on a formal edge of price zero. Resolve branching
into binary forks at the same vertex. Neither operation consumes a
graph edge. Work upwards. The \emph{fragment} at a node consists of
the node and all its descendants that have not yet been detached.
Whenever the fragment at
a node contains at least $q$ labels, detach it as a piece. Leave its
root as a socket in the remainder, which keeps the parent edge.
At $q=1$ cut each formal leaf itself, so no uncut label reaches
its parent. For $q>1$ a cut occurs at a fork with at most $q-1$
uncut labels per child. Thus the detached load lies in $[q,p_*]$.
Keep the final root part even if empty, using a socket if the root
itself was cut. Since the detached loads are disjoint this gives
the claimed count.

Applied to an optimum tree, the cut charges no edge twice. Conversely,
joining any connectors at the sockets gives a connected union by
induction up the description tree. Discarding duplicate identifiers,
cycles and unused branches cannot increase price. This proves equality
after minimization. If all pieces of some description and assignment
have connectors, their union connects all sites, so the instance is
feasible. This gives the infeasible case.

There are at most
$\bigl(n(p_*+1)(a_*+1)+1\bigr)^{a_*}$ words of preorder triples
(root, load, number of children) padded with blanks. Decode from the
right, popping the indicated number of subtrees and pushing their
new parent. Reject a wrong final stack size or total load.
An excessive pop count may be rejected or capped at the stack size.
Capping only duplicates descriptions. Charge all occurrences.
Every legal tree occurs and $n$ is polynomial in $N$. For the stated $q$ we have $1\le\xi K$, $2q-2\le\xi K$
and $a_*<1+2/\xi\le5/\xi$.
\end{proof}

\begin{proof}[Proof of Lemma~\ref{lem:local}]
Use a layered form of the subset recurrence of Dreyfus and Wagner \cite{litDW}.
Take the list of socket and assigned label occurrences. For any
sublist $A$, let $P_0(v,A)$ be zero if every occurrence is at $v$
and $C$ otherwise. This gives zero for the empty list. With $f=vw$
ranging over incident edges of price $c_f$, set
\[
\begin{aligned}
 P_{\ell+1}(v,A)=\min\bigl\{&
 P_0(v,A),\quad\min_{f=vw}\bigl(c_f\oplus_C P_\ell(w,A)\bigr),\\
 &\min_{B\subseteq A}
 \bigl(P_\ell(v,B)\oplus_C P_\ell(v,A\setminus B)\bigr)\bigr\}.
\end{aligned}
\]
An empty minimum is $C$. A value below $C$ unfolds into a connector
of at most that price by edge extension or gluing at $v$.
Conversely, root a pruned optimum at $v$. Split off occurrences at
$v$ before following a single remaining branch. At a fork group
branches into two nonempty lists of requirements. Along any path
each extension uses an edge and each genuine split decreases list
size. The empty split permits waiting. Thus for the full list $A$,
$P_{m'+|A|}(u_i,A)=L_i(D)$.

Subsets index occurrences even at coincident sites. Per layer and
vertex the total split count is $\sum_{B\subseteq A}2^{|B|}=3^{|A|}$.
To fill slot $j$, scan the membership mask for a selected label
preceded by exactly $j-1$ selections. A mask of the wrong weight
can use fixed default sites and return $C$. Only the initial
comparisons need the sites. All cell addresses follow from public
loop indices. Keep the intermediate bits, copy the answer by XOR
and reverse the computation. Price widths and address lengths are
polynomial in $N$.
\end{proof}

\begin{proof}[Proof of Lemma~\ref{lem:connector}]
Coalesce repeated sites and henceforth let $r$ count distinct sites.
Zero or one site costs zero. Reject disconnected requirements.
For $r\le\max(12,4\lceil\log n\rceil)$ use the table of Lemma~\ref{lem:local}
rooted at one site, now of polynomial size. Otherwise try
each vertex $v$ and every partition into $A,B$ of sizes between
$r/3$ and $2r/3$. Recursively price $A\cup\{v\}$ and $B\cup\{v\}$
and minimize the sum over feasible pairs. Every pair glues at $v$.

In an optimum tree move toward a component containing more than half
the sites after removing the current vertex whenever possible.
No edge can be crossed back. At the stopping vertex the components
give piles of at most $r/2$ sites, counting a site at the vertex
separately. Take one pile of size at least $r/3$ if possible.
Otherwise accumulate piles until first reaching $r/3$, thus staying
below $2r/3$. These two sides meet the size bounds and can include
the vertex without sharing an edge.

At internal size $s$ the branching is at most $2n2^s$ and
$\log n<s/4$. A child's size minus three is at most $2(s-3)/3$.
Thus each path has $j=O(\log(r+2))$ internal nodes with sizes
summing to at most $3r+3j$. The product of branching bounds is at
most $2^{15r/4+19j/4}$. Charge dummy leaves for discarded partitions
and divide unit mass equally among children at each branch. Each
leaf receives at least the reciprocal of the largest path product,
so that product bounds the leaf count. In depth-first order
store only the current choices and best feasible costs along one
path. Each finite subproblem minimum is at most $U$, so even a
temporary sum fits in $O(\log(U+2))$ bits. Polynomial work per
node and the logarithmic depth give both bounds.
\end{proof}

\begin{proof}[Proof of Lemma~\ref{lem:recover}]
Bisect $[0,U]$ to find the least passing threshold. In an interval
$[l,u]$ with $l<u$, test $T=\lfloor(l+u)/2\rfloor$. On success set
$u=T$, otherwise set $l=T+1$. At the resulting bound try deleting
each edge in fixed identifier order, retaining the deletion exactly
when the remaining graph passes. Price each requested connector
using only the current edges. The comparison $F\le\min(T,S)$ of
Section~\ref{sec:recover} uses the current price sum $S$, which is
needed: take terminals $0,2$, an edge $01$ priced
at five and parallel edges $12$ priced at one and two. Deleting
$01$ at threshold six leaves $S=3$, and comparing the failure value four
directly with six would accept. With correct decisions the graph always
retains an optimum. Take such a tree in the final graph. Every
surviving edge outside that tree could have been deleted when tested,
a contradiction. This argument also covers price zero and parallel
edges. Check the tree on the retained endpoints and terminals, ignoring
other isolated names. Verify the original identifiers, coverage and
price against the bound. On any failure return the saved feasible tree. This ensures
feasibility on every path.

With $m_0$ initial edges there are at most
$Q=\lfloor\log(U+1)\rfloor+1+m_0$ decisions, since bisection halves
the number of candidates rounded up. In each search a pass tries
the public guesses until a verified hit or exhaustion. By
hypotheses (i) and (ii) the test
rejects every false threshold and, for each true one, has a guess
succeeding with probability at least $1/16$. Make
$16(e+\lceil\log Q\rceil)$ fresh passes through the guesses per
decision, stopping upon success. Condition on any positive-probability
history of correct decisions. This fixes the next instance if there
is one. Each pass either succeeds early or reaches the good guess
with fresh randomness or registers. Since
$(15/16)^{16}<1/2$, the conditional error is at most $2^{-e}/Q$.
Summing over the first error position proves the confidence guarantee.
These repetitions and decisions cost only a polynomial factor.
\end{proof}

\begin{proof}[Proof of Corollary~\ref{cor:cover}]
Return the empty cover for $u=0$. Otherwise check that the union is
the universe, reporting infeasibility if an element is missing.
For $[u]$ with $u$ in binary, check ranges and count distinct listed
elements before allocating vertices. Save all sets as a fallback cover.

Adapt the incidence construction of \cite[Theorem~4.9]{litCygan}
using the high edge prices of Duin, Volgenant and Vo{\ss} \cite[p.~324]{litDVV}.
Use distinct vertices for the root $r$, set identifiers $s_j$ and
elements. Build a star with spokes $rs_j$ of price $c_j$.
Join each element $x$ to every $s_j$ with $x\in A_j$.
Make $r$ and the elements terminals. Free incidence edges would
allow shortcuts. For sets $\{x\},\{x,y\}$ priced at two and nine,
the path $r,s_1,x,s_2,y$ would cost two.

Give each incidence edge price $L=1+\sum_j c_j$.
From any cover $J$, take its spokes and attach each element to one
selected set containing it. This tree costs
$uL+\sum_{j\in J}c_j<(u+1)L$.
Conversely, any tree spanning the terminals at cost below $(u+1)L$
uses exactly one incidence edge per element, since each needs at least one.
Deleting these leaves preserves connectivity to $r$. Each former
neighbor $s_j$ must therefore have its spoke in the tree. The spokes
give a cover costing exactly the tree price minus $uL$. Hence
\[
                \OPT_{\rm tree}=uL+\OPT_{\rm cover}.
\]
Validate the returned tree and recompute its price. If validation
fails or the price is at least $(u+1)L$, use the fallback. Otherwise
check coverage and return the spoke identifiers or fall back on failure.
Every optimum tree projects successfully, preserving the confidence
guarantee of Section~\ref{sec:recover}.

On feasible inputs the incidence count bounds $u$, and $L$ has
polynomial bit length. Construction and projection use polynomial
classical work and space in the full input length, without qRAM.
With $k=u+1$ each
exponential bound incurs only a constant factor.
\end{proof}

\section{Deferred details for Section~\ref{sec:prediction}}\label{app:prediction}

\subsection{Error and space of the canonical solve}\label{app:canonical}

\begin{proof}[Proof of Lemma~\ref{lem:canonical}, remaining steps]
We complete the proof in Section~\ref{sec:canonical}, with its
notation and its trial on a larger block.

\emph{Pricing a mask.} To price a public mask at a position, enumerate all functions
from its real labels to the pieces at that position, check
the loads and run Lemma~\ref{lem:connector} on one piece
at a time. Each piece needs at most \(hK+\lceil5/\tau\rceil\)
sites including attachments. Keeping only the current choices,
connector workspace and best valid total costs polynomial space.
The work per mask is at most
\(\Oh((5/\tau)^{hK}16^{hK})\), since the socket bound is constant.

\emph{Base cases.} The circuit keeps \(c\) unchanged and computes
\(\nu(c)\) and \(c^*\) privately. In both base cases it XORs \(\nu(c)\)
into \(b\). The empty block contributes integer zero. For a singleton
\(c^*=(\{i\},M)\) the circuit uses the exact scan and XORs
\(2^{tK}a_i(M)+2^{(t-i)K}[M]\) into \(y\). To place the characteristic
bits of \(M\), it visits every position in public order and controls
each copy on equality with \(i\). The feasibility bit stays private, and
the work is undone after copying. A well-shaped mask can be infeasible,
so that bit cannot replace \(\nu(c)\).

\emph{Bisection.} Let \(j\ge1\) be the least bit length with
\(2^j\ge(t\Pi+1)2^{tK}\). This polynomial length suffices since the
price sum is at most \(t\Pi\) and all lower fields fit in \(tK\) bits.
The circuit bisects \([0,2^j-1]\) for exactly \(j\) rounds, testing the
lower midpoint. In each round it takes
\(m_\omega=8(2\omega+5+\lfloor\log j\rfloor)\) fresh amplified trials
and ORs their flags reversibly. It writes the new interval on fresh
wires and keeps every trial and decision. For fixed controls the
histories are orthogonal and fresh trials at a fixed midpoint have
product probabilities. Summing the probabilities of a first wrong
decision gives error probability \(\eta\le
j(7/8)^{m_\omega}\le2^{-2\omega-4}\), since \((7/8)^8<1/2\).

\emph{Error with exact children.}
Let \(W\) be the bisection with exact children, preserving \(c\)
and ignoring the targets. Let \(C_{\rm copy}\) XOR the computed
answer and shape bit into the targets, and \(X_*\) denote the ideal
XOR. Let \(P_0\) project onto clean private work and \(G\) onto
a correct computed answer and shape bit for the given \(c\).
The fixed-control estimate gives
\(\|(I-G)WP_0\|\le\sqrt{\eta}\) in operator norm, since distinct
controls stay orthogonal. This permits entangled targets and a
reference. Now \(X_*\) commutes with \(W\) and
\((C_{\rm copy}-X_*)G=0\). Thus
\[
 \|(W^\dagger C_{\rm copy}W-X_*)P_0\|
 =\|(C_{\rm copy}-X_*)(I-G)WP_0\|
 \le 2\sqrt\eta\le2^{-\omega-1}.
\]
Even with approximate children the conjugated copy is an involution.
The clean-input bound for each child therefore applies to its inverse.

\emph{Error with approximate children.} Put \(J=2^{1+\lceil
vK/2\rceil}\). Counting two children per preparation and both
directions, there are at most \(J_1=4jm_\omega(2J-1)\) immediate child
calls including inverses. The circuit requests precision
\(\omega+1+\lceil\log J_1\rceil\) at each. It reserves private scratch
per active depth, separate from retained outputs. Between calls this
scratch is idle or included in diagonal zero tests.

Here and in Appendix~\ref{app:pass} we use the following estimate.
Write \(V_1,\ldots,V_m\) for the ideal operations in time order
and \(\widetilde V_a\) for their physical implementations,
including exact intervening gates in both lists. Telescoping on
the initial vector \(\psi\) gives
\begin{equation}\label{eq:hybrid}
\begin{aligned}
 &\|(\widetilde V_m\cdots\widetilde V_1-V_m\cdots V_1)\psi\|\\
 &\qquad\le
 \sum_{a=1}^m\|(\widetilde V_a-V_a)V_{a-1}\cdots V_1\psi\| .
\end{aligned}
\end{equation}
Each physical suffix disappears from the norm by unitarity on
arbitrary work. We apply this inequality to \(W^\dagger C_{\rm copy}W\),
replacing the immediate child XORs. At each replacement boundary,
even before an inverse call, the ideal prefix has clean child scratch.
Indeed, ideal XORs act identically on this scratch and a completed
reflection preserves zero there. We therefore only need the clean-input
estimate, whatever earlier physical calls leave behind: a physical
call may leave shared scratch only approximately clean, but each term
of~\eqref{eq:hybrid} is evaluated on the ideal prefix. The total child error
is at most \(J_1 2^{-\omega-1-\lceil\log J_1\rceil}\le 2^{-\omega-1}\).
Adding the bisection error proves the error bound by induction.

\emph{Space.} The depth is at most \(D\). The public call count is known
before the child precision is set, and its logarithm is polynomial in
the input and current precision. Hence all precisions remain polynomial.
Write \(\omega_d\) for the precision at depth \(d\) and \(S_d\) for the
largest number of wires used by a call at depth \(d\) with all its
descendants. A call retains \(jm_{\omega_d}\) trials. Each holds its
split bits, two unions, two child targets of \(j\) bits and the clock of
Lemma~\ref{lem:amp}, in all \(O(j)\) wires since \(j\ge tK\); clock
loops reuse their wires. Child calls run one at a time and return their
workspace clean in the ideal sequence, so one copy serves all child
calls of this call. Hence \(S_d\le jm_{\omega_d}\cdot O(j)+S_{d+1}\),
and space adds over the at most \(D\) depths. A singleton uses
polynomial space by the price scan. Testing the wires in the reflections
adds polynomial work per tick. Polynomial-bit counters suffice to emit
the loops in either direction.
\end{proof}

\subsection{The staged sampler}\label{app:sampler}

\begin{proof}[Proof of Lemma~\ref{lem:windows}\textup{(b)} and~\textup{(c)}]
We continue the proof in Section~\ref{sec:windows}, which established
part~(a), with its notation; \(P\) is the prefix, of mass \(x=jh\).

\emph{Part~\textup{(b)}: tests on the same extras.}
Write the chain as \(P_0,\ldots,P_j=P\), with masses
\(x_\nu=\nu h\). For a fixed \(i\) the sampler draws a pair of extras
of size \(d_i\) (Definition~\ref{win:def-extras}), outside the
\emph{entire} prefix, by padded ranks, retaining both ranks and their
joint validity. The available lists have lengths \((1-x)t\) and
\((1-x)K\). Step zero only checks the ranks. For \(1\le\nu\le j\), step
\(\nu\) adds to the same extras just the positions and labels of
\(P_\nu\). It computes the canonical integer once at mass
\(d_\nu^{(i)}=d_i-x+x_\nu\), tests agreement with \(P_\nu\) and retains
the integer until reversal. Let \(T_\nu\) be the set of valid pairs
passing step \(\nu\), starting with all valid pairs at zero. Then
\[
 T_j\subseteq\cdots\subseteq T_0,\qquad
 |T_\nu|\le N_{d_\nu^{(i)}}(P_\nu),\qquad |T_j|=N_{d_i}(P).
\]
Indeed a later success lets us delete the intervening positions
and their exact masks. Lemma~\ref{canon:restriction} proves earlier
success with the same extras. Adding the fixed prefix data is injective.
At an earlier step some extending windows may use labels reserved
for later entries, but at the last step deleting \(P\) recovers a
legal pair from every extending window.

The sampler takes as public data a guessed survivor vector
\(s_{i,0}\ge\cdots\ge s_{i,j}\). The good values are
\(s_{i,\nu}=\lceil\log |T_\nu|\rceil\), well defined
by nesting and positivity and in range since there are at most
\(2^{K+t}\) pairs. The initial pair is uniform on validity,
which has probability at least \(1/4\). Each step intersects the
preceding flag with the next test. For good guesses the probability before
amplification is inductively at least
\[
 \frac{|T_\nu|}{8|T_{\nu-1}|}\ge
             2^{-(s_{i,\nu-1}-s_{i,\nu}+4)} .
\]
Three bits pay for the preceding flag and one for rounding, since
\(\log |T_\nu|>s_{i,\nu}-1\) and \(\log |T_{\nu-1}|\le s_{i,\nu-1}\).
We apply Lemma~\ref{lem:amp} to the entire preceding preparation
followed by this test, with \(q=s_{i,\nu-1}-s_{i,\nu}+4\).
Filtering selects a subset of equally likely pairs. Amplification
preserves their conditional law at the fixed prefix, even with private
histories. This restores the flag bound \(1/8\). Finally the sampler
recomputes the record from the retained ranks and outputs its report
at \(i\). The bijection proves the claimed law, also when \(j=0\).

\emph{Cost of a test including all its repetitions.}
Each later amplification repeats the earlier tests. Recomputing the
record for output lies outside all these amplifications. The public
rate~\eqref{win:rate} excludes the term
\(9(j-\nu+1)/(2K)\) from the nine bits per step below, a factor at
most \(2^{9t/2}\) that is charged separately here and in
Section~\ref{sec:budget}. Indeed, the squared call factor
for step \(a\) is at most \(2^{s_{i,a-1}-s_{i,a}+4+5}\).
From step \(\nu\) through \(j\) these multiply to at most
\(2^{s_{i,\nu-1}-s_{i,j}+9(j-\nu+1)}\) by Lemma~\ref{lem:amp}.
This includes inverse calls. The first step also covers preparing
the pair, and \(d_i+\Lambda\) covers the output. The loops reuse
work at each of at most \(t\) levels. Invalid inputs use legal
dummy lists of the public lengths while retaining failure flags.
Thus no cost bound depends on actual survival.

For good guesses put \(y=x_{\nu-1}\), \(v=x-y\), \(d'=d_i-v\).
The test solves at mass \(d'+h\), but the repeated work depends
on the number of pairs entering the test, counted at mass \(d'\).
We have \(y+h\le d'\le1/2-r\), so the earlier excess is at
least \(f(y)\). Since \(s_{i,\nu-1}-s_{i,j}\le
1+\log(|T_{\nu-1}|/|T_j|)\), the step contribution
in~\eqref{win:rate}, apart from \(1/(2K)\), is bounded by
\[
 \begin{aligned}
 &d'+h+\Lambda+
       \frac1{2K}\log\frac{N_{d'}(P_{\nu-1})}{N_{d_i}(P)}\\
 &=d_i+h+\Lambda+
 \tfrac12\bigl(e_{d_i}(P)-e_{d'}(P_{\nu-1})-H_K(d_i)+H_K(d')\bigr)\\
 &\le \tfrac12-r+\Lambda+\tfrac52h+\tfrac{\sigma}{2}v-v^2
 \le \tfrac12-r+\Lambda+\tfrac52h+\tfrac{\sigma^2}{16}.
 \end{aligned}
\]
The count ratio cancels the saving \(v\) on the smaller solve.
What remains is controlled by~\eqref{win:witness},
\(f(x)-f(y)\le\sigma v\) and~\eqref{win:finite}. Completing the
square at \(v=\sigma/4\) gives the last bound. The output
alone satisfies it since \(d_i\le1/2-r\).

\emph{Part~\textup{(c)}.} With the true prefix and good guesses, at
each fixed value of earlier data where the extra test accepts \(E_i\), the
intersection has probability at least \(2^{-Ky_i}/8\ge
2^{-(3hK+3)}\). Since \(hK\) is integral, Lemma~\ref{lem:amp}
applies with \(q=3hK+3\) and gives the stated flag and conditional
law. For the rate, \adm{sampler} and~\adm{slack} give
\[
 R-z-(\tfrac12-r)-\frac{\sigma^2}{16}\ge\zeta\ge4h+5t\,2^{-n_0}
 \ge\frac52h+\frac{1+9t}{2K}+\frac{3hK+3}{2K},
\]
using \(K\ge2^{n_0}\) and \(t\ge4\), which holds by~\adm{overhead}.
Hence \(G_i+(3hK+3)/(2K)\le R-z+\Lambda\), with room even for
the \(9t\) bits in the squared call count. The extra amplifier's
factor \(2^{5/2}\) is constant. The same guesses work on each
fresh use of this sampler, since its agreement tests depend only
on the prefix.
\end{proof}

\subsection{Three examples}\label{app:examples}

\paragraph{Nested tests in the staged sampler.}
The bound \(|T_\nu|\le N_{d_\nu^{(i)}}(P_\nu)\) in the proof of
Lemma~\ref{lem:windows}(b) can be strict. Consider testing agreement with two masks in order.
The first test solves on the extras and the first mask's labels.
The second adds the second position and its labels, allowing a
complete reassignment of the enlarged union. If the second test
passes, deleting the second position recovers exactly the first
problem. Yet the first count bound can be strict. Restrict \(E\)
to a block of mass \(d_1^{(i)}\) containing both positions, possible
since \(d_1^{(i)}\ge 2h\). This window contributes to
\(N_{d_1^{(i)}}(P_1)\) but uses the second position, which is
forbidden among the extras.

\paragraph{Why the filter prescribes a count.}
In Definition~\ref{ord:def-filter}, suppose \(B\) is empty and a reported mask replaces a
label of \(E_i\) by a label of \(E_j\) for distinct \(i,j\in I\).
It passes the test at \(i\). All its labels can safely be excluded
from \(D'\), but assigning it to \(i\) would spoil the target.
After adding it to \(B\), the correct mask at \(j\) would contribute
\(hK-1\) new labels. A rule demanding a fresh \(hK\) labels from
every report could now reject the correct one.

\paragraph{Why histories keep their original weights.}
Let the experiment of Definition~\ref{ord:def-experiment} have four
equally likely first reports with the same gain. Suppose the only varying entry of the
list is the next index, \(i\) for the first two reports and \(j\)
for the others. The list using \(i\) captures weight \(1/2\).
Each of its two reports contributes its original weight \(1/4\)
under the experiment. Conditioning on that list would replace it
by \(1/2\). The circuit probabilities also have to account for the
flags and, in covering, for omitted filters.

\subsection{Precision, generation and measured answers}\label{app:pass}

\begin{proof}[Proof of Proposition~\ref{bud:pass}, enumeration, precision and measured answers]
We complete the proof in Section~\ref{sec:budget}, with its notation.

\emph{Enumeration.} For each template of
Section~\ref{sec:canonical} the pass tries every ordered list of \(j\)
distinct prefix positions with \(0\le x=jh<1/2-r\). The outer draw
supplies their masks coherently. The pass chooses \(D'\) disjoint from
that list with \(pt\) positions, \(p=1-R-x\), leaving \(I\) of size
\(Rt\). It tries prediction with \(d_*=1-R\). If \(x<\bar x\), it also
tries covering.

For each \(i\in I\) the pass chooses a grid size \(x+h\le d_i\le1/2-r\)
and integers \(K+t\ge s_{i,0}\ge\cdots\ge s_{i,j}\ge0\), shared across
all uses of that sampler. In covering \(d_*=d_{\min I}\). The pass
enumerates auxiliary lists of length \(0\le L\le\beta t/\kappa+1\) in
\(I\),
allowing repetitions. In prediction it appends \(zt\) strictly
increasing indices from \(I\). Every occurrence receives its own integer
count in \([0,hK]\) for the new labels. In covering the sum \(m\) of the
counts must satisfy \(m\le RK\), so the public list length \((1-x)K-m\)
allows a draw of \(pK\) labels. In particular, two occurrences of the
same index can use different counts but must use the same survivor
vector. The local prediction exponent is always \(3hK+3\), including on
the appended list.

The position and size choices are bounded in terms of \(t\). Besides the
polynomial template count there are at most \((K+t+1)^{t(t+1)}\) joint
choices of survivor vectors and \(\mathcal C=(8K)^{10st}\)
descriptions. At the true prefix the witness sizes and survivor ceilings
are common to all histories. Only the schedule incurs the loss
\(\mathcal C\) in Lemma~\ref{lem:transfer}. For fixed \(t\) the
enumeration is polynomial. The pass rejects malformed lists as they are
read. The host can keep just the current choice or store all retained
descriptions in a polynomial list.

\emph{Inner rate and failed tests.} For \emph{every} retained choice the inner preparation has rate
at most \(F\). Indeed, even on a sampler whose flag is never set,
the factor beyond \(2^{KG_i}\) from the nine bits per step is at
most \(2^{9t/2}\). A prediction intersection costs at most
\(2^{Ka+5/2}\) copies. Earlier observations are outside this loop,
so the costs add over occurrences. The final solves have public
masses \(R-z\) in prediction and \(p,R\) in covering. Since \(p<R\)
they fit the corresponding limits. Fresh scans for verification
fit both by~\eqref{eq:canonical-scan} and~\adm{overhead}.

The circuit uses the same register lengths and loops after any failed
test. It reversibly substitutes legal lists of the required shapes for
malformed data, retaining the inputs and failure bits. In particular it
checks the actual complement length before decoding a covering rank. If
the length is wrong, it uses the first \((1-x)K-m\) labels instead and
rules out acceptance on that branch. A valid window containing a penalty
remains a record in the sampling procedure. With ideal calls only a
complete assignment passing the checks of Section~\ref{sec:orders} can
set the success flag.

\emph{Precision.} We continue after the work bound of
Section~\ref{sec:budget} and now replace the ideal canonical XORs
assumed there.

To specify precision, we count calls to the canonical XOR before
expanding it. One sampler at \(i\) uses
\[
 C_i=1+\sum_{\nu=1}^j\prod_{a=\nu}^j
        \mathcal A(s_{i,a-1}-s_{i,a}+4)
\]
calls, including both directions and disabled ticks. The one pays
for the final recomputation. Let \((s,g)=(1,\mathcal A(3hK+3))\)
in prediction and \((s,g)=(2,1)\) in covering. There are \(s\)
final solves, \(g\) copies per sampler and one outer solve.
An upper bound plus one for the entire circuit is
\[
 J_0=1+\mathcal A(q_{\rm out})
       \left[1+\mathcal A(q_{\rm in})
       \left(s+g\sum_{\text{occurrences }i}C_i\right)\right].
\]
The sum counts repeated indices separately. These integers have
\(O(K)\) bits since \(t\) is fixed.
The circuit uses Lemma~\ref{lem:canonical} at precision
\(\omega=7+\lceil\log J_0\rceil\). This choice precedes the
internal precision recursion. It pays for arbitrary entanglement
with the retained clocks and observations.
The sampling laws are needed only in the ideal circuit. A physical
sampler entered with residual scratch need not obey them.
We apply~\eqref{eq:hybrid} to the entire amplified circuit. Only diagonal
tests touch the reserved scratch between calls, so each ideal prefix
leaves it clean at the next call. The total error is at most
\(J_0 2^{-\omega}\le1/128\) before conditioning on any success.

The generator stores polynomially many live bits, including the
connector stack and loop counters. It reverses each loop nest to emit
its adjoint, regenerating even disabled price literals in both
directions. The charged scans pay for this regeneration. The circuit
reuses iteration work and retains separate registers for observations,
controls and active calls. Coherent nesting is bounded in terms of
\(t\), and each history has polynomial length. The classical connector
recursion adds a stack of logarithmic depth by
Lemma~\ref{lem:connector}.

\paragraph{Measured answers.} The host measures the flag and assignment
and resets all wires as in Section~\ref{sec:machine}. It checks a
flagged assignment's mask sizes, disjointness, coverage and real quotas
before regenerating prices classically. This order matters, as the
enumeration cost for one mask uses the bound \(hK\) on its cardinality.
The check uses the current graph, including every required attachment on
pieces of load zero. It requires every position to be feasible and the
full unsaturated sum to be at most \(T\). This validation fits the scan
bound and excludes false positives.

Consider the projector onto flagged assignments passing these
checks. In the ideal circuit the inner amplification preserves
the conditional law on success for each fixed outer control.
The outer amplification then preserves the joint law on success.
Thus its probability on this projector is at least \(1/8\) for the
good choice. Expanding squared projection norms, a norm change
of \(1/128\) changes the probability by at most \(2/128\). If reached,
the implemented circuit therefore gives a verified hit with
probability at least \(1/8-2/128>1/16\). The pass continues
after each failure until a hit or exhaustion of the enumeration.
\end{proof}

\subsection{Bounded retries}\label{app:classical}

\begin{proof}[Proof of Corollary~\ref{cor:classical}]
The classical algorithm keeps the enumeration and tests of
Proposition~\ref{bud:pass} (Figure~\ref{bud:fig-pass}). The canonical
solve becomes an exhaustive recursion, every amplification a bounded
number of independent retries, and fair random bits replace Hadamard
gates.

\emph{Canonical solve.}
Fresh fair bits supply the padded ranks. The algorithm rejects excess
ranks and decodes by binomial counts without storing subset families.
It keeps the empty and singleton cases of Lemma~\ref{lem:canonical}.
On a larger block of mass $v$, it enumerates all $2^{vK}$ assignments
of labels to the two sides, skips wrong counts, solves the two children
successively and minimizes the sum. Lemma~\ref{canon:restriction}
proves correctness, including ties and penalties. The work at mass $v$
is thus at most $2^{vK}$ times that of the two children plus a
polynomial, so each level contributes its full label count instead of
half of it. The depth and scan estimates now give rate
\[
 h\sum_{j=0}^{D-1}\lceil vt/2^j\rceil+(3D+10)h
 \le 2v+(4D+10)h < 2(v+\Lambda)
\]
by~\adm{overhead}.

\emph{Retries.} For each remaining amplification with clock $q$, the
algorithm fixes its input history and tries the local preparation
independently up to $2^q$ times. It returns the first success or reports
failure. If one attempt has success probability $p$, an event of joint
mass $a$ with success now has mass $a\sum_{j=0}^{2^q-1}(1-p)^j$. For
$p>0$ its conditional probability remains $a/p$. At $p=0$ the retry
always fails. At $p\ge2^{-q}$ success has probability at least
$1-\exp(-1)>1/2$. These are the three properties of Lemma~\ref{lem:amp}
used above, with flag bound $1/2$ in place of $1/8$. Every induction on
flags in Lemmas~\ref{lem:windows} and~\ref{lem:transfer} assumed only
flags of probability at least $1/8$ and therefore survives with the same
clocks. (In the staged sampler the flag entering a test is the rank
validity, at least $1/4$, at the first step and at least $1/2$ after a
retry, so three of the four extra bits in $s_{i,\nu-1}-s_{i,\nu}+4$
would suffice.)

The algorithm stores the canonical integer of each valid outer draw once
for all its inner retries and follows only the selected branch. At each
survivor test it regenerates the preceding sampler on every try. This
preserves uniformity on surviving pairs, including penalized windows. At
a prediction filter the earlier reports stay fixed.
Lemma~\ref{lem:windows} thus retains its flag bounds and conditional
laws. Multiplying joint report and flag probabilities along each history
gives~\eqref{ord:weights} with the original weights $\mu(\pi)$. For the
good schedule of Lemma~\ref{lem:transfer} each correct outer draw gives
inner success at least $2^{-q_{\rm in}}$ before repetition. After inner
repetition a fresh outer attempt therefore succeeds with probability at
least $2^{-K\rho-2}/2\ge2^{-q_{\rm out}}$. Outer repetition gives a hit
with probability at least $1/2\ge1/16$. Verification excludes false
hits, so both hypotheses of Lemma~\ref{lem:recover} hold.

\emph{Work.}
Even with wrong guesses, test $\nu$ at $i$ is repeated at most
\[
 \prod_{a=\nu}^j 2^{s_{i,a-1}-s_{i,a}+4}
   =2^{s_{i,\nu-1}-s_{i,j}+4(j-\nu+1)}
\]
times per sampler. Since $j\le t$ is bounded,~\eqref{win:rate} gives
rate at most $2G_i$, with $(3hK+3)/K$ added for a prediction filter.
Costs add over occurrences, giving inner rate at most $2F$.
By~\eqref{bud:cap} and the padding bound, total work up to polynomial
factors is at most
\[
 2^{q_{\rm out}}\bigl(2^{2K(d_*+\Lambda)}
       +2^{q_{\rm in}+2KF}\bigr)
 \le 2^{2K(1-w+3\Lambda)+1}\le 4^{(1-w+5\Lambda)k}.
\]
The first inequality doubles~\eqref{bud:cap}, with one bit for the sum.
The second uses $K(1-w+3\Lambda)+7\le(1-w+5\Lambda)k$ from the proof of
Proposition~\ref{bud:pass}. This is the quantum bound with $\chi=2$ in
the convention of Section~\ref{sec:machine}.

\emph{Space and the remaining cases.}
Depth-first evaluation reuses storage after failure. The sampling
and partition depths are fixed, retry counters use $O(K)$ bits and
Lemma~\ref{lem:connector} uses polynomial space. The bounded range of
$k$, original-edge recovery and Corollary~\ref{cor:cover} apply unchanged.
\end{proof}

\subsection{The constants}\label{app:constants}

Theorem~\ref{thm:main} uses the admissible tuple and sizes
\[
\begin{aligned}
 (w,z,r,\beta,\kappa,\sigma,\bar x,\vartheta)&=
 \bigl(\tfrac1{9600},\tfrac1{96},\tfrac1{80},\tfrac25,\tfrac1{5000},
 \tfrac{11}{60},\tfrac15,\tfrac7{30}\bigr),\\
 (\Lambda,t,s,n_0)&=(2^{-40},\ 9600\cdot2^{114},\ 3000,\ 384),
\end{aligned}
\]
for which \(R=4801/9600\), \(\gamma=1/25\), \(\sigma+\gamma=67/300\),
\(2^{127}<t<2^{128}\), \(D=128\) and \(b_0(n)=3(3003t)+30000t(n+4)+2\).
Table~\ref{bud:tab-constants} evaluates \adm{progress}--\adm{cover}.
For \adm{filters} and~\adm{slack},
\(\tfrac34(\sigma+\gamma)R<\tfrac1{10}\) and
\(\tfrac1{1-2\beta-2h}\le\tfrac{251}{50}\) with
\((\tfrac{251}{50})^3<2^7\). In \adm{grid}--\adm{cutoff},
\(\beta/\kappa+1=2001\), so that \(L\le2000t+1\) in
Lemma~\ref{ord:stop} and \(\mathcal C=(8K)^{30000t}\) in
Lemma~\ref{lem:transfer}, \((7D/2+10)h<2^{-118}\),
\(4h+5t\,2^{-n_0}<2^{-124}\) and \(b_0(n_0)+12<2^{152}\). Finally
\(1-w+5\Lambda<9600/9601\), as \(1/(9600\cdot9601)>5\Lambda\). The
Lean development (Section~\ref{sec:formal}) certifies this instance
only.

\begin{table}[htbp]
\centering\small
\begin{tabular}{@{}llll@{}}
\toprule
 & smaller side & larger side & slack\\
\midrule
\adm{progress} & \(\tfrac12\) & \((1-\kappa)R=\tfrac12+\tfrac{199}{48\,000\,000}\)
 & \(199/48\,000\,000\)\\
\adm{stop} & \(2r-2r^2=79/3200\) & \(f(\tfrac12-r)=151/6000\) & \(23/48\,000\)\\
\adm{sampler} & \(\sigma^2/16=121/57\,600\) & \(w+r-z=126/57\,600\)
 & \(1/11\,520\)\\
\adm{filters} & \(\tfrac34(\sigma+\gamma)R\log5<0.195\) & \(\vartheta=7/30\)
 & \(>0.038\)\\
\adm{cover} & \(229\,867/230\,400\) & \(1-w=230\,376/230\,400\)
 & \(509/230\,400\)\\
\bottomrule
\end{tabular}
\caption{The constraints at the constants of Theorem~\ref{thm:main};
\adm{range} is immediate and \(\zeta=1/11\,520\).}
\label{bud:tab-constants}
\end{table}

A second tuple, \((w,z,r,\beta,\kappa,\sigma,\bar x,
\vartheta)=(\frac1{6400},\frac1{85},\frac{11}{800},\frac{87}{200},
\frac1{4000},\frac9{49},\frac9{40},\frac{21}{80})\), is admissible with
sizes \((2^{-40},108800\cdot2^{31},1741,109)\) and gives
\(\Oh(2^{6400k/6401})\) and \(\Oh(4^{6400k/6401})\). The ancillary
script \texttt{constraints.py} checks both tuples in exact arithmetic.

\begin{proposition}[The admissible set]\label{prop:open}
Let \(\mathcal A\subseteq\mathbb R^8\) be the set of real tuples
\((w,z,r,\beta,\kappa,\sigma,\bar x,\vartheta)\) with positive entries
that satisfy \adm{range}--\adm{cover}, so that the admissible tuples
are the rational points of \(\mathcal A\). Let
\(\mathcal A^\circ\subseteq\mathcal A\) be the subset on which the
three non-strict inequalities \(2w\le z\), \(\sigma\le1\) and
\((1-\kappa)R\ge\tfrac12\) are strict as well. Then
\(\mathcal A^\circ\) is open in \(\mathbb R^8\) and contains the two
tuples above. Consequently \(\mathcal A\) has non-empty interior, and
neither of the two tuples maximizes \(w\) among the admissible
tuples.
\end{proposition}

\begin{proof}
On the open set of positive tuples with \(r<\tfrac12\) and
\(\beta<\tfrac12\), the quantities \(R\), \(\gamma=4w/z\),
\(f(\tfrac12-r)=\min\{\sigma(\tfrac12-r),\,
\sigma\bar x-\gamma(\tfrac12-r-\bar x)\}\) and
\(\log\frac1{1-2\beta}\) are continuous functions of the tuple, and
hence so are both sides of every inequality in
\adm{range}--\adm{cover}. The set \(\mathcal A^\circ\) is defined in
this open set by finitely many strict inequalities between continuous
functions, so it is open. The first tuple lies in it: \(2w=1/4800<z\),
\(\sigma<1\), and Table~\ref{bud:tab-constants} shows positive slack
in \adm{progress}--\adm{cover}. For the second tuple \(2w=1/3200<z\)
and \(\sigma<1\), and the differences of the two sides in
\adm{progress}--\adm{cover} are
\[
 \tfrac{799}{25\,600\,000},\qquad \tfrac{20\,431}{62\,720\,000},\qquad
 \tfrac{8633}{261\,228\,800},\qquad\text{more than }8\cdot10^{-4},
 \qquad \tfrac{2701}{7\,526\,400}
\]
by the same script. The interior of \(\mathcal A\) contains
\(\mathcal A^\circ\), and a neighbourhood of a tuple inside
\(\mathcal A^\circ\) contains rational tuples with a larger first
entry, which are admissible.
\end{proof}

We do not claim that \(\mathcal A\) is open, since three of its
defining inequalities are not strict, and we did not determine the
supremum of admissible \(w\).

\section{The staged sweep: proofs of Theorem~\ref{thm:sweep} and Corollary~\ref{cor:five}}\label{app:sweep}

We use the notation of Section~\ref{sec:sweep}, with $K=k$.

\paragraph{Overview.}
Slots are grouped by
block and visible tag, which gives every row a public address. The table is extended one piece at a time
by~\eqref{eq:sweep-price}, and Lemma~\ref{lem:sweep-invariant} shows
that it suffices to retain the prefixes of one optimal order through
all restrictions. Each refinement of the tags, in one block on
entering a stage, opens one search level. The numbers of legal choices
and of choices compatible with that order are public
(Lemma~\ref{lem:sweep-counts}), and amplifying their ratio costs
search rate $(c_s-c_{s-1})/D$ (Lemma~\ref{lem:sweep-rates}). A fixed
sorting network then moves the surviving prices to the refined
coordinates (Lemma~\ref{lem:sweep-keys}). If the search rate rises from $x_f$ to
$x_g=x_f+(c_s-c_{s-1})/D$ while the row rate falls from $y_f$ to
$y_g$, this transfer costs rate $x_g+y_f$. Here $x_f+y_f$ interpolates between
the endpoint costs $c_{s-1}+d_{s-1}$ and $c_s+d_s$ at the stage
boundary, and the excess is the delay term.
Lemma~\ref{lem:sweep-nesting} charges every operation to its
enclosing search levels. The terms $h$ and $e_\xi$ pay for moving a
cut back to the last complete piece and for adding one piece.

\subsection{Keeping a witness through successive restrictions}

The algorithm applies Lemma~\ref{lem:pieces} with $q=\lfloor\xi K/2\rfloor+1$.
Below $K=1/\xi$ the same sweep with $q=1$ takes polynomial work, since $K$ is
bounded. The small-instance algorithm of Section~\ref{sec:graph} may also be
used there. The estimates assume $K\ge1/\xi$. Fix one description. Its
$a\le5/\xi$ loads satisfy $p_i\le\xi K$ and sum to $K$. Throughout the sweep
$C$ is one plus the sum of the remaining edge prices. A \emph{row} of the
table for piece index $i$ is an \emph{allowed} set of $b_i$ labels, one
passing the quota tests below, with its stored price. The sweep starts with
$F_0(\varnothing)=0$. For each allowed set $A$ of $b_i$ labels it computes
\begin{equation}\label{eq:sweep-price}
 F_i(A)=\min_{\substack{B\subseteq A\\ |B|=p_i}}
          \bigl(F_{i-1}(A\setminus B)\oplus_C L_i(B)\bigr).
\end{equation}
Omitted rows cost $C$. A zero load has the single choice $B=\varnothing$,
which still incurs the cost of connecting the sockets. Between extensions the
sweep may \emph{restrict} the current, newest table by copying only the prices
at surviving sets. Thus every restriction of the table for index $i-1$
precedes the extension to index $i$.

\begin{lemma}[Invariant under restriction]\label{lem:sweep-invariant}
Fix a description and a moment of the sweep. A set of $b_j$ labels
\emph{survives} if it was allowed when the table for index $j$ was built and
at every restriction of that table so far. Let $A$ be a row of the table for
index $i$, and let $D_1,\ldots,D_i$ denote disjoint sets with $|D_j|=p_j$ and
union $A$. \textup{(i)} If the price stored at $A$ is below $C$, then for some
such sets it equals $\sum_{j\le i}L_j(D_j)$, every $L_j(D_j)$ is below $C$,
and each prefix $D_1\cup\cdots\cup D_j$ with $j<i$ was a row of the table for
index $j$ when piece $j+1$ was added. \textup{(ii)} For any such sets whose
prefixes $D_1\cup\cdots\cup D_j$ with $0\le j\le i$ all survive, the price
stored at $A$ is at most $\min\bigl(C,\sum_{j\le i}L_j(D_j)\bigr)$.
\end{lemma}

\begin{proof}
Induct on the operations of the sweep, starting from $F_0(\varnothing)=0$. At
an extension~\eqref{eq:sweep-price}, a minimum below $C$ at $B$ has unclipped
sum $F_{i-1}(A\setminus B)+L_i(B)<C$. Prices are nonnegative, so both terms
are below $C$: the set $A\setminus B$ is a row present when piece $i$ is
added, and $L_i(B)$ is a realized local price. Induction on $A\setminus B$
with $D_i=B$ gives (i). For (ii), the assignment supplies the candidate
$B=D_i$. Its prefix $A\setminus B$ survives, so its price is at most
$\min\bigl(C,\sum_{j<i}L_j(D_j)\bigr)$, and $\oplus_C$ is monotone. Copying a
surviving row preserves both assertions.
\end{proof}

In particular a cheaper way to reach the same set may distribute the new
shades differently among earlier pieces. The sweep never retests those pieces.

For threshold $T$ the final test requires $F_a([K])\le\min(T,C-1)$ and
validity of all guesses. Gluing proves soundness on every description, by
Lemmas~\ref{lem:sweep-invariant}(i) and~\ref{lem:pieces}. For a true
threshold, cut an optimum tree in the current graph and fix its assignment and
an arbitrary order within each piece. The resulting linear order of the $K$
labels is the \emph{witness order}. Its total local price is at most
$\min(T,C-1)$. By Lemma~\ref{lem:sweep-invariant}(ii) it suffices to retain
its prefixes. The circuit has no access to the witness order.

\paragraph{Integer quotas.}
Replace each bin endpoint $x$ by $\lfloor Kx\rfloor$. Intersect
the resulting intervals of positions with the piece intervals
$(b_{i-1},b_i]$ to obtain \emph{cells}. In each cell allocate final
tags in their conditional proportions given the bin. Round down
and assign the deficit in order of largest fractional remainder
with fixed ties. Since the deficit equals the sum of remainders,
zero entries can stay zero. Divide each count by $D$, giving the
quotient to every block and allocating the remainder one unit at a
time cyclically, resuming where the last count stopped even across
cells. Block totals differ by at most one. In a cell of length $m$
in bin $x$ the count of tag $y$ in any one block is within two
of $m\Pr[Y_S=y\mid X=x]/D$. Obtain
every coarser quota by summation, ensuring exact agreement between
successive partitions.

A visible class consists of a block and its currently visible tag.
The first rank partitions the named labels jointly by block and
$Y_1$, using the prescribed totals. On entering stage $s>1$, take
the blocks in order. One rank per block splits all its classes into
their $Y_s$ subclasses with the prescribed sizes. Set $i_0=0$ and
$i_s=\max\{i:b_i\le Kt_s\}$, including index zero. After its choices
stage $s$ processes pieces $i_{s-1}+1$ through $i_s$. This convention
includes a zero-load root and makes the choices even in a stage
with no new piece. After each piece and each split require exactly
the cumulative used quota in every visible class at the current cut.

\paragraph{How many choices work?} For the analysis call a history compatible
if all ranks so far are legal and each visible class has the prescribed number
of witness labels in \emph{every cell}, a cell being identified with the
labels at its positions in the witness order. Let $P$ run over the parents
being split, $Q$ over their children, and $z$ over cells. Write $m_{z,P}$ for
a quota and $m_P=\sum_z m_{z,P}$.

\begin{lemma}[Legal and compatible choices]\label{lem:sweep-counts}
\textup{(i)} Compatibility implies the cumulative tests: at a compatible
history every prefix of the witness order ending at a piece boundary passes
every cumulative quota test made so far. \textup{(ii)} The numbers of legal
choices and compatible continuations at any compatible history are
respectively
\begin{equation}\label{eq:sweep-counts}
 L=\prod_P\binom{m_P}{(m_Q)_{Q\subseteq P}},\qquad
 F=\prod_{P,z}\binom{m_{z,P}}{(m_{z,Q})_{Q\subseteq P}} .
\end{equation}
\textup{(iii)} $1\le F\le L$, and both counts are public: they depend only on
the quotas.
\end{lemma}

\begin{proof}
(i) Every cell lies in one piece interval, so the prefix is a union of cells.
Its number of labels in a visible class is the sum of the quotas over these
cells, the cumulative used quota.
(ii) The first product partitions the names in each parent. For the second,
partition the names in each parent separately in each cell of the witness
order. This is possible because the quotas of the children of $P$ in $z$ sum
to $m_{z,P}$. Distinct partitions give distinct ranks. Empty classes
contribute one. The first choice has a single parent containing all labels.
(iii) Every factor of $F$ is a positive integer, and every compatible
continuation is legal. The circuit itself cannot test compatibility.
\end{proof}

\subsection{Addressing a table in superposition}\label{sec:slots}

A \emph{slot} is a register at a public address that holds one label
name. The label names are kept in slots grouped by visible class.
Decode a
rank in $[0,L)$ by reading the parent slots in order. For each
possible child of the next slot, count the remaining completions
by multinomials and subtract the sizes of skipped branches. Order
the slots within each child as in its parent. For each destination
scan the parent for the given child and ordinal. All loops have
public bounds. Even a binomial coefficient with coherent arguments
can be selected by scanning a polynomial Pascal triangle. Use the
rank-zero partition on padding, keeping a separate validity bit for
each choice. Descendants cannot turn an invalid history into a valid
one by refining its default partition.

A class $j$ of size $n_j$ with used quota $a_j$ contributes one
slot mask of weight $a_j$ to a row. There are
$R=\prod_j\binom{n_j}{a_j}$ rows, including those priced at $C$.
Order the masks lexicographically with selected slots first and
take their mixed-radix rank in class order. Starting at $z=0$, append
class rank $r_j$ by setting $z\gets z\binom{n_j}{a_j}+r_j$. Division
with remainder recovers the ranks in reverse order, even at radix one.
Within a class, omitting a slot when $b>0$ selections remain and
$v$ slots follow skips $\binom{v}{b-1}$ completions. This gives
ranking and unranking by fixed scans.
Thus the host knows the mask at every physical address, even when
the label names in those slots are coherent.

\paragraph{Adding a piece.}
For each output mask the circuit tries all $p_i$-subsets of its
selected slots.
The preceding quotas decide whether the complementary mask has
a row. A missing predecessor is given the price $C$. The rank of a
present predecessor and every slot used to evaluate $L_i(B)$ are
public. The local computation of Lemma~\ref{lem:local} uses the
actual slot contents. The circuit adds prices with a carry,
clips and takes a running minimum, writing intermediate results into
fresh wires for reversal. Since
$\binom K{p_i}\le 2^{K H_2(p_i/K)}\le 2^{Kh}$, the work and saved
wires per output row are $\Oh(2^{Kh}3^{\xi K})=\Oh(2^{Ke_\xi})$.
Two factors fixed by $\xi$ are absorbed here. The table of
Lemma~\ref{lem:local} carries a factor at most $3^{5/\xi}$ for the at most
$a-1<5/\xi$ sockets, and the sweep runs once for each of the at most
$\bigl(n(p_*+1)(a_*+1)+1\bigr)^{a_*}$ descriptions of Lemma~\ref{lem:pieces},
where $a_*\le5/\xi$.

\paragraph{Changing the slot order.}
A refinement changes the coordinates of the entire table. We call
the move of the table to its new coordinates a \emph{transfer}.
Let $R'$ be the new size of the table. The circuit visits each old
mask once at its public
address. For each new slot it compares the label of that slot with
all selected old labels to compute membership. It checks the finer
quotas and uses
the new mask rank as key, or $R'$ on failure. On failure it feeds a
fixed legal mask to the ranker and selects the key by the original
quota bit. The key has
$b=\lceil\log(R'+1)\rceil$ bits. Only the rank accumulator and
its summands and factors may be reduced modulo $2^b$. Slot
counts, binomial arguments and quota tests are kept exact. The quota
test selects the invalid key on every discarded mask.

\begin{lemma}[Keys of a transfer]\label{lem:sweep-keys}
On every decoded branch, each key $0,\ldots,R'-1$ occurs at exactly
one old mask, and every other old mask receives the invalid key $R'$.
In particular $R'\le R$.
\end{lemma}

\begin{proof}
The old and new slot lists are permutations of the same label names, so a mask
in either coordinates is a set of labels. Each finer mask determines one old
mask, the same set, because its quotas sum to the old quotas at this very cut.
That old mask passes the finer test and receives the rank of the finer mask.
Ranking is a bijection from the finer masks onto $\{0,\ldots,R'-1\}$.
\end{proof}

The transfer uses reversible routing as in
\cite[Theorems~5--6]{litBeals}. It sorts copies of the key and price
records by a fixed comparison
network~\cite{coreBatcher}, padding to a power of two with invalid
keys. It retains the exchange bits, XORs the first $R'$ prices into a
fresh array in order, then reverses the sort and key computation.
This copies basis values coherently and preserves the old table.
Both tables are live afterwards, the old one as a read-only control until the
enclosing preparation is inverted. A search path has $(S-1)D$ transfers and
$a$ extensions, so at most $(S-1)D+a+1$ tables are live at any time.
For completeness, recursively sort two halves in opposite directions.
To merge $n$ records in ascending order, compare positions $i$ and
$i+n/2$ for $0\le i<n/2$, send smaller keys to the first half and
recursively merge each half. Reverse the comparisons for descending
order. After thresholding
keys to bits, the ones initially form a cyclic interval. If at most
half are ones the first half becomes all zeros and the other retains
a cyclic interval. Otherwise the analogous statement holds for zeros.
This proves the merge for every threshold, hence for keys. The merge
has $O(R\log(R+1))$ comparators and the sort $O(R\log^2(R+1))$.
Every endpoint is fixed. Including scans, exchanges and their inverses,
one transfer takes $\Oh(R)$ gates and wires.

\paragraph{Six labels.}
In Figure~\ref{fig:pieces}, ignoring the asymptotic piece bound, take
one block, two equal bins ending the two stages and three final
tags, each used once in each nonempty cell $abc,def$.
After the piece at $x$ let the
classes be $(c,f)$ and $(a,b,d,e)$ with one and two used. Split the
second into two named pairs, each to meet both cells. Thus $L=6$,
$F=4$ and the table shrinks from twelve rows to eight. For the split
$(b,e)\mid(a,d)$ the first half of the transfer is
\[
\begin{array}{c|rrrrrr}
 \text{old row} & cab & cad & cae & cbd & cbe & cde\\
 \text{price}   & 9 & 13 & 13 & 13 & 13 & 13\\
 \text{key}     & 0 & 8 & 2 & 1 & 8 & 3
\end{array}
\]
The root costs six. Serving $abc$ at $x$ costs three. Every other
triple also needs the path to $z$, giving fifteen clipped to
$C=13$. For $cbd$ the class ranks are $(0,0,1)$, giving key one
despite its capped price. The invalid key eight needs four bits. Key zero keeps price nine and adding $def$
at $z$ gives twelve.

\subsection{Charging each operation to its enclosing searches}

Each rank opens one search level. Its preparation makes a uniform
choice among $P_*=2^{\lceil\log L\rceil}$ codes by Hadamards, does
the deterministic setup up to the next choice and calls the entire
amplified child. At the last level finish with the validity and price
test. Keep all ranks and saved records as read-only controls for the
child. Use no rank bits for $L=1$.

Fix a compatible history. On the first preparation from zero, the
child starts clean in each branch. Retained ranks make the branches
orthogonal, so the probability of success is the average of child
probabilities. Compatible leaves accept with certainty. If compatible
children succeed with probability at least $1/8$, the average is
at least $F/(8P_*)$. Use Lemma~\ref{lem:amp} with the smallest integer
$q\ge0$ such that $2^q F\ge8P_*$. This proves success at least $1/8$
inductively. No estimate for incompatible children is needed. If
all leaves reject, every average and amplified probability is zero.

For example, the first rank on six labels chooses a pair, leaving
the other two tags merged. Of the fifteen pairs, $3^2$ meet both
cells. For each of these nine choices, four of eight child codes
are legal and preserve $abc$. Two are legal and lose it. The two
padding codes fail even if their default preserves it. At $T=12$
the child thus starts at success probability $1/2$ and stays there for every
iteration count, since $\sin^2((2j+1)\pi/4)=1/2$. Every other first
code fails, so the parent starts at $(9/16)(1/2)=9/32$.

The zero test in the lemma covers the rank, all private
setup work and the whole child including its clocks. It excludes
the current clock and ancestor data. The inverse reverses the full
gate sequence even on nonzero work. In particular we need the
permutation property of the keys only on the forward computation
from clean work. Every comparison and its inverse still act on
arbitrary data. The clean-input average above
is used only for the initial preparation. Since children preserve
each ancestor basis value, these operations also act coherently
on superposed histories. Reserve separate clean helpers for the
two signs and undo their Boolean computations on every private
input. This costs linear work in the number of tested wires.

There are $m=1+(S-1)D$ levels. At level $j$ let $A_j$ count its own setup
gates and wires, rank and clock bits and a unit overhead, excluding
descendants. Denote the counts in \eqref{eq:sweep-counts} at this level by
$L^{(j)},F^{(j)}$, the number of codes by $P_{*,j}$ and the integer $q$ above
by $q_j$, with $J_j=2^{1+\lceil q_j/2\rceil}$. Let $M_j=2J_j-1$ count forward
and inverse preparation calls, $P_j=\prod_{i\le j}M_i$, $P_0=1$, and let
$u_\ell\le A_\ell$ count the wires introduced at level $\ell$. This is the
indexing of Lemma~\ref{lem:nest}, of which the next lemma is the instance for
the sweep.

\begin{lemma}[Cost of nesting]\label{lem:sweep-nesting}
For every level $j$,
\[
 M_j^2\le 2^{q_j+5}<1024 L^{(j)}/F^{(j)},\qquad
 \text{work}=\Oh\left(\sum_{j=1}^m A_j\prod_{i=1}^j M_i\right).
\]
The work includes all sign computations. Apart from clock comparisons charged
locally, the sign cost is $O\bigl(\sum_\ell u_\ell P_\ell\bigr)$.
\end{lemma}

\begin{proof}
Lemma~\ref{lem:amp} gives $M_j^2\le2^{q_j+5}$. Minimality of $q_j$ gives
$2^{q_j}<16P_{*,j}/F^{(j)}$: for $q_j\ge1$ because
$2^{q_j-1}F^{(j)}<8P_{*,j}$, and for $q_j=0$ because $F^{(j)}\le L^{(j)}\le
P_{*,j}$. Since $P_{*,j}<2L^{(j)}$ the first display follows. Each call at
level $j$ contains one setup or inverse, and all child calls are repeated
within it. In particular a scan of an ancestor table is charged to the level
issuing the scan. So the setup of level $j$ runs $P_j$ times, as in
Lemma~\ref{lem:nest}, whose charge to level $j$ is $O(A_j)$. For the signs,
there are $P_{j-1}$ entries to level $j$, counting both directions, and its
zero test excludes earlier levels. Their cost is
\[
 O\left(\sum_j P_{j-1}J_j\sum_{\ell\ge j}u_\ell\right)
 \le O\left(\sum_\ell u_\ell\sum_{j\le\ell}P_j\right)
 =O\left(\sum_\ell u_\ell P_\ell\right),
\]
since $J_j\le M_j$ and $M_j\ge3$. This is within the work bound as $u_\ell\le
A_\ell$.
\end{proof}

\noindent A large early table can stay
live during a deeper search without being tested at every tick.
In the six-label example $q_j=4$ and
$J_j=8$ at both levels, so the transfer or its inverse occurs
$15^2=225$ times.

Depth is fixed. Reusing the same wires across iterations costs
$O(\sum_j A_j)$ wires including sign helpers. The host stores one local setup list per level,
using references for child calls and counters for clocks.
Assign disjoint ranges. A direction bit at each level controls
the traversal of its list. Emit one command at a time and discard
it immediately. Ranks, factorials, offsets and counters have
polynomial bit length.
This uses $\Oh(\sum_j A_j)$ classical bits per trial, reusable
across trials. Generating endpoints and emitting each gate takes
polynomial bit work, with no enumeration of histories.

\subsection{The price of the delayed scan}

The counts in~\eqref{eq:sweep-counts} and the table sizes are products of
multinomials with rounded parts. For fixed alphabets the log of a multinomial
is its total times empirical entropy up to $O(\log(K+2))$, even with empty
parts and after changing each part by $O(1)$:

\begin{lemma}[Multinomials with rounded parts]\label{lem:sweep-stirling}
Let $\mathcal I$ be a finite nonempty set and let $\Delta\ge0$. Let
$(n_j)_{j\in\mathcal I}$ be nonnegative integers with sum $n$ and let
$(\nu_j)_{j\in\mathcal I}$ be nonnegative reals with sum $\nu$. Suppose
$|n_j-\nu_j|\le\Delta$ for every $j$. Then
\[
 \biggl|\log\binom{n}{(n_j)_{j\in\mathcal I}}
   -\sum_{j\in\mathcal I}\nu_j\log\frac{\nu}{\nu_j}\biggr|
 \le 7\,|\mathcal I|\,(\Delta+1)\log\bigl(\max(n,\nu)+2\bigr),
\]
where the terms with $\nu_j=0$ are omitted from the sum.
\end{lemma}

\begin{proof}
Put $g(x)=x\log x$, $g(0)=0$ and $\Phi(x)=g\bigl(\sum_jx_j\bigr)-\sum_jg(x_j)$
for vectors $x$, and write $\Phi_n,\Phi_\nu$ for its values at $(n_j)_j$ and
$(\nu_j)_j$. The sum in the statement is $\Phi_\nu$. Let $n\ge1$ and consider
the multinomial law with $n$ trials and probabilities $\pi_j=n_j/n$ on the
parts with $n_j>0$. It has at most $(n+1)^{|\mathcal I|}$ points, and its
point $(n_j)$ has probability
$T=\binom{n}{(n_j)}\prod_j\pi_j^{n_j}=\binom{n}{(n_j)}2^{-\Phi_n}$. This is
the largest: the probability of a point $\omega$ divided by $T$ is
$\prod_j(n_j!/\omega_j!)\,\pi_j^{\omega_j-n_j}
\le\prod_jn_j^{\,n_j-\omega_j}(n_j/n)^{\omega_j-n_j}=1$, since $r!/\ell!\le
r^{r-\ell}$ for integers $r\ge1$, $\ell\ge0$. Hence $(n+1)^{-|\mathcal I|}\le
T\le1$, that is $\Phi_n-|\mathcal
I|\log(n+1)\le\log\binom{n}{(n_j)}\le\Phi_n$, also for $n=0$. Next,
$g'(x)=\log x+\log e$ and $\int_0^1|\log x|\,dx=\log e<2$, while $|\log
x|\le\log(u+1)$ on $[1,u]$, so for $0\le v\le u\le v+\delta$
\[
 |g(u)-g(v)|\le\delta\log(u+1)+(\delta+1)\log e
 \le3(\delta+1)\log(u+2).
\]
Put $M=\max(n,\nu)$. Since $|n-\nu|\le|\mathcal I|\Delta$, applying this to
the total and to each part gives $|\Phi_n-\Phi_\nu|\le3\bigl(|\mathcal
I|\Delta+1+|\mathcal I|(\Delta+1)\bigr)\log(M+2) \le6|\mathcal
I|(\Delta+1)\log(M+2)$. Adding $|\mathcal I|\log(n+1)\le|\mathcal
I|(\Delta+1)\log(M+2)$ proves the lemma.
\end{proof}

\paragraph{The continuous law.} Assume $K\ge1/\xi$ and fix a description. Let
$\eta$ be the block number, uniform in $[D]$ and independent of $U_0$ and the
tags. Let $Z$ be the cell of $U_0$ in the common refinement of the bins and
the piece intervals $(b_{i-1}/K,b_i/K]$. Let $n_c\le n_b+5/\xi$ count these
\emph{continuous cells}, where $n_b$ counts bins, and let $\mathcal Y$ be the
alphabet of the final tag. For $s>1$ and $f\in\{0,1/D,\ldots,1\}$ the
\emph{state} $(s,f)$ is the moment at which the first $fD$ blocks show $Y_s$
and the others $Y_{s-1}$. Its visible tag $V$ is $Y_s$ if $\eta\le fD$ and
$Y_{s-1}$ otherwise. In the state $(1,1)$ after the first rank $V=Y_1$. Put
\[
 c_0=14\,D\,n_c\,|\mathcal Y|\,\bigl(3|\mathcal Y|n_c+1\bigr),\qquad
 x_f=(1-f)c_{s-1}+fc_s .
\]

\begin{lemma}[Rates of the counts]\label{lem:sweep-rates}
Assume $K\ge1/\xi$, fix a description and put $\epsilon=c_0\log(K+2)$.
\textup{(i)} In every state the quota $m$ of a class $(\eta_0,y)$ in a
continuous cell $z$ satisfies $\bigl|m-K\Pr[Z=z,\ \eta=\eta_0,\
V=y]\bigr|\le3|\mathcal Y|$, with $m=0$ if $z$ contains no integer position.
\textup{(ii)} For the first rank
$\bigl|\tfrac12\log(L/F)-Kc_1\bigr|\le\epsilon$. For the rank refining one
block on entering stage $s>1$, $\bigl|\tfrac12\log(L/F)-\frac
KD(c_s-c_{s-1})\bigr|\le\epsilon$. \textup{(iii)} In the state $(s,f)$, $s>1$,
the product of the multipliers $M_i$ of Lemma~\ref{lem:sweep-nesting} over all
ranks chosen so far is at most $\bigl(32(K+2)^{c_0}\bigr)^m2^{Kx_f}$. In the
state $(1,1)$ it is at most $32(K+2)^{c_0}2^{Kc_1}$. \textup{(iv)} In the
state $(s,f)$, $s>1$, the number $R$ of rows of the table at the cut $v=b_i/K$
after piece $i$ satisfies $\bigl|\log
R-K\bigl((1-f)d_{s-1}(v)+f\,d_s(v)\bigr)\bigr|\le\epsilon$. In the state
$(1,1)$ the same holds with $d_1(v)$ as the rate.
\end{lemma}

\begin{proof}
(i) Let $z=(v_1,v_2]$ lie in bin $x$. The $b_i$ are integers, so the integer
cell of the same bin and piece is $(\lfloor Kv_1\rfloor,\lfloor Kv_2\rfloor]$.
Its length $m_z$ differs from $K\Pr[Z=z]$ by less than one. The count of a
final tag $y'$ in one block of this cell is within two of $m_z\Pr[Y_S=y'\mid
X=x]/D$, hence within three of $K\Pr[Z=z,\ \eta=\eta_0,\ Y_S=y']$, by the
independence in the plan. A visible class is a union of at most $|\mathcal Y|$
final tags.

Thus a sum of quotas of one class over any set of cells is within
$\Delta_0=3|\mathcal Y|n_c$ of $K$ times its probability. All totals are at
most $K$, so Lemma~\ref{lem:sweep-stirling} applies below with
$\Delta=\Delta_0$ and error unit $\lambda=7(\Delta_0+1)\log(K+2)$ per part.
Note $c_0\log(K+2)=2Dn_c|\mathcal Y|\lambda$.

(ii) For the first rank the one parent has at most $D|\mathcal Y|$ children
$(\eta,Y_1)$. The lemma gives $|\log L-KH(\eta,Y_1)|\le D|\mathcal Y|\lambda$
and, applied in each cell and summed, $|\log F-KH(\eta,Y_1\mid Z)|\le
n_cD|\mathcal Y|\lambda$. Thus the logs of the two products in
\eqref{eq:sweep-counts}, divided by $K$, give the entropy of block and tag and
its conditional entropy given the cell. Their difference is
$I(Z;\eta,Y_1)=I(Z;Y_1)=I(X;Y_1)=2c_1$: the independent block cancels, and
within a bin the piece gives no additional information, since $Z$ determines
$X$ and given $X$ the tags are independent of $Z$. For a block $\eta_0$
entering stage $s>1$, the parents are the classes $(\eta_0,y)$ with $y$ a
value of $Y_{s-1}$, and the children of a parent are the values of $Y_s$
mapped to $y$, with ideal sizes $K\Pr[Y_s=y']/D$. The lemma for each parent,
and for each parent and cell, gives $|\log L-\frac KDH(Y_s\mid
Y_{s-1})|\le|\mathcal Y|\lambda$ and $|\log F-\frac KDH(Y_s\mid Z,Y_{s-1})|\le
n_c|\mathcal Y|\lambda$, where $H(Y_s\mid Z,Y_{s-1})=H(Y_s\mid X,Y_{s-1})$ as
before. In both cases half the sum of the two errors is at most $\epsilon$.
The charge $\tfrac12\log(L/F)$ is therefore, within $\epsilon$,
\[
 \frac{K}{2D}\bigl(H(Y_s\mid Y_{s-1})-
                 H(Y_s\mid X,Y_{s-1})\bigr)
       =\frac K D(c_s-c_{s-1})
\]
by nesting: $Y_{s-1}$ is a function of $Y_s$, so $I(X;Y_s\mid
Y_{s-1})=I(X;Y_s)-I(X;Y_{s-1})$.

(iii) By Lemma~\ref{lem:sweep-nesting} and (ii),
$M_i<32\sqrt{L^{(i)}/F^{(i)}}\le32(K+2)^{c_0}2^{K\rho_i}$ with $\rho_1=c_1$
and $\rho_i=(c_{s'}-c_{s'-1})/D$ for a rank entering stage $s'$. These
increments telescope to $x_f$ in the state $(s,f)$, and at most $m$ ranks have
been chosen.

(iv) A class $j$ of size $n_j$ with used quota $a_j$ contributes
$\binom{n_j}{a_j}$ to $R$. The cut is a boundary of continuous cells, and
$a_j$ and $n_j-a_j$ are the sums of the quotas of the class over the cells
before and after it, with ideal values $K\Pr[(\eta,V)=j,\ B_v=1]$ and
$K\Pr[(\eta,V)=j,\ B_v=0]$. The lemma with two parts, summed over the at most
$D|\mathcal Y|$ classes, gives $|\log R-KH(B_v\mid\eta,V)|\le2D|\mathcal
Y|\lambda\le\epsilon$. Since the block is independent of position and tags,
conditioning the row entropy on it gives the average over the blocks,
$(1-f)H(B_v\mid Y_{s-1})+fH(B_v\mid Y_s)$, or $H(B_v\mid Y_1)$ in the state
$(1,1)$.
\end{proof}

The constant $c_0$ reflects the at most $n_cD|\mathcal Y|$ pairs of a cell
and a class (about $(15+5/\xi)\cdot6D$ for Corollary~\ref{cor:five}), each
contributing $O(\log(K+2))$ from flooring bin endpoints and rounding quotas.
The polynomial in part~(iii) has the fixed, large degree $c_0m$.

One can also see the information cost directly by multiplying the counts
in~\eqref{eq:sweep-counts} through any refinement. For current cell-by-class
counts $n_{zj}$ with margins $m_z,n_j$, cancellation of factorials gives
\[
  \prod L=\frac{K!}{\prod_j n_j!},\qquad
  \prod F=\frac{\prod_z m_z!}{\prod_{z,j} n_{zj}!}.
\]
Thus the log ratio is $K$ times the mutual information between cell and
visible class, up to logarithmic error.

\begin{proof}[Proof of Theorem~\ref{thm:sweep}]
Assume $K\ge1/\xi$, the other case being treated above, and fix a description.
By Lemma~\ref{lem:sweep-rates}(iii) the product of search multipliers through
stage $s$ is at most $\Oh(2^{Kc_s})$. After all blocks use $Y_s$,
Lemma~\ref{lem:sweep-rates}(iv) gives $\log R=Kd_s(v)+O(\log(K+2))$ at cut
$v$. The cut after each piece processed in stage $s$ lies in $[t_{s-1},t_s]$.
The upper endpoint follows from $i_s$, the lower one from maximality of
$i_{s-1}$ for $s>1$ and from $t_0=0$ otherwise.

The tables present when stage $s>1$ begins stand at the cut
$v_0=b_{i_{s-1}}/K$ of the last complete piece. Since $t_{s-1}<1$ there is a
next piece. It ends after $t_{s-1}$ and has load at most $\xi K$, so
$t_{s-1}-\xi<v_0\le t_{s-1}$: a target cut moved back to the last complete
piece moves by at most $\xi$. For cuts $v,v'$ and any tag $Y$, either prefix
indicator is determined by the other and their disagreement bit. For
$|v-v'|\le\xi\le1/4$ this bit has entropy $H_2(|v-v'|)\le h$, as $H_2$
increases on $[0,1/2]$. Hence $H(B_v\mid Y)\le H(B_{v'}\mid Y)+h$, and
displacement increases the row rate by at most $h$. The term $h$ is needed
only at the cut $v_0$: for the old tables read by the transfers, and for the
stage-$s$ table there, read by the first extension of stage $s$, of rate at
most $d_s(t_{s-1})+h\le w_s+h$. Elsewhere it is slack. Even allowing the
displacement charge, each extension in stage $s$ costs rate at most
$w_s+h+e_\xi$ in wires and $c_s+w_s+h+e_\xi$ in work.

For $s>1$ take $t=t_{s-1}$. After fraction $f$ of the blocks have changed,
summing the search increments and conditioning the row entropy on the block
give nominal rates
\[
 x_f=(1-f)c_{s-1}+fc_s,\qquad
 y_f=(1-f)d_{s-1}(t)+f d_s(t).
\]
Two facts are used. The block mark is independent of position and tag, so the
row entropy interpolates linearly in $f$
(Lemma~\ref{lem:sweep-rates}(iv)), and the old table at $v_0$ has rate at most
$y_f+h$ up to the logarithmic error. And $t$ lies in both stage intervals
$[t_{s-2},t_{s-1}]$ and $[t_{s-1},t_s]$, so $d_{s-1}(t)\le w_{s-1}$ and
$d_s(t)\le w_s$. After the next rank the search rate is $x_g$ with $g=f+1/D$.
Figure~\ref{fig:sweep-delay} shows the cost of reading the old table at this
point.

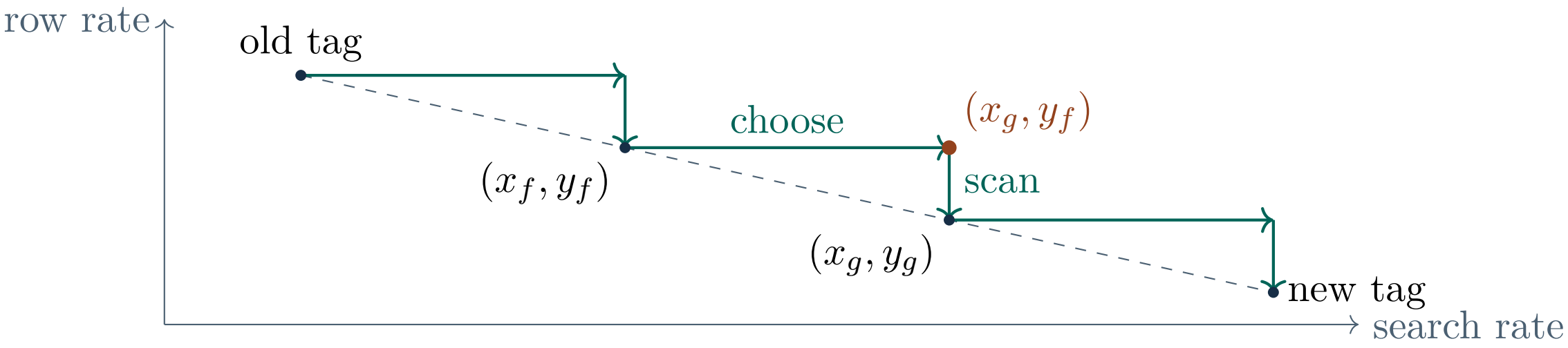
\begin{figure}[htbp]
\centering
\begin{tikzpicture}[x=.01\linewidth,y=.77cm,font=\normalsize]
 \draw[slate,->] (11,0)--(81,0) node[right]{search rate};
 \draw[slate,->] (11,0)--(11,3.8) node[left]{row rate};
 \draw[slate,dashed] (19,3.1)--(76,.4);
 \draw[lake,thick,->] (19,3.1)--(38,3.1);
 \draw[lake,thick,->] (38,3.1)--(38,2.2);
 \draw[lake,thick,->] (38,2.2)--node[above]{choose}(57,2.2);
 \draw[lake,thick,->] (57,2.2)--node[right]{scan}(57,1.3);
 \draw[lake,thick,->] (57,1.3)--(76,1.3);
 \draw[lake,thick,->] (76,1.3)--(76,.4);
 \foreach \xx/\yy in {19/3.1,38/2.2,57/1.3,76/.4}
   \fill[ink] (\xx,\yy) circle[radius=1.5pt];
 \node[above] at (19,3.1) {old tag};
 \node[right] at (76,.4) {new tag};
 \node[below left] at (38,2.2) {$(x_f,y_f)$};
 \node[below left] at (57,1.3) {$(x_g,y_g)$};
 \fill[rust] (57,2.2) circle[radius=2pt];
 \node[above right,text=rust] at (57,2.2) {$(x_g,y_f)$};
\end{tikzpicture}
\caption{Changing tags in three equal blocks at a fixed cut. After each
scan the nominal rates lie on the dashed segment. The middle step
takes $f=1/3$ to $g=2/3$. The scan pays $x_g+y_f$ before the row
rate drops to $y_g$.}
\label{fig:sweep-delay}
\end{figure}

\noindent Including displacement, the transfer work rate is at most
\[
 x_g+y_f+h=x_f+y_f+h+(c_s-c_{s-1})/D
          \le\max_j(c_j+w_j)+h+2/D.
\]
Here $x_f+y_f$ interpolates between the endpoint costs $c_{s-1}+d_{s-1}(t)$
and $c_s+d_s(t)$, each at most $\max_j(c_j+w_j)$, and $0\le c_{s-1}\le c_s\le
H(X)/2\le2$, the only use of $H(X)\le4$. By Lemma~\ref{lem:sweep-keys} the new
table is no larger than the old one, so the wire rate is at most $y_f+h$. The
first joint choice precedes any large table. By Lemma~\ref{lem:sweep-nesting},
with at most one transfer and $a$ extensions per level, the work is
$\Oh(2^{GK})$. At most $(S-1)D+a+1$ tables are live at any time
(Section~\ref{sec:slots}). A fixed number of saved tables and work regions
costs their maximum rate in space, at most $W$. The classical lists use the
same space bound because the host stores each local setup once, independently
of its repetition count.
Here the measured flag itself certifies a hit. It tests the exact
leaf predicate, and amplification preserves zero success on every
false threshold. The host reads that flag, measures the remaining
data and resets the observed ones even on failure. This fits the same
bounds. A pass through the polynomial catalogue succeeds
with probability at least $1/8$ on a true threshold and zero on a
false one. Section~\ref{sec:recover} supplies confidence and recovery
within the claimed costs.
\end{proof}

\subsection{Five stages on fifteen bins}\label{sec:fifteen}

\begin{proof}[Proof of Corollary~\ref{cor:five}]
The proof applies Theorem~\ref{thm:sweep} with $K=k$, $D=2^{15}$
and $\xi=2^{-17}$ to the following plan in the sense of
Definition~\ref{def:sweep-plan}.
Table~\ref{tab:five-masses} specifies the joint distribution.
Divide the six tag columns by their grand total
$Z=1\,000\,000\,003$ to obtain the joint law of the bin $X$ and
the final tag. The row probabilities give the bin lengths. Within
a bin the tag law is constant. Each stage covers three consecutive
bins. In order, the maps from final tags $0,\ldots,5$ to $Y_s$ are
\[
  001111,\quad 012222,\quad 012333,\quad 012344,\quad 012345 .
\]
Each digit gives the image of the corresponding column. These maps
are nested and $H(X)\le\log 15<4$. Choosing the block and first tag
jointly gives $1+4D=131\,073$ ranks on a search path, and
$(S-1)D=4D=131\,072$ transfers. These constants are large. A
description has up to $5/\xi=655\,360$ pieces, and the bound $\Oh$
hides a constant factor $3^{5/\xi}$ and a polynomial whose degree
grows with $5/\xi$ and with the number of ranks
(Section~\ref{sec:slots} and Lemma~\ref{lem:sweep-rates}). Each of
the $131\,073$ nested amplifiers has clock $q\ge3$ and hence
$2J-1\ge15$ calls in Lemma~\ref{lem:amp}, so one pass runs the
innermost preparation or its inverse at least $15^{131\,073}$ times.

\begin{table}[htbp]
\centering
\setlength{\tabcolsep}{3.8pt}
\begin{tabular}{@{}rrrrrrrr@{}}
\toprule
Bin & Tag 0 & Tag 1 & Tag 2 & Tag 3 & Tag 4 & Tag 5 & $10^7\lambda_i$\\
\midrule
1 & 66704 & 283125491 & 7277088 & 980838 & 2994 & 54284 & 9269762\\
2 & 7246 & 48017038 & 5100269 & 821879 & 2583 & 32336 & 4486013\\
3 & 24266 & 38746946 & 9527905 & 1656837 & 54317 & 91308 & 5804126\\
\addlinespace[2.5pt]
4 & 22706 & 27605134 & 14946883 & 2537589 & 20315 & 211832 & 4358167\\
5 & 69797 & 25926643 & 23868233 & 4356152 & 12277 & 196758 & 4671708\\
6 & 153208 & 14070217 & 24598573 & 3966504 & 115836 & 251274 & 6764707\\
\addlinespace[2.5pt]
7 & 1288240 & 6105832 & 25183827 & 8841944 & 154048 & 524772 & 3655760\\
8 & 2118327 & 4912468 & 24219675 & 20473253 & 93838 & 1033198 & 5121850\\
9 & 2881497 & 2117256 & 12988880 & 21790532 & 138834 & 1389087 & 6300188\\
\addlinespace[2.5pt]
10 & 3899203 & 332400 & 4860953 & 22822628 & 252872 & 4968994 & 3118587\\
11 & 5852950 & 232080 & 3232180 & 22047797 & 935329 & 16293033 & 5098512\\
12 & 4710748 & 42636 & 1261239 & 9614677 & 744979 & 21823833 & 6270654\\
\addlinespace[2.5pt]
13 & 4657385 & 22348 & 361422 & 1621585 & 6738039 & 25261255 & 3333925\\
14 & 5723831 & 12854 & 264111 & 642073 & 27245770 & 14870448 & 5239839\\
15 & 12038541 & 6528 & 149521 & 171026 & 100244486 & 1264481 & 2369756\\
\midrule
Total & 43514649 & 451275871 & 157840759 & 122345314 & 136756517 & 88266893 & ---\\
\bottomrule
\end{tabular}
\caption{Joint counts and tangent locations. Each group of three bins gives
the cuts for one stage. Apply its tag map to \emph{all} rows when
computing $c_s$. Divide the last column by $10^7$ for the fraction
of the way through each bin. This column contributes no mass.}
\label{tab:five-masses}
\end{table}

\paragraph{Bounding a continuum of cuts.}
At stage $s$ sum the columns with the same image $y$ to obtain
$m_{iy}$. Write $z_i$ and $M_y$ for the row and column sums.
For example, at the first stage $m_{1,0}=283192195$,
$z_1=291507399$ and $M_0=494790520$. To check the column sums,
the last visible column at successive stages has total
$505209483,505209483,347368724,225023410,88266893$.
The earlier columns from stage two onward have the totals
printed in Table~\ref{tab:five-masses}. Half the mutual information is
\[
  c_s=-\frac{1}{2Z}\sum_{i=1}^{15}\sum_y m_{iy}
       \log\frac{z_i M_y}{Z m_{iy}} .
\]
For a cut $v$ a fraction $u$ through bin $i$ of this stage, let
\[
 p_y(u)=\Pr[B_v=1\mid Y_s=y]
       =\frac{\sum_{j<i}m_{jy}+u m_{iy}}{M_y},
 \qquad q_y=p_y(\lambda_i).
\]
Every count is positive and $0<\lambda_i<1$, so $0<q_y<1$.
The tangent to binary entropy at $q_y$ gives
\[
  d_s(v)=\frac{1}{Z}\sum_y M_y H_2(p_y(u))
  \le -\frac{1}{Z}\sum_y M_y
    \bigl(p_y(u)\log q_y+(1-p_y(u))\log(1-q_y)\bigr).
\]
The right side is affine in $u$, even in the first and last bins.
For $w_s$ take the largest of the six endpoint bounds from the
three bins, summing over $y$ before maximizing.

\paragraph{An integer check.}
For $1\le t\le2$ set $z=(t-1)/(t+1)$ and $Q=2^{40}$. Form
\[
  L(t)=\sum_{j=0}^{9}
  \left\lfloor\frac{2Q z^{2j+1}}{2j+1}\right\rfloor ,
  \qquad R=L(2)+24 .
\]
Integrating $2/(1-z^2)$ from zero gives the odd-power series
for $\ln t$. Since $z\le1/3$, the scaled tail after degree 19 is
at most $9Q/(4\cdot21\cdot3^{21})<12$.
The ten floors lose less than ten further units. Hence
$0\le L(t)\le Q\ln t$ and $Q\ln 2\le R$. For
$x=2^r t$ with $r\in\mathbb Z$ and $1\le t<2$,
\[
  \ell(x)=r+L(t)/R\le\log x .
\]
Each logarithm in the two negative sums has a nonpositive
coefficient, so replacing it by $\ell$ gives an upper bound.
Use arbitrary-precision integers. For rational $x>0$ find $r$
by comparing the numerator and denominator after shifting either
one by powers of two. For each stage start
$A=0$ and $B_{i,u}=0$ for its three bins and $u=0,1$.
Use $L_*(x)=R\ell(x)$ and $R=762123384792$.
For each visible tag $y$ perform
\[
\begin{array}{ll}
 \text{for all fifteen bins }i &
 A\gets A-m_{iy}L_*(z_iM_y/(Zm_{iy})),\\
 \text{for each bin }i\text{ of stage }s &
 a\gets\sum_{j<i}m_{jy},\quad q\gets(a+\lambda_i m_{iy})/M_y,\\
 \quad\text{for }u=0,1 &
 b\gets a+um_{iy},\\
 & B_{i,u}\gets B_{i,u}-bL_*(q)-(M_y-b)L_*(1-q).
\end{array}
\]
Put $s_0=2^{20}$. After the tag loop take
$\lceil s_0 A/(2ZR)\rceil$ and
$\lceil s_0 B_{i,u}/(ZR)\rceil$. Add one unit of slack to the
first and to the largest of the latter six to get the bounds
for $c_s,w_s$ in Table~\ref{tab:five-bounds}. For a direct upper-bound check with
the printed integers $C_s,W_s$, verify $s_0 A\le2ZR(C_s-1)$
and $s_0 B_{i,u}\le ZR(W_s-1)$ at all six endpoints.
For example, stage five gives
\[
  A=947773058376386517625,\qquad
  \max_{i,u} B_{i,u}=B_{15,1}=135896328780881957377 .
\]
The sums need
$15(2+3+4+5+6)=300$ logarithms for the information and
$2\cdot3(2+3+4+5+6)=120$ for the tangents, reusing each pair at both ends.

\begin{table}[htbp]
\centering
\begin{tabular}{@{}rrrrrrr@{}}
\toprule
$s$ & \multicolumn{3}{c}{Tangent ceilings by bin}
       & $C_s$ & $W_s$ & $C_s+W_s$\\
\midrule
1 & 577771 & 578608 & 578812 & 259197 & 578813 & 838010\\
2 & 479815 & 479818 & 479847 & 358363 & 479848 & 838211\\
3 & 359042 & 359096 & 359154 & 479161 & 359155 & 838316\\
4 & 254966 & 254929 & 254956 & 583509 & 254967 & 838476\\
5 & 186890 & 186961 & 186975 & 652004 & 186976 & 838980\\
\bottomrule
\end{tabular}
\caption{Upper bounds $C_s\ge 2^{20}c_s$ and $W_s\ge 2^{20}w_s$.
Within each bin both endpoint values of the scaled tangent round
up to the same integer, shown once before adding slack. At the final
cut the entropy is zero even though the tangent bound is positive.}
\label{tab:five-bounds}
\end{table}

The same calculation gives
\[
\begin{aligned}
  2^{20}h &\le -2^{20}\bigl(\xi\ell(\xi)+(1-\xi)\ell(1-\xi)\bigr)\le149,\\
  2^{20}\xi\log 3 &\le -2^{20}\xi\ell(1/3)\le13,
  \qquad 2^{20}\ell(871/500)\ge839640 .
\end{aligned}
\]
Including these four logarithms and $L(2)$ requires at most
$4250$ terms of the series in all.
The delay $2/D$ costs $64$ units.
Theorem~\ref{thm:sweep} now gives
\[
\begin{aligned}
  2^{20}G&\le838980+2\cdot149+13+64=839355
         <839640\le 2^{20}\log(1.742),\\
  2^{20}W&\le578813+2\cdot149+13=579124<2^{20}\cdot 0.554 .
\end{aligned}
\]
\end{proof}

\section{Further comparisons}\label{sec:comparisons}

\subsection{Further related work}\label{app:related}

\paragraph{Classical algorithms in the number of terminals.}
The row of classical dynamic programs in Table~\ref{tab:prior} refines the $\Oh(3^k)$ recurrence
of Dreyfus and Wagner \cite{litDW} by \cite{litFKW} for Steiner Tree
and uses the subset recurrence of \cite[p.~3]{litCMZ} for Set Cover,
adding the chosen set's price in place of one
\cite[Eq.~(8)]{litMiyamoto26}. For positive integer prices up to $W$,
fast subset convolution \cite{litBHKK} gives $\Oh(2^kW)$ time with an
exponential table, Nederlof \cite{litNederlof} uses $\Oh(2^k W)$ time
and $\Oh(W)$ space, and Lokshtanov and Nederlof \cite{litLN} remove $W$
from the space. For prices of
arbitrary bit length, Fomin, Grandoni, Kratsch, Lokshtanov and Saurabh
\cite{litFGKLS} give polynomial-space algorithms in time
$(27/4)^kn^{O(\log k)}$, $4^kn^{O(\log^2 k)}$ and $\Oh(1.59^n)$ on $n$
vertices, improved by the bounds of \cite[Theorem~1.3]{litFKLPS19}
quoted in Section~\ref{sec:intro}.
Corollary~\ref{cor:classical} goes below four with bounded error and a
polynomial factor of fixed degree.

\paragraph{Classical bounds in other parameters.}
Hajiaghayi and Mittal \cite[Theorem~1.1]{litHM} bound the time in the
number $n$ of \emph{all} vertices, which can greatly exceed $k$. For
nonnegative integer prices of at most $n^{1-\delta}$ bits, with fixed
$0<\delta<1$, they give deterministic time
$2^{O(n\log\log n/\sqrt{\log n})}$, and
$2^{O(n(\log\log n)^{3/2}/(\log n)^{1/8})}$ in polynomial space, by
reduction to the clique contraction algorithm of one of the two
manuscripts of October 2026, cited there, that claim subexponential
counting algorithms for satisfiability. They
state no bound in $k$ and treat neither Set Cover nor quantum
algorithms. The results are incomparable with ours, which are functions
of $k$, hold for arbitrary bit lengths and do not depend on those
manuscripts. In polynomial space their bound is smaller when prices are
short and $k\ge Cn(\log\log n)^{3/2}/(\log n)^{1/8}$ for a large
constant $C$, and a bound $c^k$ is smaller when $k$ is of smaller
order. Without assumptions on the prices, $\Oh(1.59^n)$
\cite{litFGKLS} beats $\Oh(4^{9600k/9601})$ once $k$ exceeds about
$0.335\,n$.

For minimum-cardinality Set Cover, Chen, Mao and Zhang
\cite[Theorem~1.3(ii)]{litCMZ} give deterministic $\Oh(2^{o(u)})$
time for maximum set size $o(\log u)$. Koana, Kumabe and Nederlof
\cite[Theorem~1.1]{litKKN} achieve subexponential time in polynomial
space for maximum size $o(\sqrt{\log u})$, relying on those
manuscripts. The weighted extension
\cite[Theorem~56]{litGaspers} has additional time dependence polynomial
in the maximum price. The fixed-family comparison of Appendix~\ref{app:deductions}
can produce sets of size linear in $k$. We know of no classical
algorithm with a fixed base below two in the parameters of our main
theorem. The results here give upper bounds only.

The Set Cover Conjecture \cite{litCygan} asserts that for every
$\varepsilon>0$ some bound $d$ on the set sizes excludes
$\Oh((2-\varepsilon)^u)$ classical time, and \cite{litCMZ} presents the
bound above as its refutation. Our bounds neither contradict the
conjecture nor rely on it or on its refutation: the classical bound
$\Oh(4^{9600u/9601})$ is far above $2^u$.

\paragraph{Restricted Set Cover in polynomial space.}
Restricted Set Cover already admits polynomial-space quantum savings
without qRAM. Senge \cite[Theorems~5.1 and~6.2]{litSengeBranch} treats
unit-price covers by closed neighborhoods and weighted 3-Hitting Set.
The latter gives a saving when each element belongs to exactly
three distinct set indices. After deleting empty sets, the $m\le3u$
indices are vertices with their original prices, and each element
gives a triple to hit. With positive integer prices of polynomial
bit length in $m$, the bound is $\Oh(1.2405^m)$ and $1.2405^3<2$.

\paragraph{Restriction arguments.}
Related
restriction arguments appear in Set Cover and Set Partitioning. Chen,
Mao and Zhang allow a competing cover of a subfamily's union to cover
extra elements \cite[Lemma~3.2]{litCMZ}. Their partitioning argument
requires a partition of the same union \cite[proof of
Corollary~7.1]{litCMZ}. Koana, Kumabe and Nederlof
\cite[Claim~4.2]{litKKN} and Gaspers \cite[proof of
Theorem~56]{litGaspers} also fix the union in their respective
cardinality and weighted cover arguments. Our replacement also fixes the
positions, including their costs and their places in the tie rule. 

\paragraph{Companion papers.}
The restriction property of the canonical optimum also drives the
polynomial-space algorithm for weighted TSP in \cite{companionTSP}.
The mechanisms differ: here the dichotomy is between exact prediction
and covering, with no multiplicative weights. The paper
\cite{companionInfo} studies the limits of trading selection against
guessing in an abstract model. Its memory lower bound does not apply
here: the present algorithm needs only a marginal gain on one row, for
a different relation.
In \cite{companionTSP}
our right positions are \emph{rows}, an auxiliary report is a
\emph{pilot}, the canonical integer is the \emph{key}, prediction and
covering correspond to \emph{Supply} and \emph{Guess}, and rate
$\alpha$ means $\Oh(2^{\chi\alpha K})$ with $\chi=1$ quantumly and
$\chi=2$ classically. In \cite{companionInfo} the
two orders are a \emph{selector} and a \emph{guesser}, the split into
left and right unions is the \emph{status}, and our losses $\ell,q_i$
are a guessing loss and a gain per label. Both companions write $h$ for a
history. Here $h=1/t$ is the grid step and a history is $\pi$.

\subsection{Two deductions for comparison}\label{app:deductions}

We derive the two daggered bounds in Table~\ref{tab:prior} from
earlier techniques. Neither is quoted from an earlier paper. The second
is the comparator without qRAM for Corollary~\ref{cor:five}.

\paragraph{Steiner Tree with indexed memory.}
We reduce the value problem to the weighted Set Cover algorithm
of Miyamoto \cite[Corollary~1]{litMiyamoto26} in its model. For fixed
$0<\xi\le1/4$ and $k\ge1/\xi$ use Lemma~\ref{lem:pieces} with
$q=\lfloor\xi k/2\rfloor+1$. There are $a\le5/\xi$ pieces
of load at most $\xi k$ in each description.
To the $k$ terminals add one marker per piece. Offer each feasible
local allocation as a set of its assigned terminals and its marker.
Add $M=1+aU$ to its optimum local price. Any cover using one choice
per marker costs at most $aM+aU<(a+1)M$. Conversely, a cover below
this threshold uses one set per marker. The loads sum to $k$, forcing
a partition. Discard infeasible instances and values at or above
the cutoff. Subtract $aM$ from the rest and minimize over descriptions,
with an empty minimum denoting infeasibility.

Put $\rho=H_2(\xi)+\xi\log 3$. The list has $\Oh(2^{H_2(\xi)k})$
bits and costs $\Oh(2^{\rho k})$ to build by Lemma~\ref{lem:local}.
Miyamoto \cite[Section~4, p.~13]{litMiyamoto26} bounds preprocessing
and amplified search by bases $1.709605$ and $1.709453$. Appendix~A of that paper,
pp.~19--20, uses the same four-part search and success estimate with
nonnegative integer prices. It enumerates subfamilies of at most three
sets and tries at most one transition per set per table entry. If needed,
pad to a multiple of $100\,000$ elements with a free set covering just
the added elements. Ignore that set when counting markers.

The degree $d$ of the polynomial overhead in the list length is
independent of $\xi$, and $k+a$ plus padding is $k+O_\xi(1)$.
Take $\xi$ small enough that
\[
  \max\{2^\rho,1.709605\cdot 2^{dH_2(\xi)}\}<1.70961 .
\]
Test feasibility by taking the union of the sets. For each feasible
list, take the median of enough independent value calls to bound
the total error by a union bound, then minimize over the catalogue.

\paragraph{One fixed family without qRAM.}
Earlier algorithms keep many complete chains in restricted subset
tables \cite{litKP,litANW,litDK}. Dallant \cite[Theorem~1]{litDallant}
searches over a covering family for bounded-degree minimum-type
permutation problems with writable qRAM. We charge every lookup.

Take a family $\mathcal F$ of $f$ subsets of $b$ slots retaining
all prefixes, including the empty prefix, of exactly $h>0$ permutations. The two ordered buckets of five
in Koivisto and Parviainen \cite[Section~3]{litKP} allow all subsets and supersets of
the lower five slots, giving $f=63$ and $b!/h=252$.
Group terminals into $g=\lfloor k/b\rfloor$ blocks of size $b$
and an unrestricted tail. Use one padded binary rank for all
$(b!)^g$ placements within blocks, rejecting excess ranks. Order terminals
by piece in a fixed optimum. Its induced slot orders are
independent and uniform conditional on rank validity.
Every global prefix intersects each block in a local prefix.
Thus all prefixes survive with probability at least $(h/b!)^g/2$.

At each piece boundary use~\eqref{eq:sweep-price} on the
$\Oh(f^g)$ combinations of allowed masks. As in
Section~\ref{sec:slots}, all predecessor ranks are public even
when the slot contents are in superposition. Copy each price and
reverse its computation. Each row costs
$\Oh(\binom{k}{p_i}3^{p_i})\le\Oh(2^{\rho k})$ with the cut
parameter above. Accept on a valid rank when the final price is
at most $\min(T,C-1)$. The induction for~\eqref{eq:sweep-price}
gives soundness and success whenever the optimum prefixes survive.
Lemma~\ref{lem:amp} costs a multiplier $O((b!/h)^{g/2})$, giving
work base at most $2^\rho(f^2 b!/h)^{1/(2b)}$.
Even the two buckets suffice to break two since
$63^2\cdot252=1\,000\,188<2^{20}$ and $\rho\to0$ as $\xi\to0$.

Andoni, Dallant, Kozma and Yu \cite[Theorems~1.1--1.2]{litADKY} give
$3.1818<\inf_{\mathcal F}(f^2 b!/h)^{1/b}<3.18184$
over finite families. In their notation the normalized size is
$f^{1/b}$ and the normalized chain density is $(h/b!)^{1/b}$.
Enumerate families until
$f^2 b!<3.18184^b h$, then decrease $\xi$ to absorb pricing.
Corollary~\ref{cor:cover} transfers the bound. The lower bound
concerns this single-family objective. In particular
$1.742^2=3.034564<3.1818$ is consistent with it.

Why does direct classical repetition lose the saving? For a uniform
permutation, all prefixes survive with probability $\pi=h/b!$.
Its size-$j$ prefix is uniform, so at least $\pi\binom bj$ sets of
that size must belong to $\mathcal F$. Summing over $j$ gives
$f/\pi\ge2^b$. This rules out a saving in the cost expression
that charges all $f$ rows and $1/\pi$ repetitions per block.
Quantum amplification pays $1/\sqrt\pi$ for the repetitions.
The argument gives no general classical lower bound.

\section{What the Lean development states}\label{app:lean}

{\small
A reading audit of the four declarations of Section~\ref{sec:formal}.
Files are in \texttt{lean-sources/quantum/lean} (Q) or
\texttt{lean-sources/fairbits/lean} (C) of the ancillary archive, folder
\texttt{Q28} unless marked \texttt{ST}. Listings use ASCII (\texttt{R}:
the reals) and move line breaks.

\begin{center}\footnotesize
\setlength{\tabcolsep}{4pt}\renewcommand{\arraystretch}{1}
\begin{tabularx}{\textwidth}{@{}ll>{\raggedright\arraybackslash}X@{}}
\toprule
In the paper & Lean definition & File and line\\
\midrule
instance, $k$, $N$ &
 \texttt{Problem}, \texttt{.k}, \texttt{.bits.length} &
 Q,C \texttt{PublicDeviceProblem:19--35}\\
graph, feasible set, tree &
 \texttt{Network}, \texttt{Feasible}, \texttt{Tree} &
 Q,C \texttt{ST/Graph:12,39,44}\\
set system, cover &
 \texttt{Row}, \texttt{Valid}, \texttt{RawCover} &
 Q,C \texttt{IncidenceInput:12,27,101}\\
safe output &
 \texttt{Checked}; \texttt{Charged.Accepted} &
 Q,C \texttt{PublicDeviceProblem:89}; C \texttt{FourAttachMeaning:20}\\
optimal output &
 \texttt{OptimalTape}; \texttt{AtOptimum} &
 Q \texttt{PublicDeviceResource:19}; C \texttt{FourAttachMeaning:27}\\
instructions &
 \texttt{Gate}, \texttt{Op}, \texttt{Command}, \texttt{pack} &
 Q \texttt{ST/Circuit:72}, \texttt{ST/CircuitFull:15}, \texttt{ST/SearchStream:45,78}\\
state, Born rule &
 \texttt{advance}, \texttt{evaluate} &
 Q \texttt{RelayOnline:49}, \texttt{ReaderInterpret:47}\\
quantum algorithm &
 \texttt{issued}, \texttt{operate} &
 Q \texttt{ReaderModel:56}, \texttt{LiveSenderController:35}\\
quantum work, space &
 \texttt{Debits}, \texttt{Tally}, \texttt{Record} &
 Q \texttt{ReaderModel:77}, \texttt{ReaderBare:40}, \texttt{SavingsRecord:28}\\
classical algorithm &
 \texttt{service}, \texttt{Charged.solve} &
 C \texttt{FourPriced:15}, \texttt{FourAttachPoll:63}\\
classical bill, success &
 \texttt{Recovery.time}, \texttt{storage}; \texttt{counted} &
 C \texttt{FourRecoverFunds:21,24}; \texttt{FourAttachMeaning:35}\\
\bottomrule
\end{tabularx}
\end{center}

\paragraph{Statements.}
Rows (a) and (c) of Theorem~\ref{thm:main} are \texttt{Q28.Reader.main}
(Q, \texttt{Reader.lean:72}); row (b) is
\texttt{Q28.Four.onlineAlgorithms} (C, \texttt{FourOnline.lean:21}).
\begingroup\fontsize{7.6}{8.8}\selectfont
\begin{verbatim}
theorem main :
  (1.999855614590:R) < (2:R)^((9600:R)/9601) /\
  (2:R)^((9600:R)/9601) < (1.999855614591:R) /\
  exists (m : Device) (f : Tariff) (B d : Nat),
  forall (P : Problem) (eps : Tape) (j : Method),
    let Z := B*(P.bits.length+eps.length+2)^d
    Solves m f P eps Z j /\ Separated (runs m P eps j) /\
    (exists tree, Experiment m P eps Z j tree) /\ Budget m f B d P eps j
theorem onlineAlgorithms :
  (1 < base /\ base < 3.99942248 /\ (3.99942248:R) < 4) /\
  exists A d B q : Nat, forall P : Problem, forall e : Nat,
    let S := B*(P.bits.length+e+1)^q
    let run := Charged.solve service P e
    exists E : Nat, Charged.Bound service A d P e S E /\
      (forall n, S*E <= n -> 1-(1/2:R)^e <= Charged.counted service P e n) /\
      (forall bs, Recovery.storage A d P e (run bs).cost.space +
        Recovery.controller P e <= 3*S) /\
      forall bs : List Bool, S*E <= bs.length ->
        Charged.Accepted P (billedOutput P e bs) /\
        exists xs ys, bs = xs ++ ys /\ xs.length <= S*E /\
          forall tail, run (xs ++ tail) =
            <((run bs).result.1,tail),(run bs).cost>
def Problem.OptimalTape (P : Problem) (out : Tape) :=
  (outputCode.parse out = some none /\ not exists ids, P.feasible ids) \/
    exists ids, outputCode.parse out = some (some ids) /\ P.solution ids /\
      forall alt, P.feasible alt -> P.price ids <= P.price alt
\end{verbatim}
\endgroup
\noindent A \texttt{Problem} is \texttt{graph G ds} or
\texttt{cover u rs ok} with \texttt{ok : Valid u rs}, and $k$ is the
number of distinct entries of \texttt{ds}, or $u$. \texttt{Solves} and
\texttt{Budget} state, for every behaviour of the reply channel, that the run exists and is unique, that its output
parses, reports infeasibility exactly when no feasible set exists and
otherwise lists a solution in distinct original identifiers
(\texttt{Checked}), and that its bill $(t,w)$ satisfies \texttt{Rates}
(Q \texttt{ReaderModel:102}): $t\le Z\,2^{9600k/9601}$ and $w\le Z$ for
\texttt{prediction}, $t\le Z\,1.742^k$ and $w\le Z\,2^{0.554k}$ for
\texttt{refinement}, and in integers
$t^{9601}\le Z^{9601}2^{9600k}$, $500^kt\le 871^kZ$ and
$w^{500}\le Z^{500}2^{277k}$. \texttt{Experiment} states that when the
replies are measurement outcomes of a state vector evolved by the issued
commands, every command is legal, the probabilities sum to one, and
\texttt{OptimalTape} has probability at least $1-2^{-|\mathtt{eps}|}$.
\texttt{Charged.Bound} contains $E^{9601}\le4^{9600k}$ and work at most
$3SE$ on every bit list. \texttt{Q28.Certificate.algorithms} also has
clauses for malformed input; \texttt{Q28.Inlet.twin} adds a parser, an
allowance for the driver of Lemma~\ref{lem:recover}, and optimality
without error below $2^{384}$ terminals. All hold for every $k$; $B$
absorbs the factor $16^{2^{384}}$ of the direct branch.

\paragraph{Charges.}
A command is $X$, CNOT, Toffoli, $Z$, $H$, \texttt{prepare} or
\texttt{measure}, sent as a $3$-bit tag and three literal $d$-bit wire
numbers. No instruction takes a quantum address; this absence of qRAM
is a property of the type \texttt{Command}, not a theorem. The bill
adds: (1)~at least $64$ units per bit sent or received
(\texttt{Relay.elapsed}); (2)~in row (a), one unit per command
(\texttt{quantum}); (3)~a
bit-serial fee per instruction of the code that sends and polls
(\texttt{Exponential.fee}); (4)~for host control, by annotation, a work
counter carried with the value in the Lean program, times $4096w^2+1$ at
word length $w$ (\texttt{bitTime}), and polynomial fees with
existentially chosen coefficients (\texttt{Fees}); (5)~classically, also
by annotation, the cost that
\texttt{Charged.solve} returns with the result, charging every executed
iteration and every subset visited, local steps at a
polynomial price (\texttt{toll}) and the outer controller by a formula
(\texttt{Recovery.overhead}). Space counts every addressable wire, the
reply archive and the host peak, but not the random tape. Item (1) is a
function of the transcript; the counters of (4) and (5) are not steps of
a machine with a transition relation.
Amplitude amplification is not charged by formula: one round is
\texttt{[hit]++p.reverse++[zero]++p} (Q \texttt{ST/SearchStageStep:46}),
and the controller of row (a) sends every gate of it, the reversed
subroutine included, as a command (Q \texttt{AmplifierStream:14--20},
\texttt{DeployTreeSigns:39--54}).

\paragraph{Conclusions.}
\emph{(a) From Lean, trusting only the problem definitions and the gate
semantics} (about $20$ definitions in under $100$ lines,
and about $350$ for the semantics)\emph{.} There are controllers, fixed
before the instance up to natural-number constants (ten in a
\texttt{Device}), such that for every instance with
natural-number prices and every $e$ each run is unique, decides
feasibility correctly and returns a solution in original identifiers,
optimal with probability at least $1-2^{-e}$ under the Born rule
(quantum) or over uniform bit strings of any length at least $SE$
(classical, where safety also presupposes that many bits); and the
number of bits exchanged with the processor, hence of gates, is at most $Z\,2^{9600k/9601}$ in row (a) and $Z\,1.742^k$ in
row (c). The last claim combines \texttt{Solves} with
\texttt{Debits.length} (Q \texttt{ReaderLength:29}: the transcript is no
longer than $t$); the combination is ours, not a named theorem. The
controllers are Lean functions, so (a) alone does not bound what they
compute in between.
\emph{(b) Trusting also that the charging definitions price the host
fairly} (\texttt{Debits}, \texttt{Tally}, \texttt{Record},
\texttt{Exhibit.Cost}, \texttt{ExactPort.elapsed}, \texttt{bitTime},
\texttt{Fees}; \texttt{service}, \texttt{Trace.cost}, \texttt{toll},
\texttt{Recovery.time}): all work and space bounds of
Theorem~\ref{thm:main}. With the controllers they price, the three
quantum statements rest on about $6{,}750$ definitions in $32{,}000$
lines and the classical one on $1{,}060$ in $4{,}300$ (textual count,
accurate to about a tenth). The audit read the top layers, about $140$
definitions, and found there no charge below Definition~\ref{def:model}.
\emph{(c) Outside Lean.} Theorem~\ref{thm:param}, a hand proof of which
Lean certifies the instance Theorem~\ref{thm:main}; attaining the
charges on one concrete machine (Appendix~\ref{app:host}); rational
prices; Theorem~\ref{thm:sweep} beyond Corollary~\ref{cor:five};
computability of the controllers as programs;
and the correspondence between the algorithms of this paper and the Lean
controllers.
\emph{Not established by the audit:} that every counter below the top
layers charges each operation performed; that none of the $58$
nonconstructive definitions used by the controllers depends on the
instance; and how the generator of row (c) emits its amplification
rounds.

\paragraph{Thresholds.}
The formalized implementation of row (c) is far from its asymptotic
range. By \texttt{Q28.Inlet.twin} (Q \texttt{InletLedger:58--64,84}),
on every Steiner Tree instance and every feasible Set Cover instance
with $u\ne0$ its bill exceeds $2^k$ in work and in space if
$k\le73903\cdot10^{133}$, and $2^{k-\lfloor k/6\rfloor}$ in both if
$k\le117998\cdot10^{133}$. By \texttt{Q28.Certificate.algorithms}
(Q \texttt{RelayEndBoth:80}) no bill of row (c) on these instances
saves $g$ bits against $2^k$ unless $k>204249527397385166+g$, about
$2\cdot10^{17}$; below that the wires reserved already number more than
$2^{k-g}$ (Q \texttt{RelayHugeBound:35}). Both statements concern this
layout only. The exponents $839355/2^{20}$ and $579124/2^{20}$ of
Section~\ref{sec:fifteen} occur in supporting lemmas only.
\par
}

\end{document}